\documentclass[notitlepage,a4paper,aps,prd,onecolumn,superscriptaddress,nofootinbib,groupedaddress]{revtex4}

\usepackage{amsmath,comment}
\usepackage{amsfonts,color}
\usepackage{amsmath}
\usepackage{amsthm}
\usepackage{graphicx} 
\usepackage{pdfpages}
\usepackage{amsmath}
\usepackage{empheq}
\usepackage{amsfonts,color}
\usepackage{amssymb,float}
\usepackage{physics}
\usepackage{dsfont}
\usepackage{booktabs,multirow}
\usepackage{titlesec}

\titleformat{\paragraph}
{\normalfont\normalsize\bfseries}{\theparagraph}{1em}{}
\titlespacing*{\paragraph}
{0pt}{3.25ex plus 1ex minus .2ex}{1.5ex plus .2ex}
\usepackage{mathrsfs}
\usepackage[none]{hyphenat}

\usepackage{amsmath}
\usepackage[utf8]{inputenc}
\allowdisplaybreaks
\usepackage{color}
\usepackage{hyperref}
\hypersetup{
    colorlinks=true,
    linkcolor=blue,
    filecolor=magenta,      
   citecolor=blue
}

\usepackage{enumitem}

\usepackage{tikz}
\usetikzlibrary{shapes.geometric}
\usetikzlibrary{arrows.meta,arrows}

\begin{document}
\title{Black hole energy extraction through massive fermions in Poincaré gauge theory}

\author{Sebastian Bahamonde}
\email{sbahamondebeltran@gmail.com}
\affiliation{Cosmology, Gravity, and Astroparticle Physics Group, Center for Theoretical Physics of the Universe,
Institute for Basic Science (IBS), Daejeon, 34126, Korea.}

\author{Jorge Gigante Valcarcel}
\email{jorgevalcarcel@ibs.re.kr}
\affiliation{Center for Geometry and Physics, Institute for Basic Science (IBS), Pohang 37673, Korea.}

\begin{abstract}

We investigate the black hole energy extraction mediated by torsion through massive Dirac fermions in the framework of Poincaré gauge theory. Performing a multipolar expansion of the Dirac field, we show that the nonstationary axial mode of torsion can extract energy from rotating black holes through the scattered fermions within a certain range of frequencies, with no wave amplification. Furthermore, by means of the hydrogen-like approximation, we find that torsion modifies the frequencies and lifetimes of the excited quasibound states of the confined fermions, whose superposition enables the energy extraction via the interference of their ingoing modes.

\end{abstract}

\maketitle

\section{Introduction}

Rotating black holes can transfer energy to their surroundings through superradiance, a scattering process that amplifies bosonic waves~\cite{Zeldovich:1971ffh,Zeldovich:1972zqp,Press:1972zz,Starobinskii:1973vzb,Teukolsky:1974yv,Bekenstein:1998nt,Brito:2015oca}. By contrast, in General Relativity (GR) fermionic fields do not exhibit this phenomenon and their scattered radiation cannot extract energy from black holes at the classical level~\cite{Unruh:1973bda,Chandrasekhar:1976ap,Maeda:1976tm,Wagh:1985lyl,Andersson:2016epf}.

Recently, it has been shown that the presence of torsion alters this picture by inducing opposite frequency shifts in the two chiral components of massless fermions, which enables the energy extraction under nonstationary conditions without wave amplification, in agreement with the Pauli exclusion principle~\cite{Bahamonde:2026vqm}.

The extension of this result to massive fermions involves two additional aspects. First, the mass parameter couples the two chiral components of the fermion, which means that the Dirac equation with torsion is no longer separable as in the massless case. Furthermore, the modes with frequencies smaller than the mass of the fermion cannot propagate to arbitrarily large distances and remain confined around the black hole. Thus, in contrast to the massless case where the Dirac field is not confined and its spectrum is continuous, these trapped modes are ingoing at the event horizon and fall off exponentially towards spatial infinity, which restricts their frequencies to a discrete set of values. The resulting solutions then represent the quasibound states of the Dirac field, which in the standard case of GR are gradually absorbed by the black hole~\cite{Ternov:1980st,Dolan:2009kj,Dolan:2015eua}, unlike their bosonic counterparts that can grow through superradiant instabilities~\cite{Zouros:1979iw,Detweiler:1980uk,Furuhashi:2004jk,Dolan:2007mj,Pani:2012vp,Witek:2012tr,Dolan:2012yt,Shlapentokh-Rothman:2013ysa,Dolan:2018dqv,Brito:2020lup,Bao:2022hew}.

Following these lines, in this work we analyse the black hole energy extraction mediated by torsion through massive fermions, considering both scattered and confined modes. For this purpose, we focus on a slowly rotating black hole recently found in the framework of Poincaré gauge theory, which includes a spin charge as a source of torsion and displays a spin-orbit interaction in the gravitational action~\cite{Bahamonde:2025fei}. In order to describe the dynamics of the massive fermions in this setting, we perform a multipolar expansion of the Dirac field, which provides angular and coupled time-radial equations that can be solved analytically in the near-horizon and asymptotic regions. As expected, we show that the nonstationary axial mode of torsion can extract energy from the black hole through the scattered massive fermions within a certain range of frequencies, despite the absence of wave amplification. Similarly, we find the conditions leading to the energy extraction through confined massive fermions. In any case, we demonstrate that under the hydrogen-like approximation, where the Compton wavelength of the fermion is much larger than the size of the black hole, torsion only modifies the frequencies and lifetimes of the excited quasibound states, but cannot extract energy through them separately. Nevertheless, we point out that a way to overcome this limitation is the superposition of excited quasibound states, which allows the energy extraction from the black hole through the interference of their ingoing modes.

This paper is organised as follows. First, in Sec.~\ref{sec:model} we briefly introduce the rotating black hole solution with torsion that will be considered in our calculations. Then, in Sec.~\ref{sec:DiracEq} we present the Dirac equation for massive fermions in this space-time and derive the angular and coupled time-radial sectors that follow from the multipolar expansion of the spinor field. Thus, in Sec.~\ref{sec:sol} we solve the time-radial equations in the near-horizon and asymptotic regions, for frequencies larger and smaller than the mass of the fermion. Taking into account these solutions, in Sec.~\ref{sec:currents} we compute the net number and energy currents of the Dirac field, which confirms the absence of wave amplification and provides the frequency ranges of the energy extraction process for scattered and confined fermions. In addition, we determine the spectrum and lifetimes of the quasibound states under the hydrogen-like approximation in Sec.~\ref{sec:QB}, showing that their superposition is required for the confined fermions to extract energy from the black hole. Finally, we present our conclusions in Sec.~\ref{sec:conclusions}.

We work in natural units $c=G=\hbar=1$ and consider the metric signature $(+,-,-,-)$. In addition, we use a tilde accent to denote quantities defined from the affine connection with torsion. On the other hand, Latin and Greek indices run from $0$ to $3$, referring to anholonomic and coordinate bases, respectively.

\section{Rotating black holes and gravitational spin-orbit interaction in Poincaré gauge theory}\label{sec:model}

The extension of GR towards a post-Riemannian geometry with torsion allows the study of the physical implications of the intrinsic spin of matter in the space-time~\cite{Kibble:1961ba,sciama1962analogy,Sciama:1964wt}. The gravitational field characterised by curvature and torsion is then described by a gauge field associated with the external rotations and translations of the Poincaré group~\cite{Hehl:1976kj,Obukhov:1987tz,Blagojevic:2013xpa,ponomarev2017gauge,Obukhov:2022khx}. Thereby, a gauge connection valued in the Lie algebra of the Poincaré group can be introduced to describe the gravitational interaction:
\begin{equation}
    A_{\mu}=e^{a}{}_{\mu}P_{a}+\omega^{a b}{}_{\mu}J_{a b}\,,
\end{equation}
where $e^{a}{}_{\mu}$ and $\omega^{a b}{}_{\mu}$ respectively represent the tetrad field and the spin connection, satisfying the following relations with the metric tensor $g_{\mu\nu}$ and the affine connection $\tilde{\Gamma}^{\lambda}{}_{\rho\mu}$ of a Riemann-Cartan space-time:
\begin{align}
    g_{\mu\nu}&=e^{a}{}_{\mu}\,e^{b}{}_{\nu}\,\eta_{a b}\,,\\
    \label{anholonomic_connection}
    \omega^{a b}{}_{\mu}&=e^{a}{}_{\lambda}\,e^{b\rho}\,\tilde{\Gamma}^{\lambda}{}_{\rho\mu}+e^{a}{}_{\lambda}\,\partial_{\mu}\,e^{b\lambda}\,,
\end{align}
with $\eta_{a b}$ the local Minkowski metric. On the other hand, $P_{a}$ and $J_{a b}$ correspond to the generators of the Poincaré group, satisfying commutation relations:
\begin{align}
    \left[P_{a},P_{b}\right]&=0\,,\\
    \left[P_{a},J_{bc}\right]&=i\,\eta_{a[b}\,P_{c]}\,,\\
    \left[J_{ab},J_{cd}\right]&=\frac{i}{2}\,\left(\eta_{ad}\,J_{bc}+\eta_{cb}\,J_{ad}-\eta_{db}\,J_{ac}-\eta_{ac}\,J_{bd}\right).
\end{align}

Thus, the corresponding field strength tensor derived from the gauge connection includes translational and rotational parts: 
\begin{align}
    F^{a}{}_{\mu\nu}&=\partial_{\mu}e^{a}{}_{\nu}-\partial_{\nu}e^{a}{}_{\mu}+\omega^{a}{}_{b\mu}\,e^{b}{}_{\nu}-\omega^{a}{}_{b\nu}\,e^{b}{}_{\mu}\,,\\
    F^{ab}{}_{\mu\nu}&=\partial_{\mu}\omega^{a b}{}_{\nu}-\partial_{\nu}\omega^{a b}{}_{\mu}+\omega^{a}{}_{c\mu}\,\omega^{c b}{}_{\nu}-\omega^{a}{}_{c\nu}\,\omega^{c b}{}_{\mu}\,,
\end{align}
which are indeed related to the torsion and curvature tensors
\begin{align}
    T^{\lambda}{}_{\mu \nu}&=2\tilde{\Gamma}^{\lambda}{}_{[\mu \nu]}\,,\\
    \tilde{R}^{\lambda}{}_{\rho \mu \nu}&=\partial_{\mu}\tilde{\Gamma}^{\lambda}{}_{\rho \nu}-\partial_{\nu}\tilde{\Gamma}^{\lambda}{}_{\rho \mu}+\tilde{\Gamma}^{\lambda}{}_{\sigma \mu}\tilde{\Gamma}^{\sigma}{}_{\rho \nu}-\tilde{\Gamma}^{\lambda}{}_{\sigma \nu}\tilde{\Gamma}^{\sigma}{}_{\rho \mu}\,,
\end{align}
as follows:
\begin{align}
    F^{a}{}_{\mu\nu}&=e^{a}{}_{\lambda}T^{\lambda}{}_{\nu\mu}\,,
\\
    F^{a b}{}_{\mu\nu}&=e^{a}{}_{\lambda}e^{b\rho}\tilde{R}^{\lambda}{}_{\rho\mu\nu}\,.
\end{align}

For stability and phenomenological considerations, it is essential to carry out an irreducible decomposition of the torsion tensor under the four-dimensional pseudo-orthogonal group, which includes vector, axial and tensor modes as~\cite{McCrea:1992wa}:
\begin{equation}
    T^{\lambda}{}_{\mu \nu}=\frac{1}{3}\left(\delta^{\lambda}{}_{\nu}T_{\mu}-\delta^{\lambda}{}_{\mu}T_{\nu}\right)+\frac{1}{6}\,\varepsilon^{\lambda}{}_{\rho\mu\nu}S^{\rho}+t^{\lambda}{}_{\mu \nu}\,,
\end{equation}
with
\begin{align}\label{Tdec1}
    T_{\mu}&=T^{\nu}{}_{\mu\nu}\,,\\
    S_{\mu}&=\varepsilon_{\mu\lambda\rho\nu}T^{\lambda\rho\nu}\,,\\
    t_{\lambda\mu\nu}&=T_{\lambda\mu\nu}-\frac{2}{3}g_{\lambda[\nu}T_{\mu]}-\frac{1}{6}\,\varepsilon_{\lambda\rho\mu\nu}S^{\rho}\,,\label{Tdec3}
\end{align}
$\varepsilon_{\mu\lambda\rho\nu}$ being the Levi-Civita tensor, normalised as $\varepsilon_{0123}=\sqrt{-\,g}$.

In this context, the study of rotating black holes with torsion is especially relevant, since the interaction provided by their intrinsic and extrinsic angular momentum parameters can have significant effects at macroscopical scales. Indeed, a slowly rotating Kerr black hole displaying this interaction in the gravitational action was recently obtained for a particular model of cubic Poincaré gauge theory~\cite{Bahamonde:2025fei}, which is endowed with an axial mode of torsion with components:
\begin{align}
    S_{t}(t,r,\vartheta)&=-\,\Psi(r)S_{r}(t,r,\vartheta) = -\,\frac{6N_{1}\kappa_{\rm s}}{r}+\frac{2a}{r^{2}\Psi(r)}\left[6r\Psi(r)F(t,r,\vartheta)+\left(4\Psi(r)-3\right)\cos\vartheta\right],\label{AxialComp1}\\
    S_{\vartheta}(t,r,\vartheta) &=0\,, \quad S_{\varphi}(t,r,\vartheta) =\frac{6aN_{1}\kappa_{\rm s}}{r}\sin^{2}\vartheta\,,\label{AxialComp2}
\end{align}
where
\begin{equation}
    \Psi(r)=1-\frac{2m}{r}\,,
\end{equation}
$m$, $a$ and $\kappa_{\rm s}$ representing the mass, the Kerr angular momentum and the spin charge of the solution, respectively.

Since the solution leaves the function $F(t,r,\vartheta)$ undetermined, we consider the form ensuring the separability of the Dirac equation in the massless case, in order to allow a direct comparison with the present analysis of massive fermions:
\begin{equation}
    F(t,r,\vartheta) = \frac{\left(3-4\Psi(r)\right)}{6r\Psi(r)}\cos\vartheta+\frac{f(t,r)}{r}\,,
\end{equation}
with $f(t,r)$ describing the spin-orbit interaction.

\section{Dirac equation for massive fermions in the presence of torsion}\label{sec:DiracEq}

Under the minimal coupling principle of Poincaré gauge theory, the Dirac field couples to torsion through the covariant derivative defined from the spin connection of the orthonormal frame bundle of the Riemann-Cartan space-time, which leads to the Dirac action~\cite{Hehl:1971qi}:
\begin{equation}
    S_{\psi}=\int\left[\frac{i}{2}\bigl(\bar{\psi}\gamma^{\mu}\tilde{\nabla}_{\mu}\psi-\tilde{\nabla}_{\mu}\bar{\psi}\gamma^{\mu}\psi\bigr)-\mu\bar{\psi}\psi\right]\sqrt{-\,g}\,d^{4}x\,,
\end{equation}
where $\mu$ and $\gamma^{\mu}=e_{a}{}^{\mu}\gamma^{a}$ respectively represent the mass of the Dirac fermion and the space-time gamma matrices, the latter satisfying the anticommutation relations
\begin{equation}
    \{\gamma^{\mu},\gamma^{\nu}\}=2g^{\mu\nu}\mathds{1}\,.
\end{equation}

Expressing the covariant derivative of the Dirac field in terms of the spin connection in the spinor representation of the Lorentz group
\begin{equation}
	\tilde{\nabla}_{\mu}\psi =\partial_{\mu}\psi+\frac{1}{8}\omega^{a b}{}_{\mu}[\gamma_{a},\gamma_{b}]\psi\,,
\end{equation}
and separating the Riemannian and post-Riemannian contributions, the Dirac equation takes then the form:
\begin{equation}
    \gamma^{\mu}\nabla_{\mu}\psi-\frac{i}{8}\gamma^{5}\gamma^{\mu}S_{\mu}\psi+i\mu\psi=0\,,
\end{equation}
with $\gamma^{5}=i\gamma^{0}\gamma^{1}\gamma^{2}\gamma^{3}$.

By taking into account the Weyl representation
\begin{eqnarray}
\gamma^{0}=\left(
\begin{array}{cc}
\mathbf{0} & \mathds{1} \\
\mathds{1} & \mathbf{0}
\end{array} \right),\quad \gamma^{i}=\left(
\begin{array}{cc}
\mathbf{0} & \sigma^{i} \\
-\,\sigma^{i} & \mathbf{0}
\end{array} \right),
\end{eqnarray}
where $\{\sigma^{i}\}_{i=1}^{3}$ are the three Pauli matrices
\begin{eqnarray}
\sigma^{1}=\left(
\begin{array}{cc}
0 & 1 \\
1 & 0
\end{array} \right),\quad \sigma^{2}=\left(
\begin{array}{cc}
0 & -i \\
i & 0
\end{array} \right),\quad \sigma^{3}=\left(
\begin{array}{cc}
1 & 0 \\
0 & -1
\end{array} \right),
\end{eqnarray}
and expressing the spinor field as
\begin{eqnarray}
\psi(t,r,\vartheta,\varphi)=e^{i\left(k\varphi-\omega t\right)}\,r^{-\,1/2}\,\Psi^{-\,1/4}(r)\left(
\begin{array}{c}
\varrho^{\,-1/2}(r,\vartheta)\,\eta_{-}(t,r,\vartheta) \\
\bar{\varrho}^{\,-1/2}(r,\vartheta)\,\eta_{+}(t,r,\vartheta)
\end{array} \right), \quad \eta_{\pm}(t,r,\vartheta)=\left(
\begin{array}{c}
\eta_{\pm}^{(1)}(t,r,\vartheta) \\
\eta_{\pm}^{(2)}(t,r,\vartheta)
\end{array} \right),
\end{eqnarray}
with
\begin{equation}
    \varrho(r,\vartheta) = r+ia\cos\vartheta\,, \quad \bar{\varrho}(r,\vartheta) = r-ia\cos\vartheta\,,
\end{equation}
the four components of the Dirac equation referred to the Carter orthonormal frame acquire the following form in the slowly rotating Kerr black hole endowed with the axial mode of torsion:
\begin{align}
    &\biggl(\frac{r}{\sqrt{\Psi(r)}}+a\sin\vartheta\biggr)\partial_{t}\eta^{(1)}_{+}(t,r,\vartheta)+\frac{i}{r\sqrt{\Psi(r)}}\left(ak-\omega r^2\right)\eta_{+}^{(1)}(t,r,\vartheta)+r\sqrt{\Psi(r)}\,\partial_{r}\eta_{+}^{(2)}(t,r,\vartheta)-\frac{i}{2}\left(2\partial_{\vartheta}+\cot{\vartheta}\right)\eta_{+}^{(2)}(t,r,\vartheta)\nonumber\\
    &+i\left(k\csc{\vartheta}-a\omega\sin\vartheta\right)\eta_{+}^{(1)}(t,r,\vartheta)+\frac{i}{8r\sqrt{\Psi(r)}}\left(r^{2}S_{t}(t,r,\vartheta)+aS_{\varphi}(t,r,\vartheta)\right)\eta_{+}^{(1)}(t,r,\vartheta)+\frac{ir\sqrt{\Psi(r)}}{8}S_{r}(t,r,\vartheta)\eta_{+}^{(2)}(t,r,\vartheta)\nonumber\\
    &+\frac{1}{8}S_{\vartheta}(t,r,\vartheta)\eta_{+}^{(2)}(t,r,\vartheta)+\frac{i}{8}\left(a\sin\vartheta S_{t}(t,r,\vartheta)+\csc{\vartheta}S_{\varphi}(t,r,\vartheta)\right)\eta_{+}^{(1)}(t,r,\vartheta)+i\mu \bar{\varrho}(r,\vartheta)\,\eta^{(1)}_{-}(t,r,\vartheta)=0\,,\label{DiracTorsComp1}\\
    &\biggl(\frac{r}{\sqrt{\Psi(r)}}-a\sin\vartheta\biggr)\partial_{t}\eta^{(2)}_{+}(t,r,\vartheta)+\frac{i}{r\sqrt{\Psi(r)}}\left(ak-\omega r^{2}\right)\eta_{+}^{(2)}(t,r,\vartheta)+r\sqrt{\Psi(r)}\,\partial_{r}\eta_{+}^{(1)}(t,r,\vartheta)+\frac{i}{2}\left(2\partial_{\vartheta}+\cot{\vartheta}\right)\eta_{+}^{(1)}(t,r,\vartheta)\nonumber\\
    &-i\left(k\csc{\vartheta}-a\omega\sin\vartheta\right)\eta_{+}^{(2)}(t,r,\vartheta)+\frac{i}{8r\sqrt{\Psi(r)}}\left(r^{2}S_{t}(t,r,\vartheta)+aS_{\varphi}(t,r,\vartheta)\right)\eta_{+}^{(2)}(t,r,\vartheta)+\frac{ir\sqrt{\Psi(r)}}{8}S_{r}(t,r,\vartheta)\eta_{+}^{(1)}(t,r,\vartheta)\nonumber\\
    &-\frac{1}{8}S_{\vartheta}(t,r,\vartheta)\eta_{+}^{(1)}(t,r,\vartheta)-\frac{i}{8}\left(a\sin\vartheta S_{t}(t,r,\vartheta)+\csc{\vartheta}S_{\varphi}(t,r,\vartheta)\right)\eta_{+}^{(2)}(t,r,\vartheta)+i\mu \bar{\varrho}(r,\vartheta)\,\eta^{(2)}_{-}(t,r,\vartheta)=0\,,\label{DiracTorsComp2}\\
    &\biggl(\frac{r}{\sqrt{\Psi(r)}}-a\sin\vartheta\biggr)\partial_{t}\eta^{(1)}_{-}(t,r,\vartheta)+\frac{i}{r\sqrt{\Psi(r)}}\left(ak-\omega r^{2}\right)\eta_{-}^{(1)}(t,r,\vartheta)-r\sqrt{\Psi(r)}\,\partial_{r}\eta_{-}^{(2)}(t,r,\vartheta)+\frac{i}{2}\left(2\partial_{\vartheta}+\cot{\vartheta}\right)\eta_{-}^{(2)}(t,r,\vartheta)\nonumber\\
    &-i\left(k\csc{\vartheta}-a\omega\sin\vartheta\right)\eta_{-}^{(1)}(t,r,\vartheta)-\frac{i}{8r\sqrt{\Psi(r)}}\left(r^{2}S_{t}(t,r,\vartheta)+aS_{\varphi}(t,r,\vartheta)\right)\eta_{-}^{(1)}(t,r,\vartheta)+\frac{ir\sqrt{\Psi(r)}}{8}S_{r}(t,r,\vartheta)\eta_{-}^{(2)}(t,r,\vartheta)\nonumber\\
    &+\frac{1}{8}S_{\vartheta}(t,r,\vartheta)\eta_{-}^{(2)}(t,r,\vartheta)+\frac{i}{8}\left(a\sin\vartheta S_{t}(t,r,\vartheta)+\csc{\vartheta}S_{\varphi}(t,r,\vartheta)\right)\eta_{-}^{(1)}(t,r,\vartheta)+i\mu \varrho(r,\vartheta)\,\eta^{(1)}_{+}(t,r,\vartheta)=0\,,\label{DiracTorsComp3}\\
    &\biggl(\frac{r}{\sqrt{\Psi(r)}}+a\sin\vartheta\biggr)\partial_{t}\eta^{(2)}_{-}(t,r,\vartheta)+\frac{i}{r\sqrt{\Psi(r)}}\left(ak-\omega r^{2}\right)\eta_{-}^{(2)}(t,r,\vartheta)-r\sqrt{\Psi(r)}\,\partial_{r}\eta_{-}^{(1)}(t,r,\vartheta)-\frac{i}{2}\left(2\partial_{\vartheta}+\cot{\vartheta}\right)\eta_{-}^{(1)}(t,r,\vartheta)\nonumber\\
    &+i\left(k\csc{\vartheta}-a\omega\sin\vartheta\right)\eta_{-}^{(2)}(t,r,\vartheta)-\frac{i}{8r\sqrt{\Psi(r)}}\left(r^{2}S_{t}(t,r,\vartheta)+aS_{\varphi}(t,r,\vartheta)\right)\eta_{-}^{(2)}(t,r,\vartheta)+\frac{ir\sqrt{\Psi(r)}}{8}S_{r}(t,r,\vartheta)\eta_{-}^{(1)}(t,r,\vartheta)\nonumber\\
    &-\frac{1}{8}S_{\vartheta}(t,r,\vartheta)\eta_{-}^{(1)}(t,r,\vartheta)-\frac{i}{8}\left(a\sin\vartheta S_{t}(t,r,\vartheta)+\csc{\vartheta}S_{\varphi}(t,r,\vartheta)\right)\eta_{-}^{(2)}(t,r,\vartheta)+i\mu \varrho(r,\vartheta)\,\eta^{(2)}_{+}(t,r,\vartheta)=0\,.\label{DiracTorsComp4}
\end{align}

Then, changing variables to
\begin{equation}
    H^{(1)}_{\pm}(t,r,\vartheta)=\eta_{\pm}^{(1)}(t,r,\vartheta)+\eta_{\pm}^{(2)}(t,r,\vartheta)\,, \quad H^{(2)}_{\pm}(t,r,\vartheta)=i\bigl(\eta_{\pm}^{(1)}(t,r,\vartheta)-\eta_{\pm}^{(2)}(t,r,\vartheta)\bigr)\,,
\end{equation}
the system of equations~\eqref{DiracTorsComp1}-\eqref{DiracTorsComp4} can be rewritten as:
\begin{align}
    &r\sqrt{\Psi(r)}\,\partial_{r}H_{+}^{(1)}(t,r,\vartheta)+\frac{i}{8r\sqrt{\Psi(r)}}\left[8\left(ak-\omega r^2\right)+r^2\left(S_{t}(t,r,\vartheta)+\Psi(r)S_{r}(t,r,\vartheta)\right)+aS_{\varphi}(t,r,\vartheta)\right]H_{+}^{(1)}(t,r,\vartheta)\nonumber\\
    &+\partial_{\vartheta}H_{+}^{(2)}(t,r,\vartheta)+\frac{1}{8}\left[4\cot{\vartheta}+8\left(k\csc{\vartheta}-a\omega\sin\vartheta\right)+iS_{\vartheta}(t,r,\vartheta)+\left(aS_{t}(t,r,\vartheta)\sin\vartheta+S_{\varphi}(t,r,\vartheta)\csc{\vartheta}\right)\right]H_{+}^{(2)}(t,r,\vartheta)\nonumber\\
    &+\frac{r}{\sqrt{\Psi(r)}}\,\partial_{t}H^{(1)}_{+}(t,r,\vartheta)-ia\sin\vartheta\,\partial_{t}H^{(2)}_{+}(t,r,\vartheta)+i\mu\bar{\varrho}(r,\vartheta)H^{(1)}_{-}(t,r,\vartheta)=0\,,\label{DiracTorsCompNewVar1}\\
    &r\sqrt{\Psi(r)}\,\partial_{r}H_{+}^{(2)}(t,r,\vartheta)-\frac{i}{8r\sqrt{\Psi(r)}}\left[8\left(ak-\omega r^2\right)+r^{2}\left(S_{t}(t,r,\vartheta)-\Psi(r)S_{r}(t,r,\vartheta)\right)+aS_{\varphi}(t,r,\vartheta)\right]H_{+}^{(2)}(t,r,\vartheta)\nonumber\\
    &-\partial_{\vartheta}H_{+}^{(1)}(t,r,\vartheta)-\frac{1}{8}\left[4\cot{\vartheta}-8\left(k\csc{\vartheta}-a\omega\sin\vartheta\right)+iS_{\vartheta}(t,r,\vartheta)-\left(aS_{t}(t,r,\vartheta)\sin\vartheta+S_{\varphi}(t,r,\vartheta)\csc{\vartheta}\right)\right]H_{+}^{(1)}(t,r,\vartheta)\nonumber\\
    &-\frac{r}{\sqrt{\Psi(r)}}\,\partial_{t}H^{(2)}_{+}(t,r,\vartheta)-ia\sin\vartheta\,\partial_{t}H^{(1)}_{+}(t,r,\vartheta)-i\mu\bar{\varrho}(r,\vartheta)H^{(2)}_{-}(t,r,\vartheta)=0\,,\label{DiracTorsCompNewVar2}\\
    &r\sqrt{\Psi(r)}\,\partial_{r}H_{-}^{(1)}(t,r,\vartheta)-\frac{i}{8r\sqrt{\Psi(r)}}\left[8\left(ak-\omega r^2\right)-r^{2}\left(S_{t}(t,r,\vartheta)-\Psi(r)S_{r}(t,r,\vartheta)\right)-aS_{\varphi}(t,r,\vartheta)\right]H_{-}^{(1)}(t,r,\vartheta)\nonumber\\
    &+\partial_{\vartheta}H_{-}^{(2)}(t,r,\vartheta)+\frac{1}{8}\left[4\cot{\vartheta}+8\left(k\csc{\vartheta}-a\omega\sin\vartheta\right)-iS_{\vartheta}(t,r,\vartheta)-\left(aS_{t}(t,r,\vartheta)\sin\vartheta+S_{\varphi}(t,r,\vartheta)\csc{\vartheta}\right)\right]H_{-}^{(2)}(t,r,\vartheta)\nonumber\\
    &-\frac{r}{\sqrt{\Psi(r)}}\,\partial_{t}H^{(1)}_{-}(t,r,\vartheta)-ia\sin\vartheta\,\partial_{t}H^{(2)}_{-}(t,r,\vartheta)-i\mu\varrho(r,\vartheta)H^{(1)}_{+}(t,r,\vartheta)=0\,,\label{DiracTorsCompNewVar3}\\
    &r\sqrt{\Psi(r)}\,\partial_{r}H_{-}^{(2)}(t,r,\vartheta)+\frac{i}{8r\sqrt{\Psi(r)}}\left[8\left(ak-\omega r^2\right)-r^{2}\left(S_{t}(t,r,\vartheta)+\Psi(r)S_{r}(t,r,\vartheta)\right)-aS_{\varphi}(t,r,\vartheta)\right]H_{-}^{(2)}(t,r,\vartheta)\nonumber\\
    &-\partial_{\vartheta}H_{-}^{(1)}(t,r,\vartheta)-\frac{1}{8}\left[4\cot{\vartheta}-8\left(k\csc{\vartheta}-a\omega\sin\vartheta\right)-iS_{\vartheta}(t,r,\vartheta)+\left(aS_{t}(t,r,\vartheta)\sin\vartheta+S_{\varphi}(t,r,\vartheta)\csc{\vartheta}\right)\right]H_{-}^{(1)}(t,r,\vartheta)\nonumber\\
    &+\frac{r}{\sqrt{\Psi(r)}}\,\partial_{t}H^{(2)}_{-}(t,r,\vartheta)-ia\sin\vartheta\,\partial_{t}H^{(1)}_{-}(t,r,\vartheta)+i\mu\varrho(r,\vartheta)H^{(2)}_{+}(t,r,\vartheta)=0\,.\label{DiracTorsCompNewVar4}
\end{align}

Thereby, considering the multipolar expansion
\begin{align}
    H^{(1)}_{+}(t,r,\vartheta)&=R_{1}(t,r)S_{1}(\vartheta)+a\bigl(R^{(+)}_{1}(t,r)S^{(+)}_{1}(\vartheta)+R^{(-)}_{1}(t,r)S^{(-)}_{1}(\vartheta)\bigr)\,,\\
    H^{(2)}_{+}(t,r,\vartheta)&=R_{2}(t,r)S_{2}(\vartheta)+a\bigl(R^{(+)}_{2}(t,r)S^{(+)}_{2}(\vartheta)+R^{(-)}_{2}(t,r)S^{(-)}_{2}(\vartheta)\bigr)\,,\\
    H^{(1)}_{-}(t,r,\vartheta)&=R_{3}(t,r)S_{1}(\vartheta)+a\bigl(R^{(+)}_{3}(t,r)S^{(+)}_{1}(\vartheta)+R^{(-)}_{3}(t,r)S^{(-)}_{1}(\vartheta)\bigr)\,,\\
    H^{(2)}_{-}(t,r,\vartheta)&=R_{4}(t,r)S_{2}(\vartheta)+a\bigl(R^{(+)}_{4}(t,r)S^{(+)}_{2}(\vartheta)+R^{(-)}_{4}(t,r)S^{(-)}_{2}(\vartheta)\bigr)\,,
\end{align}
the Dirac equation describing the massive fermion in the presence of torsion gives rise to the following coupled time-radial equations
\begin{align}
    &r\sqrt{\Psi(r)}\,\partial_{r}R_{1}(t,r)+\frac{r}{\sqrt{\Psi(r)}}\,\partial_{t}R_{1}(t,r)+\frac{i}{r\sqrt{\Psi(r)}}\left(ak-\omega r^{2}\right)R_{1}(t,r)\nonumber\\
    &\quad=\lambda R_{2}(t,r)-i\mu\Bigl(r-\frac{2iak}{4\lambda^{2}-1}\Bigr)R_{3}(t,r)\,,\label{Rad1}\\
    &r\sqrt{\Psi(r)}\,\partial_{r}R_{2}(t,r)-\frac{r}{\sqrt{\Psi(r)}}\,\partial_{t}R_{2}(t,r)-\frac{i}{2r\sqrt{\Psi(r)}}\left[2\left(ak-\omega r^{2}\right)-3N_{1}\kappa_{\rm s}r+6af(t,r)\right]R_{2}(t,r)\nonumber\\
    &\quad=\lambda R_{1}(t,r)+i\mu\Bigl(r+\frac{2iak}{4\lambda^{2}-1}\Bigr)R_{4}(t,r)\,,\label{Rad2}\\
    &r\sqrt{\Psi(r)}\,\partial_{r}R_{3}(t,r)-\frac{r}{\sqrt{\Psi(r)}}\,\partial_{t}R_{3}(t,r)-\frac{i}{2r\sqrt{\Psi(r)}}\left[2\left(ak-\omega r^{2}\right)+3N_{1}\kappa_{\rm s}r-6af(t,r)\right]R_{3}(t,r)\nonumber\\
    &\quad=\lambda R_{4}(t,r)+i\mu\Bigl(r+\frac{2iak}{4\lambda^{2}-1}\Bigr)R_{1}(t,r)\,,\label{Rad3}\\
    &r\sqrt{\Psi(r)}\,\partial_{r}R_{4}(t,r)+\frac{r}{\sqrt{\Psi(r)}}\,\partial_{t}R_{4}(t,r)+\frac{i}{r\sqrt{\Psi(r)}}\left(ak-\omega r^{2}\right)R_{4}(t,r)\nonumber\\
    &\quad=\lambda R_{3}(t,r)-i\mu\Bigl(r-\frac{2iak}{4\lambda^{2}-1}\Bigr)R_{2}(t,r)\,,\label{Rad4}\\
    &r\sqrt{\Psi(r)}\,\partial_{r}R^{(+)}_{1}(t,r)+\frac{r}{\sqrt{\Psi(r)}}\,\partial_{t}R^{(+)}_{1}(t,r)-\frac{i\omega r}{\sqrt{\Psi(r)}}R^{(+)}_{1}(t,r)\nonumber\\
    &\quad=\left(\lambda-1\right)R^{(+)}_{2}(t,r)-i\mu rR^{(+)}_{3}(t,r)-\frac{\mu}{2}R_{3}(t,r)\,,\label{RadPlus1}\\
    &r\sqrt{\Psi(r)}\,\partial_{r}R^{(+)}_{2}(t,r)-\frac{r}{\sqrt{\Psi(r)}}\,\partial_{t}R^{(+)}_{2}(t,r)+\biggl(\frac{i\omega r}{\sqrt{\Psi(r)}}+\frac{3iN_{1}\kappa_{\rm s}}{2\sqrt{\Psi(r)}}\biggr)R^{(+)}_{2}(t,r)\nonumber\\
    &\quad=\left(\lambda-1\right)R^{(+)}_{1}(t,r)+i\mu rR^{(+)}_{4}(t,r)+\frac{\mu}{2}R_{4}(t,r)\,,\label{RadPlus2}\\
    &r\sqrt{\Psi(r)}\,\partial_{r}R^{(+)}_{3}(t,r)-\frac{r}{\sqrt{\Psi(r)}}\,\partial_{t}R^{(+)}_{3}(t,r)+\biggl(\frac{i\omega r}{\sqrt{\Psi(r)}}-\frac{3iN_{1}\kappa_{\rm s}}{2\sqrt{\Psi(r)}}\biggr)R^{(+)}_{3}(t,r)\nonumber\\
    &\quad=\left(\lambda-1\right)R^{(+)}_{4}(t,r)+i\mu rR^{(+)}_{1}(t,r)-\frac{\mu}{2}R_{1}(t,r)\,,\label{RadPlus3}\\
    &r\sqrt{\Psi(r)}\,\partial_{r}R^{(+)}_{4}(t,r)+\frac{r}{\sqrt{\Psi(r)}}\,\partial_{t}R^{(+)}_{4}(t,r)-\frac{i\omega r}{\sqrt{\Psi(r)}}R^{(+)}_{4}(t,r)\nonumber\\
    &\quad=\left(\lambda-1\right)R^{(+)}_{3}(t,r)-i\mu rR^{(+)}_{2}(t,r)+\frac{\mu}{2}R_{2}(t,r)\,,\label{RadPlus4}\\
    &r\sqrt{\Psi(r)}\,\partial_{r}R^{(-)}_{1}(t,r)+\frac{r}{\sqrt{\Psi(r)}}\,\partial_{t}R^{(-)}_{1}(t,r)-\frac{i\omega r}{\sqrt{\Psi(r)}}R^{(-)}_{1}(t,r)\nonumber\\
    &\quad=\left(\lambda+1\right)R^{(-)}_{2}(t,r)-i\mu rR^{(-)}_{3}(t,r)-\frac{\mu}{2}R_{3}(t,r)\,,\label{RadMinus1}\\
    &r\sqrt{\Psi(r)}\,\partial_{r}R^{(-)}_{2}(t,r)-\frac{r}{\sqrt{\Psi(r)}}\,\partial_{t}R^{(-)}_{2}(t,r)+\biggl(\frac{i\omega r}{\sqrt{\Psi(r)}}+\frac{3iN_{1}\kappa_{\rm s}}{2\sqrt{\Psi(r)}}\biggr)R^{(-)}_{2}(t,r)\nonumber\\
    &\quad=\left(\lambda+1\right)R^{(-)}_{1}(t,r)+i\mu rR^{(-)}_{4}(t,r)+\frac{\mu}{2}R_{4}(t,r)\,,\label{RadMinus2}\\
    &r\sqrt{\Psi(r)}\,\partial_{r}R^{(-)}_{3}(t,r)-\frac{r}{\sqrt{\Psi(r)}}\,\partial_{t}R^{(-)}_{3}(t,r)+\biggl(\frac{i\omega r}{\sqrt{\Psi(r)}}-\frac{3iN_{1}\kappa_{\rm s}}{2\sqrt{\Psi(r)}}\biggr)R^{(-)}_{3}(t,r)\nonumber\\
    &\quad=\left(\lambda+1\right)R^{(-)}_{4}(t,r)+i\mu rR^{(-)}_{1}(t,r)-\frac{\mu}{2}R_{1}(t,r)\,,\label{RadMinus3}\\
    &r\sqrt{\Psi(r)}\,\partial_{r}R^{(-)}_{4}(t,r)+\frac{r}{\sqrt{\Psi(r)}}\,\partial_{t}R^{(-)}_{4}(t,r)-\frac{i\omega r}{\sqrt{\Psi(r)}}R^{(-)}_{4}(t,r)\nonumber\\
    &\quad=\left(\lambda+1\right)R^{(-)}_{3}(t,r)-i\mu rR^{(-)}_{2}(t,r)+\frac{\mu}{2}R_{2}(t,r)\,,\label{RadMinus4}
\end{align}
as well as to the following angular equations
\begin{align}
    &S'_{2}(\vartheta)+\frac{1}{2}\left[\cot{\vartheta}+2\left(k\csc{\vartheta}-a\omega\sin\vartheta\right)\right]S_{2}(\vartheta)=-\,\lambda S_{1}(\vartheta)\,,\label{angular1MasslessSol}\\
    &S'_{1}(\vartheta)+\frac{1}{2}\left[\cot{\vartheta}-2\left(k\csc{\vartheta}-a\omega\sin\vartheta\right)\right]S_{1}(\vartheta)=\lambda S_{2}(\vartheta)\,,\label{angular2MasslessSol}
\end{align}
with the remaining angular functions satisfying
\begin{align}
    S^{(+)}_{1}(\vartheta)&=S_{1}(\vartheta)\cos\vartheta-S_{2}(\vartheta)\sin\vartheta+\frac{2k}{1-2\lambda}S_{1}(\vartheta)\,,\label{SplusExplicit1}\\
    S^{(+)}_{2}(\vartheta)&=S_{2}(\vartheta)\cos\vartheta+S_{1}(\vartheta)\sin\vartheta-\frac{2k}{1-2\lambda}S_{2}(\vartheta)\,,\label{SplusExplicit2}\\
    S^{(-)}_{1}(\vartheta)&=S_{1}(\vartheta)\cos\vartheta+S_{2}(\vartheta)\sin\vartheta+\frac{2k}{1+2\lambda}S_{1}(\vartheta)\,,\label{SminusExplicit1}\\
    S^{(-)}_{2}(\vartheta)&=S_{2}(\vartheta)\cos\vartheta-S_{1}(\vartheta)\sin\vartheta-\frac{2k}{1+2\lambda}S_{2}(\vartheta)\,,\label{SminusExplicit2}
\end{align}
$\lambda$ being a constant parameter representing the eigenvalue of Eqs.~\eqref{angular1MasslessSol}-\eqref{angular2MasslessSol}.

\section{Nonstationary solutions of the Dirac equation}\label{sec:sol}

In the multipolar expansion of the Dirac spinor in the slowly rotating background, the angular equations~\eqref{angular1MasslessSol}-\eqref{angular2MasslessSol} involve neither the radial coordinate nor any contribution from torsion, so that their solutions are the same throughout the space-time and are given by the polar-dependent part of the spin-weighted spheroidal harmonics~\cite{Newman:1966ub,Goldberg:1966uu,Teukolsky:1973ha,breuer1977some,Berti:2005gp}, whereas the angular functions of the neighbouring multipoles are determined by them through Eqs.~\eqref{SplusExplicit1}-\eqref{SminusExplicit2}. Therefore, the effects of torsion as well as those of the mass parameter are described by the time-radial equations~\eqref{Rad1}-\eqref{RadMinus4}, which for vanishing spin charge and spin-orbit interaction reduce to the equations of the massive Dirac field in the slowly rotating Kerr black hole of GR. Hence, in the following subsections we shall solve these equations in the presence of torsion to leading order in the near-horizon and asymptotic regions, for frequencies larger and smaller than the mass parameter.

\subsection{Near-horizon region}\label{sec:sol1}

The system of time-radial equations expressed in tortoise coordinates $dr^{*}/dr=1/\Psi(r)$ takes at leading order the following form in the near-horizon region $r \approx r_{h}=2m$:
\begin{align}
    &\partial_{r^{*}}R_{1}(t,r^{*})+\partial_{t}R_{1}(t,r^{*})+i\left(\frac{ak}{2mr_{h}}-\omega\right)R_{1}(t,r^{*})=0\,,\\
    &\partial_{r^{*}}R_{2}(t,r^{*})-\partial_{t}R_{2}(t,r^{*})-i\left(\frac{ak}{2mr_{h}}-\omega-\frac{3N_{1}\kappa_{\rm s}}{2r_{h}}+\frac{3af(t,r_{h})}{2mr_{h}}\right)R_{2}(t,r^{*})=0\,,\\
    &\partial_{r^{*}}R_{3}(t,r^{*})-\partial_{t}R_{3}(t,r^{*})-i\left(\frac{ak}{2mr_{h}}-\omega+\frac{3N_{1}\kappa_{\rm s}}{2r_{h}}-\frac{3af(t,r_{h})}{2mr_{h}}\right)R_{3}(t,r^{*})=0\,,\\
    &\partial_{r^{*}}R_{4}(t,r^{*})+\partial_{t}R_{4}(t,r^{*})+i\left(\frac{ak}{2mr_{h}}-\omega\right)R_{4}(t,r^{*})=0\,,\\
    &\partial_{r^{*}}R^{(\pm)}_{1}(t,r^{*})+\partial_{t}R^{(\pm)}_{1}(t,r^{*})-i\omega R^{(\pm)}_{1}(t,r^{*})=0\,,\\
    &\partial_{r^{*}}R^{(\pm)}_{2}(t,r^{*})-\partial_{t}R^{(\pm)}_{2}(t,r^{*})+i\left(\omega+\frac{3N_{1}\kappa_{\rm s}}{2r_{h}}\right)R^{(\pm)}_{2}(t,r^{*})=0\,,\\
    &\partial_{r^{*}}R^{(\pm)}_{3}(t,r^{*})-\partial_{t}R^{(\pm)}_{3}(t,r^{*})+i\left(\omega-\frac{3N_{1}\kappa_{\rm s}}{2r_{h}}\right)R^{(\pm)}_{3}(t,r^{*})=0\,,\\
    &\partial_{r^{*}}R^{(\pm)}_{4}(t,r^{*})+\partial_{t}R^{(\pm)}_{4}(t,r^{*})-i\omega R^{(\pm)}_{4}(t,r^{*})=0\,,
\end{align}
whose single-mode solutions are:
\begin{align}
    R_{1}(t,r^{*})&=B_{1}\,e^{ir^{*}\Omega^{(0)}_{h}}\,,\label{0thsol1}\\
    R_{2}(t,r^{*})&=A_{2}\,e^{-\,ir^{*}\Omega^{(+)}_{h}(t,r^{*})}\,,\\
    R_{3}(t,r^{*})&=A_{3}\,e^{-\,ir^{*}\Omega^{(-)}_{h}(t,r^{*})}\,,\label{0thsol3}\\
    R_{4}(t,r^{*})&=B_{4}\,e^{ir^{*}\Omega^{(0)}_{h}}\,,\\
    R_{1}^{(\pm)}(t,r^{*})&=B^{(\pm)}_{1}\,e^{ir^{*}\omega}\,,\label{0thsol5}\\
    R_{2}^{(\pm)}(t,r^{*})&=A^{(\pm)}_{2}\,e^{-\,ir^{*}\left(\omega+3N_{1}\kappa_{\rm s}/(2r_{h})\right)}\,,\label{0thsol6}\\
    R_{3}^{(\pm)}(t,r^{*})&=A^{(\pm)}_{3}\,e^{-\,ir^{*}\left(\omega-3N_{1}\kappa_{\rm s}/(2r_{h})\right)}\,,\label{0thsol7}\\
    R^{(\pm)}_{4}(t,r^{*})&=B_{4}^{(\pm)}\,e^{ir^{*}\omega}\,,\label{0thsol8}
\end{align}
where
\begin{equation}
    \Omega^{(0)}_{h} = \omega-\frac{ak}{2mr_{h}}\,, \quad \Omega^{(\pm)}_{h}(t,r^{*})=\Omega^{(0)}_{h}\pm\frac{3}{2r_{h}}\biggl(N_{1}\kappa_{\rm s}-\frac{a}{mr^{*}}\int_{t}^{t+r^{*}}f(s,r_{h})\,ds\biggr)\,,
\end{equation}
and $A_{2}$, $A_{3}$, $A^{(\pm)}_{2}$, $A^{(\pm)}_{3}$, $B_{1}$, $B_{4}$, $B^{(\pm)}_{1}$ and $B^{(\pm)}_{4}$ are twelve constant parameters representing the amplitudes of the ingoing and outgoing modes, respectively.

Focusing then on the ingoing modes, we set $B_{1}=B_{4}=B^{(\pm)}_{1}=B^{(\pm)}_{4}=0$, so that the first contributions of these modes to the functions $R_{1}(t,r^{*})$, $R_{4}(t,r^{*})$, $R^{(\pm)}_{1}(t,r^{*})$ and $R^{(\pm)}_{4}(t,r^{*})$ in the near-horizon region are described by the nonstationary equations
\begin{align}
    &\partial_{r^{*}}R_{1}(t,r^{*})+\partial_{t}R_{1}(t,r^{*})-i\Omega^{(0)}_{h}R_{1}(t,r^{*})\nonumber\\
    &\quad=\frac{\sqrt{\Psi(r^{*})}}{r_{h}}\biggl[\lambda A_{2}\,e^{-\,ir^{*}\Omega^{(+)}_{h}(t,r^{*})}-i\mu\Bigl(r_{h}-\frac{2iak}{4\lambda^{2}-1}\Bigr)A_{3}\,e^{-\,ir^{*}\Omega^{(-)}_{h}(t,r^{*})}\biggr]\,,\\
    &\partial_{r^{*}}R_{4}(t,r^{*})+\partial_{t}R_{4}(t,r^{*})-i\Omega^{(0)}_{h}R_{4}(t,r^{*})\nonumber\\
    &\quad=\frac{\sqrt{\Psi(r^{*})}}{r_{h}}\biggl[\lambda A_{3}\,e^{-\,ir^{*}\Omega^{(-)}_{h}(t,r^{*})}-i\mu\Bigl(r_{h}-\frac{2iak}{4\lambda^{2}-1}\Bigr)A_{2}\,e^{-\,ir^{*}\Omega^{(+)}_{h}(t,r^{*})}\biggr]\,,\\
    &\partial_{r^{*}}R^{(\pm)}_{1}(t,r^{*})+\partial_{t}R^{(\pm)}_{1}(t,r^{*})-i\omega R^{(\pm)}_{1}(t,r^{*})\nonumber\\
    &\quad=\frac{\sqrt{\Psi(r^{*})}}{r_{h}}\biggl[\left(\lambda\mp1\right)A^{(\pm)}_{2}\,e^{-\,ir^{*}\left(\omega+3N_{1}\kappa_{\rm s}/(2r_{h})\right)}-i\mu r_{h}A^{(\pm)}_{3}\,e^{-\,ir^{*}\left(\omega-3N_{1}\kappa_{\rm s}/(2r_{h})\right)}-\frac{\mu}{2}A_{3}\,e^{-\,ir^{*}\Omega^{(-)}_{h}(t,r^{*})}\biggr]\,,\\
    &\partial_{r^{*}}R^{(\pm)}_{4}(t,r^{*})+\partial_{t}R^{(\pm)}_{4}(t,r^{*})-i\omega R^{(\pm)}_{4}(t,r^{*})\nonumber\\
    &\quad=\frac{\sqrt{\Psi(r^{*})}}{r_{h}}\biggl[\left(\lambda\mp1\right)A^{(\pm)}_{3}\,e^{-\,ir^{*}\left(\omega-3N_{1}\kappa_{\rm s}/(2r_{h})\right)}-i\mu r_{h}A^{(\pm)}_{2}\,e^{-\,ir^{*}\left(\omega+3N_{1}\kappa_{\rm s}/(2r_{h})\right)}+\frac{\mu}{2}A_{2}\,e^{-\,ir^{*}\Omega^{(+)}_{h}(t,r^{*})}\biggr]\,,
\end{align}
which provide the solutions:
\begin{align}
    R_{1}(t,r^{*})&=\frac{1}{r_h}\int_{0}^{\infty} e^{i\Omega^{(0)}_{h}\sigma}\sqrt{\Psi(r^{*}\!-\sigma)}\Bigl[\lambda R_{2}(t-\sigma,r^{*}\!-\sigma)-i\mu\Bigl(r_{h}-\frac{2iak}{4\lambda^{2}-1}\Bigr)R_{3}(t-\sigma,r^{*}\!-\sigma)\Bigr]d\sigma\,,\label{R1sol}\\
    R_{4}(t,r^{*})&=\frac{1}{r_h}\int_{0}^{\infty} e^{i\Omega^{(0)}_{h}\sigma}\sqrt{\Psi(r^{*}\!-\sigma)}\Bigl[\lambda R_{3}(t-\sigma,r^{*}\!-\sigma)-i\mu\Bigl(r_{h}-\frac{2iak}{4\lambda^{2}-1}\Bigr)R_{2}(t-\sigma,r^{*}\!-\sigma)\Bigr]d\sigma\,,\label{R4sol}\\
    R^{(\pm)}_{1}(t,r^{*})&=\frac{1}{r_h}\int_{0}^{\infty} e^{i\omega\sigma}\sqrt{\Psi(r^{*}\!-\sigma)}\Bigl[\left(\lambda\mp 1\right) R^{(\pm)}_{2}(t-\sigma,r^{*}\!-\sigma)-i\mu r_{h}R^{(\pm)}_{3}(t-\sigma,r^{*}\!-\sigma)-\frac{\mu}{2}R_{3}(t-\sigma,r^{*}\!-\sigma)\Bigr]d\sigma\,,\label{R1plussol}\\
    R^{(\pm)}_{4}(t,r^{*})&=\frac{1}{r_h}\int_{0}^{\infty} e^{i\omega\sigma}\sqrt{\Psi(r^{*}\!-\sigma)}\Bigl[\left(\lambda\mp 1\right) R^{(\pm)}_{3}(t-\sigma,r^{*}\!-\sigma)-i\mu r_{h}R^{(\pm)}_{2}(t-\sigma,r^{*}\!-\sigma)+\frac{\mu}{2}R_{2}(t-\sigma,r^{*}\!-\sigma)\Bigr]d\sigma\,.\label{R4plussol}
\end{align}
Re-expressing the metric function in tortoise coordinates as
\begin{equation}
    \Psi(r^{*})=\frac{r_{h}}{r(r^{*})}\,e^{\left(r^{*}\!-r(r^{*})\right)/r_{h}}\,,
\end{equation}
Expressions~\eqref{R1sol}-\eqref{R4plussol} are equivalent to
\begin{align}
    R_{1}(t,r^{*})&=\frac{\sqrt{\Psi(r^{*})}}{r_h}\int_{0}^{\infty} e^{(i\Omega^{(0)}_{h}-g_{h})\mkern1.5mu\sigma}\ell(r^{*}\!,\sigma)\Bigl[\lambda R_{2}(t-\sigma,r^{*}\!-\sigma)-i\mu\Bigl(r_{h}-\frac{2iak}{4\lambda^2-1}\Bigr)R_{3}(t-\sigma,r^{*}\!-\sigma)\Bigr]d\sigma\,,\\
    R_{4}(t,r^{*})&=\frac{\sqrt{\Psi(r^{*})}}{r_h}\int_{0}^{\infty} e^{(i\Omega^{(0)}_{h}-g_{h})\mkern1.5mu\sigma}\ell(r^{*}\!,\sigma)\Bigl[\lambda R_{3}(t-\sigma,r^{*}\!-\sigma)-i\mu\Bigl(r_{h}-\frac{2iak}{4\lambda^2-1}\Bigr)R_{2}(t-\sigma,r^{*}\!-\sigma)\Bigr]d\sigma\,,\\
    R^{(\pm)}_{1}(t,r^{*})&=\frac{\sqrt{\Psi(r^{*})}}{r_h}\int_{0}^{\infty} e^{(i\omega-g_{h})\mkern1.5mu\sigma}\ell(r^{*}\!,\sigma)\Bigl[\left(\lambda\mp 1\right)R^{(\pm)}_{2}(t-\sigma,r^{*}\!-\sigma)-i\mu r_{h}R^{(\pm)}_{3}(t-\sigma,r^{*}\!-\sigma)-\frac{\mu}{2}R_{3}(t-\sigma,r^{*}\!-\sigma)\Bigr]d\sigma\,,\\
    R^{(\pm)}_{4}(t,r^{*})&=\frac{\sqrt{\Psi(r^{*})}}{r_h}\int_{0}^{\infty} e^{(i\omega-g_{h})\mkern1.5mu\sigma}\ell(r^{*}\!,\sigma)\Bigl[\left(\lambda\mp 1\right)R^{(\pm)}_{3}(t-\sigma,r^{*}\!-\sigma)-i\mu r_{h}R^{(\pm)}_{2}(t-\sigma,r^{*}\!-\sigma)+\frac{\mu}{2}R_{2}(t-\sigma,r^{*}\!-\sigma)\Bigr]d\sigma\,,
\end{align}
where
\begin{equation}
    g_{h} = \frac{1}{2r_{h}} \,, \quad \ell(r^{*}\!,\sigma) = \sqrt{\frac{r(r^{*})}{r(r^{*}\!-\sigma)}}\,e^{\,g_{h}\left(r(r^{*})-r(r^{*}\!-\sigma)\right)} \approx 1+\Psi(r^{*})-\Psi(r^{*}\!-\sigma)\,.
\end{equation}
Thereby, neglecting the corrections of order $\mathcal{O}(\Psi)$ from the function $\ell(r^{*}\!,\sigma)$ near the event horizon, the twelve nonstationary solutions of the ingoing modes take the form:
\begin{align}
    R_{1}(t,r^{*})&=\frac{\sqrt{\Psi(r^{*})}}{r_h}\int_{0}^{\infty} e^{(i\Omega^{(0)}_{h}-g_{h})\mkern1.5mu\sigma}\Bigl[\lambda R_{2}(t-\sigma,r^{*}\!-\sigma)-i\mu\Bigl(r_{h}-\frac{2iak}{4\lambda^2-1}\Bigr)R_{3}(t-\sigma,r^{*}\!-\sigma)\Bigr]d\sigma\,,\label{NHsol_1}\\
    R_{2}(t,r^{*})&=A_{2}\,e^{-\,ir^{*}\Omega^{(+)}_{h}(t,r^{*})}\,,\label{NHsol_2}\\
    R_{3}(t,r^{*})&=A_{3}\,e^{-\,ir^{*}\Omega^{(-)}_{h}(t,r^{*})}\,,\label{NHsol_3}\\
    R_{4}(t,r^{*})&=\frac{\sqrt{\Psi(r^{*})}}{r_h}\int_{0}^{\infty} e^{(i\Omega^{(0)}_{h}-g_{h})\mkern1.5mu\sigma}\Bigl[\lambda R_{3}(t-\sigma,r^{*}\!-\sigma)-i\mu\Bigl(r_{h}-\frac{2iak}{4\lambda^2-1}\Bigr)R_{2}(t-\sigma,r^{*}\!-\sigma)\Bigr]d\sigma\,,\label{NHsol_4}\\
    R^{(\pm)}_{1}(t,r^{*})&=\frac{\sqrt{\Psi(r^{*})}}{r_h}\int_{0}^{\infty} e^{(i\omega-g_{h})\mkern1.5mu\sigma}\Bigl[\left(\lambda\mp 1\right)R^{(\pm)}_{2}(t-\sigma,r^{*}\!-\sigma)-i\mu r_{h}R^{(\pm)}_{3}(t-\sigma,r^{*}\!-\sigma)-\frac{\mu}{2}R_{3}(t-\sigma,r^{*}\!-\sigma)\Bigr]d\sigma\,,\label{NHsolpm1}\\
    R_{2}^{(\pm)}(t,r^{*})&=A^{(\pm)}_{2}\,e^{-\,ir^{*}\left(\omega+3N_{1}\kappa_{\rm s}/(2r_{h})\right)}\,,\label{NHsolpm2}\\
    R_{3}^{(\pm)}(t,r^{*})&=A^{(\pm)}_{3}\,e^{-\,ir^{*}\left(\omega-3N_{1}\kappa_{\rm s}/(2r_{h})\right)}\,,\label{NHsolpm3}\\
    R^{(\pm)}_{4}(t,r^{*})&=\frac{\sqrt{\Psi(r^{*})}}{r_h}\int_{0}^{\infty} e^{(i\omega-g_{h})\mkern1.5mu\sigma}\Bigl[\left(\lambda\mp 1\right)R^{(\pm)}_{3}(t-\sigma,r^{*}\!-\sigma)-i\mu r_{h}R^{(\pm)}_{2}(t-\sigma,r^{*}\!-\sigma)+\frac{\mu}{2}R_{2}(t-\sigma,r^{*}\!-\sigma)\Bigr]d\sigma\,.\label{NHsolpm4}
\end{align}

Hence, in contrast to the standard case of GR, the ingoing modes of the two chiral components of the Dirac field experience opposite frequency shifts as a result of their interaction with the axial mode of torsion, while the spin-orbit interaction described by the function $f(t,r_{h})$ induces further nonstationary effects. This chiral asymmetry reflects the fact that the axial mode of torsion is coupled to the intrinsic spin of the Dirac field, rather than to its electric charge. Thus, it acts in opposite ways on spins that are respectively parallel and antiparallel to the direction of motion.

\subsection{Asymptotic region}\label{sec:sol2}

In order to describe the Dirac field far from the black hole, we evaluate Eqs.~\eqref{Rad1}-\eqref{RadMinus4} in the asymptotic region $r \to \infty$, which take the following form in tortoise coordinates:
\begin{align}
    &\partial_{r^{*}}R_{1}(t,r^{*})+\partial_{t}R_{1}(t,r^{*})-i\omega R_{1}(t,r^{*})=-\,i\mu\biggl(1-\frac{r_{h}}{2r(r^{*})}\biggr)R_{3}(t,r^{*})\,,\label{rad1MassiveInf}\\
    &\partial_{r^{*}}R_{2}(t,r^{*})-\partial_{t}R_{2}(t,r^{*})+i\left(\omega+\frac{3N_{1}\kappa_{\rm s}}{2r(r^{*})}-\frac{3af(t,r(r^{*}))}{r^{2}(r^{*})}\right)R_{2}(t,r^{*})=i\mu\biggl(1-\frac{r_{h}}{2r(r^{*})}\biggr)R_{4}(t,r^{*})\,,\label{rad2MassiveInf}\\
    &\partial_{r^{*}}R_{3}(t,r^{*})-\partial_{t}R_{3}(t,r^{*})+i\left(\omega-\frac{3N_{1}\kappa_{\rm s}}{2r(r^{*})}+\frac{3af(t,r(r^{*}))}{r^{2}(r^{*})}\right)R_{3}(t,r^{*})=i\mu\biggl(1-\frac{r_{h}}{2r(r^{*})}\biggr)R_{1}(t,r^{*})\,,\label{rad3MassiveInf}\\
    &\partial_{r^{*}}R_{4}(t,r^{*})+\partial_{t}R_{4}(t,r^{*})-i\omega R_{4}(t,r^{*})=-\,i\mu\biggl(1-\frac{r_{h}}{2r(r^{*})}\biggr)R_{2}(t,r^{*})\,,\label{rad4MassiveInf}\\
    &\partial_{r^{*}}R^{(\pm)}_{1}(t,r^{*})+\partial_{t}R^{(\pm)}_{1}(t,r^{*})-i\omega R^{(\pm)}_{1}(t,r^{*})=-\,i\mu\biggl(1-\frac{r_{h}}{2r(r^{*})}\biggr)R^{(\pm)}_{3}(t,r^{*})\,,\label{radpm1MassiveInf}\\
    &\partial_{r^{*}}R^{(\pm)}_{2}(t,r^{*})-\partial_{t}R^{(\pm)}_{2}(t,r^{*})+i\left(\omega+\frac{3N_{1}\kappa_{\rm s}}{2r(r^{*})}\right)R^{(\pm)}_{2}(t,r^{*})=i\mu\biggl(1-\frac{r_{h}}{2r(r^{*})}\biggr)R^{(\pm)}_{4}(t,r^{*})\,,\label{radpm2MassiveInf}\\
    &\partial_{r^{*}}R^{(\pm)}_{3}(t,r^{*})-\partial_{t}R^{(\pm)}_{3}(t,r^{*})+i\left(\omega-\frac{3N_{1}\kappa_{\rm s}}{2r(r^{*})}\right)R^{(\pm)}_{3}(t,r^{*})=i\mu\biggl(1-\frac{r_{h}}{2r(r^{*})}\biggr)R^{(\pm)}_{1}(t,r^{*})\,,\label{radpm3MassiveInf}\\
    &\partial_{r^{*}}R^{(\pm)}_{4}(t,r^{*})+\partial_{t}R^{(\pm)}_{4}(t,r^{*})-i\omega R^{(\pm)}_{4}(t,r^{*})=-\,i\mu\biggl(1-\frac{r_{h}}{2r(r^{*})}\biggr)R^{(\pm)}_{2}(t,r^{*})\,.\label{radpm4MassiveInf}
\end{align}

In this region, the waves propagating inwards from spatial infinity and the part of them that is scattered back by the black hole to spatial infinity, namely the reflected waves, are characterised by frequencies larger than the mass of the Dirac fermion and are not represented by separate functions, since every massive wave involves the two chiral components of its pair. Specifically, the functions $R_{1}(t,r^{*})$ and $R_{3}(t,r^{*})$, associated with the angular function $S_{1}(\vartheta)$ in the spinor components $H^{(1)}_{+}(t,r,\vartheta)$ and $H^{(1)}_{-}(t,r,\vartheta)$ with spin parallel to the outward radial direction, form the pair coupled by the mass terms in Eqs.~\eqref{rad1MassiveInf} and~\eqref{rad3MassiveInf}. Likewise, the functions $R_{2}(t,r^{*})$ and $R_{4}(t,r^{*})$, associated with the angular function $S_{2}(\vartheta)$ in the spinor components $H^{(2)}_{+}(t,r,\vartheta)$ and $H^{(2)}_{-}(t,r,\vartheta)$ with spin antiparallel to the outward radial direction, form the pair coupled by the mass terms in Eqs.~\eqref{rad2MassiveInf} and~\eqref{rad4MassiveInf}. Thereby, for frequencies larger than the mass parameter and in the approximation of slowly varying amplitudes
\begin{align}
    \Biggl|\frac{\partial_{t}C_{2}\bigl(t+\omega r^{*}/\sqrt{\omega^{2}-\mu^{2}}\bigr)}{C_{2}\bigl(t+\omega r^{*}/\sqrt{\omega^{2}-\mu^{2}}\bigr)}\Biggr| & \ll \sqrt{\omega^{2}-\mu^{2}}\,, \quad \Biggl|\frac{\partial_{t}C_{3}\bigl(t+\omega r^{*}/\sqrt{\omega^{2}-\mu^{2}}\bigr)}{C_{3}\bigl(t+\omega r^{*}/\sqrt{\omega^{2}-\mu^{2}}\bigr)}\Biggr| \ll \sqrt{\omega^{2}-\mu^{2}}\,,\\
    \Biggl|\frac{\partial_{t}D_{1}\bigl(t-\omega r^{*}/\sqrt{\omega^{2}-\mu^{2}}\bigr)}{D_{1}\bigl(t-\omega r^{*}/\sqrt{\omega^{2}-\mu^{2}}\bigr)}\Biggr| & \ll \sqrt{\omega^{2}-\mu^{2}}\,, \quad \Biggl|\frac{\partial_{t}D_{4}\bigl(t-\omega r^{*}/\sqrt{\omega^{2}-\mu^{2}}\bigr)}{D_{4}\bigl(t-\omega r^{*}/\sqrt{\omega^{2}-\mu^{2}}\bigr)}\Biggr| \ll \sqrt{\omega^{2}-\mu^{2}}\,,
\end{align}
where the functions $C_3(t+\omega r^{*}/\sqrt{\omega^{2}-\mu^{2}})$ and $D_1(t-\omega r^{*}/\sqrt{\omega^{2}-\mu^{2}})$ describe the incident and reflected amplitudes of the pair given by $R_{1}(t,r^{*})$ and $R_{3}(t,r^{*})$, and the functions $C_2(t+\omega r^{*}/\sqrt{\omega^{2}-\mu^{2}})$ and $D_4(t-\omega r^{*}/\sqrt{\omega^{2}-\mu^{2}})$ those of the pair given by $R_{2}(t,r^{*})$ and $R_{4}(t,r^{*})$, the solutions of Eqs.~\eqref{rad1MassiveInf}-\eqref{rad4MassiveInf} consist of waves of momentum $\sqrt{\omega^{2}-\mu^{2}}$ propagating in both directions, which take the form:
\begin{align}
    R_{1}(t,r^{*})&=\frac{\mu}{\omega+\sqrt{\omega^{2}-\mu^{2}}}\,C_{3}\biggl(t+\frac{\omega r^{*}}{\sqrt{\omega^{2}-\mu^{2}}}\biggr)e^{-\,ir^{*}\Omega^{(-)}_{\infty}(t,r^{*})}+D_{1}\biggl(t-\frac{\omega r^{*}}{\sqrt{\omega^{2}-\mu^{2}}}\biggr)e^{ir^{*}\Theta^{(-)}_{\infty}(t,r^{*})}\,,\label{inf_solMassive1}\\
    R_{2}(t,r^{*})&=C_{2}\biggl(t+\frac{\omega r^{*}}{\sqrt{\omega^{2}-\mu^{2}}}\biggr)e^{-\,ir^{*}\Omega^{(+)}_{\infty}(t,r^{*})}+\frac{\mu}{\omega+\sqrt{\omega^{2}-\mu^{2}}}\,D_{4}\biggl(t-\frac{\omega r^{*}}{\sqrt{\omega^{2}-\mu^{2}}}\biggr)e^{ir^{*}\Theta^{(+)}_{\infty}(t,r^{*})}\,,\label{inf_solMassive2}\\
    R_{3}(t,r^{*})&=C_{3}\biggl(t+\frac{\omega r^{*}}{\sqrt{\omega^{2}-\mu^{2}}}\biggr)e^{-\,ir^{*}\Omega^{(-)}_{\infty}(t,r^{*})}+\frac{\mu}{\omega+\sqrt{\omega^{2}-\mu^{2}}}\,D_{1}\biggl(t-\frac{\omega r^{*}}{\sqrt{\omega^{2}-\mu^{2}}}\biggr)e^{ir^{*}\Theta^{(-)}_{\infty}(t,r^{*})}\,,\label{inf_solMassive3}\\
    R_{4}(t,r^{*})&=\frac{\mu}{\omega+\sqrt{\omega^{2}-\mu^{2}}}\,C_{2}\biggl(t+\frac{\omega r^{*}}{\sqrt{\omega^{2}-\mu^{2}}}\biggr)e^{-\,ir^{*}\Omega^{(+)}_{\infty}(t,r^{*})}+D_{4}\biggl(t-\frac{\omega r^{*}}{\sqrt{\omega^{2}-\mu^{2}}}\biggr)e^{ir^{*}\Theta^{(+)}_{\infty}(t,r^{*})}\,,\label{inf_solMassive4}
\end{align}
with
\begin{align}
    \Omega^{(\pm)}_{\infty}(t,r^{*})&=\sqrt{\omega^{2}-\mu^{2}}+\frac{\mu^{2}\,r_{h}}{2\sqrt{\omega^{2}-\mu^{2}}\,r^{*}}\ln\left(\frac{r(r^{*})}{r_{h}}-1\right)\pm\frac{3\bigl(\omega+\sqrt{\omega^{2}-\mu^{2}}\bigr)}{4\sqrt{\omega^{2}-\mu^{2}}\,r^{*}}\biggl[N_{1}\kappa_{\rm s}\ln\left(\frac{r(r^{*})}{r_{h}}-1\right)\nonumber\\
    &\quad+\frac{2a\sqrt{\omega^{2}-\mu^{2}}}{\omega}\int_{-\infty}^{t}\frac{f\bigl(s,r\bigl(r^{*}\!+\sqrt{\omega^{2}-\mu^{2}}\,(t-s)/\omega\bigr)\bigr)}{r^{2}\bigl(r^{*}\!+\sqrt{\omega^{2}-\mu^{2}}\,(t-s)/\omega\bigr)}\,ds\biggr]\,,\label{OmegaMassiveInf}\\
    \Theta^{(\pm)}_{\infty}(t,r^{*})&=\sqrt{\omega^{2}-\mu^{2}}+\frac{\mu^{2}\,r_{h}}{2\sqrt{\omega^{2}-\mu^{2}}\,r^{*}}\ln\left(\frac{r(r^{*})}{r_{h}}-1\right)\pm\frac{3\bigl(\omega-\sqrt{\omega^{2}-\mu^{2}}\bigr)}{4\sqrt{\omega^{2}-\mu^{2}}\,r^{*}}\biggl[N_{1}\kappa_{\rm s}\ln\left(\frac{r(r^{*})}{r_{h}}-1\right)\nonumber\\
    &\quad+\frac{2a\sqrt{\omega^{2}-\mu^{2}}}{\omega}\int_{t}^{\infty}\frac{f\bigl(s,r\bigl(r^{*}\!+\sqrt{\omega^{2}-\mu^{2}}\,(s-t)/\omega\bigr)\bigr)}{r^{2}\bigl(r^{*}\!+\sqrt{\omega^{2}-\mu^{2}}\,(s-t)/\omega\bigr)}\,ds\biggr]\,,\label{ThetaMassiveInf}
\end{align}
whose integrals converge provided that $f(t,r)$ satisfies
\begin{equation}
    |f(t,r)| < K r^{\alpha}\,, \, \forall \, r > r_{h}\,,
\end{equation}
with $K > 0$ and $\alpha < 1$.

On the other hand, the functions $R^{(\pm)}_{1}(t,r^{*})$ and $R^{(\pm)}_{3}(t,r^{*})$, associated with $S^{(\pm)}_{1}(\vartheta)$ in the rotation-induced contributions of the neighbouring multipoles to the spinor components $H^{(1)}_{+}(t,r,\vartheta)$ and $H^{(1)}_{-}(t,r,\vartheta)$, form the respective pairs coupled by the mass terms in Eqs.~\eqref{radpm1MassiveInf} and~\eqref{radpm3MassiveInf}, whereas the functions $R^{(\pm)}_{2}(t,r^{*})$ and $R^{(\pm)}_{4}(t,r^{*})$, associated with $S^{(\pm)}_{2}(\vartheta)$ in the analogous contributions to the spinor components $H^{(2)}_{+}(t,r,\vartheta)$ and $H^{(2)}_{-}(t,r,\vartheta)$, form the respective pairs coupled by the mass terms in Eqs.~\eqref{radpm2MassiveInf} and~\eqref{radpm4MassiveInf}. Thus, for frequencies larger than the mass parameter and considering the approximation of slowly varying amplitudes, the solutions of Eqs.~\eqref{radpm1MassiveInf}-\eqref{radpm4MassiveInf} also involve the two chiral components of each pair in every incident and reflected wave of momentum $\sqrt{\omega^{2}-\mu^{2}}$\,:
\begin{align}
    R^{(\pm)}_{1}(t,r^{*})&=\frac{\mu}{\omega+\sqrt{\omega^{2}-\mu^{2}}}\,C^{(\pm)}_{3}\biggl(t+\frac{\omega r^{*}}{\sqrt{\omega^{2}-\mu^{2}}}\biggr)e^{-\,ir^{*}\sqrt{\omega^{2}-\mu^{2}}-\frac{i}{4\sqrt{\omega^{2}-\mu^{2}}}\bigl[2\mu^{2}r_{h}-3\bigl(\omega+\sqrt{\omega^{2}-\mu^{2}}\bigr)N_{1}\kappa_{\rm s}\bigr]\ln\bigl(\frac{r(r^{*})}{r_{h}}-1\bigr)}\nonumber\\
    &\quad+D^{(\pm)}_{1}\biggl(t-\frac{\omega r^{*}}{\sqrt{\omega^{2}-\mu^{2}}}\biggr)e^{ir^{*}\sqrt{\omega^{2}-\mu^{2}}+\frac{i}{4\sqrt{\omega^{2}-\mu^{2}}}\bigl[2\mu^{2}r_{h}-3\bigl(\omega-\sqrt{\omega^{2}-\mu^{2}}\bigr)N_{1}\kappa_{\rm s}\bigr]\ln\bigl(\frac{r(r^{*})}{r_{h}}-1\bigr)}\,,\label{inf_solpm1}\\
    R^{(\pm)}_{2}(t,r^{*})&=\frac{\mu}{\omega+\sqrt{\omega^{2}-\mu^{2}}}\,D^{(\pm)}_{4}\biggl(t-\frac{\omega r^{*}}{\sqrt{\omega^{2}-\mu^{2}}}\biggr)e^{ir^{*}\sqrt{\omega^{2}-\mu^{2}}+\frac{i}{4\sqrt{\omega^{2}-\mu^{2}}}\bigl[2\mu^{2}r_{h}+3\bigl(\omega-\sqrt{\omega^{2}-\mu^{2}}\bigr)N_{1}\kappa_{\rm s}\bigr]\ln\bigl(\frac{r(r^{*})}{r_{h}}-1\bigr)}\nonumber\\
    &\quad+C^{(\pm)}_{2}\biggl(t+\frac{\omega r^{*}}{\sqrt{\omega^{2}-\mu^{2}}}\biggr)e^{-\,ir^{*}\sqrt{\omega^{2}-\mu^{2}}-\frac{i}{4\sqrt{\omega^{2}-\mu^{2}}}\bigl[2\mu^{2}r_{h}+3\bigl(\omega+\sqrt{\omega^{2}-\mu^{2}}\bigr)N_{1}\kappa_{\rm s}\bigr]\ln\bigl(\frac{r(r^{*})}{r_{h}}-1\bigr)}\,,\label{inf_solpm2}\\
    R^{(\pm)}_{3}(t,r^{*})&=\frac{\mu}{\omega+\sqrt{\omega^{2}-\mu^{2}}}\,D^{(\pm)}_{1}\biggl(t-\frac{\omega r^{*}}{\sqrt{\omega^{2}-\mu^{2}}}\biggr)e^{ir^{*}\sqrt{\omega^{2}-\mu^{2}}+\frac{i}{4\sqrt{\omega^{2}-\mu^{2}}}\bigl[2\mu^{2}r_{h}-3\bigl(\omega-\sqrt{\omega^{2}-\mu^{2}}\bigr)N_{1}\kappa_{\rm s}\bigr]\ln\bigl(\frac{r(r^{*})}{r_{h}}-1\bigr)}\nonumber\\
    &\quad+C^{(\pm)}_{3}\biggl(t+\frac{\omega r^{*}}{\sqrt{\omega^{2}-\mu^{2}}}\biggr)e^{-\,ir^{*}\sqrt{\omega^{2}-\mu^{2}}-\frac{i}{4\sqrt{\omega^{2}-\mu^{2}}}\bigl[2\mu^{2}r_{h}-3\bigl(\omega+\sqrt{\omega^{2}-\mu^{2}}\bigr)N_{1}\kappa_{\rm s}\bigr]\ln\bigl(\frac{r(r^{*})}{r_{h}}-1\bigr)}\,,\label{inf_solpm3}\\
    R^{(\pm)}_{4}(t,r^{*})&=\frac{\mu}{\omega+\sqrt{\omega^{2}-\mu^{2}}}\,C^{(\pm)}_{2}\biggl(t+\frac{\omega r^{*}}{\sqrt{\omega^{2}-\mu^{2}}}\biggr)e^{-\,ir^{*}\sqrt{\omega^{2}-\mu^{2}}-\frac{i}{4\sqrt{\omega^{2}-\mu^{2}}}\bigl[2\mu^{2}r_{h}+3\bigl(\omega+\sqrt{\omega^{2}-\mu^{2}}\bigr)N_{1}\kappa_{\rm s}\bigr]\ln\bigl(\frac{r(r^{*})}{r_{h}}-1\bigr)}\nonumber\\
    &\quad+D^{(\pm)}_{4}\biggl(t-\frac{\omega r^{*}}{\sqrt{\omega^{2}-\mu^{2}}}\biggr)e^{ir^{*}\sqrt{\omega^{2}-\mu^{2}}+\frac{i}{4\sqrt{\omega^{2}-\mu^{2}}}\bigl[2\mu^{2}r_{h}+3\bigl(\omega-\sqrt{\omega^{2}-\mu^{2}}\bigr)N_{1}\kappa_{\rm s}\bigr]\ln\bigl(\frac{r(r^{*})}{r_{h}}-1\bigr)}\,,\label{inf_solpm4}
\end{align}
with the functions $C^{(\pm)}_{3}(t+\omega r^{*}/\sqrt{\omega^{2}-\mu^{2}})$, $D^{(\pm)}_{1}(t-\omega r^{*}/\sqrt{\omega^{2}-\mu^{2}})$, $C^{(\pm)}_{2}(t+\omega r^{*}/\sqrt{\omega^{2}-\mu^{2}})$ and $D^{(\pm)}_{4}(t-\omega r^{*}/\sqrt{\omega^{2}-\mu^{2}})$ describing the amplitudes of the incident and reflected waves of the associated pairs.

In summary, the sets of solutions~\eqref{NHsol_1}-\eqref{NHsolpm4} and~\eqref{inf_solMassive1}-\eqref{inf_solpm4} describe respectively the nonstationary modes of the massive Dirac field in the near-horizon and asymptotic regions, the latter for frequencies larger than the mass parameter. Specifically, the incident waves are partially transmitted to the event horizon, where they give rise to the ingoing modes, while the rest is scattered back to spatial infinity. This scattering takes place in the region between the event horizon and spatial infinity, where the functions $R_{1}(t,r^{*})$ and $R_{4}(t,r^{*})$ are coupled to $R_{2}(t,r^{*})$ and $R_{3}(t,r^{*})$ through the angular eigenvalue $\lambda$ in Eqs.~\eqref{Rad1}-\eqref{Rad4}, and the functions $R_{i}(t,r^{*})$ are coupled to the functions $R^{(\pm)}_{i}(t,r^{*})$ of the neighbouring multipoles through the terms proportional to $\mu/2$ in Eqs.~\eqref{RadPlus1}-\eqref{RadMinus4}. Hence, the amplitudes $C_{2}(t+\omega r^{*}/\sqrt{\omega^{2}-\mu^{2}})$, $C_{3}(t+\omega r^{*}/\sqrt{\omega^{2}-\mu^{2}})$, $C^{(\pm)}_{2}(t+\omega r^{*}/\sqrt{\omega^{2}-\mu^{2}})$ and $C^{(\pm)}_{3}(t+\omega r^{*}/\sqrt{\omega^{2}-\mu^{2}})$ of the incident waves, as well as the amplitudes $D_{1}(t-\omega r^{*}/\sqrt{\omega^{2}-\mu^{2}})$, $D_{4}(t-\omega r^{*}/\sqrt{\omega^{2}-\mu^{2}})$, $D^{(\pm)}_{1}(t-\omega r^{*}/\sqrt{\omega^{2}-\mu^{2}})$ and $D^{(\pm)}_{4}(t-\omega r^{*}/\sqrt{\omega^{2}-\mu^{2}})$ of the reflected waves in the asymptotic region, are not independent but implicitly given in terms of the amplitudes $A_{2}$, $A_{3}$, $A^{(\pm)}_{2}$ and $A^{(\pm)}_{3}$ of the associated ingoing modes near the event horizon through Eqs.~\eqref{Rad1}-\eqref{RadMinus4}. In particular, for a wave incident from spatial infinity in the main multipole alone, which is labelled by the angular eigenvalue $\lambda$, the amplitudes $C^{(\pm)}_{2}(t+\omega r^{*}/\sqrt{\omega^{2}-\mu^{2}})$ and $C^{(\pm)}_{3}(t+\omega r^{*}/\sqrt{\omega^{2}-\mu^{2}})$ vanish, while the amplitudes $D^{(\pm)}_{1}(t-\omega r^{*}/\sqrt{\omega^{2}-\mu^{2}})$, $D^{(\pm)}_{4}(t-\omega r^{*}/\sqrt{\omega^{2}-\mu^{2}})$, $A^{(\pm)}_{2}$ and $A^{(\pm)}_{3}$ correspond to the parts of the wave that are reflected to spatial infinity and transmitted through the event horizon in the neighbouring multipoles, as a result of the coupling between multipoles induced by the mass term in the rotating background.

For frequencies smaller than the mass parameter, the momentum $\sqrt{\omega^{2}-\mu^{2}}$ becomes imaginary and the solutions of Eqs.~\eqref{rad1MassiveInf}-\eqref{radpm4MassiveInf} in the asymptotic region oscillate in time but decay exponentially along the radial direction, so that the Dirac field does not propagate to spatial infinity. Therefore, there are neither incident nor reflected waves and the generalised advanced and retarded times $t\pm\omega r^{*}/\sqrt{\omega^{2}-\mu^{2}}$ lose their meaning in this region, since there is no propagation along which the amplitudes could be transported. Instead, the nonstationarity of the space-time turns each mode of frequency $\omega$ into a superposition of modes with neighbouring frequencies, which decay over their own lengths or propagate to spatial infinity if their own frequencies exceed the mass parameter. In this case, the counterpart of the approximation of slowly varying amplitudes is the adiabatic approximation for quasibound states in slowly varying backgrounds~\cite{Born:1928cqs,kato1950adiabatic}, in which a quasibound state follows the nonstationary space-time without transitions to other states~\cite{Baumann:2018vus,Baumann:2019ztm}. This approximation requires the axial mode of torsion and the amplitudes to vary slowly in comparison with the time $\omega r^{*}/\sqrt{\mu^{2}-\omega^{2}}$, so that the modes of the superposition remain below the mass parameter and the differences between their lengths can be neglected up to the distance $r^{*}$. Thereby, the solutions of Eqs.~\eqref{rad1MassiveInf}-\eqref{rad4MassiveInf} can be obtained from Eqs.~\eqref{inf_solMassive1}-\eqref{ThetaMassiveInf} by replacing the momentum $\sqrt{\omega^{2}-\mu^{2}}$ with $i\sqrt{\mu^{2}-\omega^{2}}$, the dependence of the amplitudes on the generalised advanced and retarded times with a dependence on $t$ and the integrals along the rays in Eqs.~\eqref{OmegaMassiveInf}-\eqref{ThetaMassiveInf} with integrals along the radial direction at the time $t$. Then, the terms proportional to $C_{2}(t)$ and $C_{3}(t)$ become solutions growing exponentially with $r^{*}$, which must be discarded for the field to remain bounded, whereas the terms proportional to $D_{1}(t)$ and $D_{4}(t)$ become the solutions decaying exponentially:
\begin{align}
    R_{1}(t,r^{*})&=D_{1}(t)\biggl(\frac{r(r^{*})}{r_{h}}-1\biggr)^{\frac{\mu^{2}r_{h}}{2\sqrt{\mu^{2}-\omega^{2}}}}e^{-\,r^{*}\sqrt{\mu^{2}-\omega^{2}}}e^{-\,\frac{3}{4}\Bigl(\frac{\omega}{\sqrt{\mu^{2}-\omega^{2}}}-i\Bigr)\Bigl[N_{1}\kappa_{\rm s}\ln\Bigl(\frac{r(r^{*})}{r_{h}}-1\Bigr)+2a\int_{r^{*}}^{\infty}\frac{f(t,r(\sigma))}{r^{2}(\sigma)}\,d\sigma\Bigr]}\,,\label{inf_solBound1}\\
    R_{2}(t,r^{*})&=\mu\,D_{4}(t)\frac{\biggl(\frac{r(r^{*})}{r_{h}}-1\biggr)^{\frac{\mu^{2}r_{h}}{2\sqrt{\mu^{2}-\omega^{2}}}}}{\omega+i\sqrt{\mu^{2}-\omega^{2}}}e^{-\,r^{*}\sqrt{\mu^{2}-\omega^{2}}}e^{\frac{3}{4}\Bigl(\frac{\omega}{\sqrt{\mu^{2}-\omega^{2}}}-i\Bigr)\Bigl[N_{1}\kappa_{\rm s}\ln\Bigl(\frac{r(r^{*})}{r_{h}}-1\Bigr)+2a\int_{r^{*}}^{\infty}\frac{f(t,r(\sigma))}{r^{2}(\sigma)}\,d\sigma\Bigr]}\,,\label{inf_solBound2}\\
    R_{3}(t,r^{*})&=\mu\,D_{1}(t)\frac{\biggl(\frac{r(r^{*})}{r_{h}}-1\biggr)^{\frac{\mu^{2}r_{h}}{2\sqrt{\mu^{2}-\omega^{2}}}}}{\omega+i\sqrt{\mu^{2}-\omega^{2}}}e^{-\,r^{*}\sqrt{\mu^{2}-\omega^{2}}}e^{-\,\frac{3}{4}\Bigl(\frac{\omega}{\sqrt{\mu^{2}-\omega^{2}}}-i\Bigr)\Bigl[N_{1}\kappa_{\rm s}\ln\Bigl(\frac{r(r^{*})}{r_{h}}-1\Bigr)+2a\int_{r^{*}}^{\infty}\frac{f(t,r(\sigma))}{r^{2}(\sigma)}\,d\sigma\Bigr]}\,,\label{inf_solBound3}\\
    R_{4}(t,r^{*})&=D_{4}(t)\biggl(\frac{r(r^{*})}{r_{h}}-1\biggr)^{\frac{\mu^{2}r_{h}}{2\sqrt{\mu^{2}-\omega^{2}}}}e^{-\,r^{*}\sqrt{\mu^{2}-\omega^{2}}}e^{\frac{3}{4}\Bigl(\frac{\omega}{\sqrt{\mu^{2}-\omega^{2}}}-i\Bigr)\Bigl[N_{1}\kappa_{\rm s}\ln\Bigl(\frac{r(r^{*})}{r_{h}}-1\Bigr)+2a\int_{r^{*}}^{\infty}\frac{f(t,r(\sigma))}{r^{2}(\sigma)}\,d\sigma\Bigr]}\,,\label{inf_solBound4}
\end{align}
with the solutions of Eqs.~\eqref{radpm1MassiveInf}-\eqref{radpm4MassiveInf} following in the same way from Eqs.~\eqref{inf_solpm1}-\eqref{inf_solpm4}:
\begin{align}
    R^{(\pm)}_{1}(t,r^{*})&=D^{(\pm)}_{1}(t)\biggl(\frac{r(r^{*})}{r_{h}}-1\biggr)^{\frac{\mu^{2}r_{h}}{2\sqrt{\mu^{2}-\omega^{2}}}}e^{-\,r^{*}\sqrt{\mu^{2}-\omega^{2}}}e^{-\,\frac{3}{4}\Bigl(\frac{\omega}{\sqrt{\mu^{2}-\omega^{2}}}-i\Bigr)N_{1}\kappa_{\rm s}\ln\Bigl(\frac{r(r^{*})}{r_{h}}-1\Bigr)}\,,\label{inf_solBoundpm1}\\
    R^{(\pm)}_{2}(t,r^{*})&=\mu\,D^{(\pm)}_{4}(t)\frac{\biggl(\frac{r(r^{*})}{r_{h}}-1\biggr)^{\frac{\mu^{2}r_{h}}{2\sqrt{\mu^{2}-\omega^{2}}}}}{\omega+i\sqrt{\mu^{2}-\omega^{2}}}e^{-\,r^{*}\sqrt{\mu^{2}-\omega^{2}}}e^{\frac{3}{4}\Bigl(\frac{\omega}{\sqrt{\mu^{2}-\omega^{2}}}-i\Bigr)N_{1}\kappa_{\rm s}\ln\Bigl(\frac{r(r^{*})}{r_{h}}-1\Bigr)}\,,\label{inf_solBoundpm2}\\
    R^{(\pm)}_{3}(t,r^{*})&=\mu\,D^{(\pm)}_{1}(t)\frac{\biggl(\frac{r(r^{*})}{r_{h}}-1\biggr)^{\frac{\mu^{2}r_{h}}{2\sqrt{\mu^{2}-\omega^{2}}}}}{\omega+i\sqrt{\mu^{2}-\omega^{2}}}e^{-\,r^{*}\sqrt{\mu^{2}-\omega^{2}}}e^{-\,\frac{3}{4}\Bigl(\frac{\omega}{\sqrt{\mu^{2}-\omega^{2}}}-i\Bigr)N_{1}\kappa_{\rm s}\ln\Bigl(\frac{r(r^{*})}{r_{h}}-1\Bigr)}\,,\label{inf_solBoundpm3}\\
    R^{(\pm)}_{4}(t,r^{*})&=D^{(\pm)}_{4}(t)\biggl(\frac{r(r^{*})}{r_{h}}-1\biggr)^{\frac{\mu^{2}r_{h}}{2\sqrt{\mu^{2}-\omega^{2}}}}e^{-\,r^{*}\sqrt{\mu^{2}-\omega^{2}}}e^{\frac{3}{4}\Bigl(\frac{\omega}{\sqrt{\mu^{2}-\omega^{2}}}-i\Bigr)N_{1}\kappa_{\rm s}\ln\Bigl(\frac{r(r^{*})}{r_{h}}-1\Bigr)}\,,\label{inf_solBoundpm4}
\end{align}
where the terms depending on the function $f(t,r)$ are neglected under the slow rotation approximation. Note that the amplitudes $D_{1}(t)$, $D_{4}(t)$, $D^{(\pm)}_{1}(t)$ and $D^{(\pm)}_{4}(t)$ of the decaying solutions~\eqref{inf_solBound1}-\eqref{inf_solBoundpm4} and the amplitudes \;\;\;\;\;\;\;\;\;\;\;\;\;\;\;\,$D_{1}(t-\omega r^{*}/\sqrt{\omega^{2}-\mu^{2}})$, $D_{4}(t-\omega r^{*}/\sqrt{\omega^{2}-\mu^{2}})$, $D^{(\pm)}_{1}(t-\omega r^{*}/\sqrt{\omega^{2}-\mu^{2}})$ and $D^{(\pm)}_{4}(t-\omega r^{*}/\sqrt{\omega^{2}-\mu^{2}})$ of the reflected waves described by Expressions~\eqref{inf_solMassive1}-\eqref{inf_solMassive4} and~\eqref{inf_solpm1}-\eqref{inf_solpm4} constitute different functions, but we denote them by the same letters for simplicity in the notation.

Thus, Expressions~\eqref{inf_solBound1}-\eqref{inf_solBoundpm4} describe the exponentially decaying part of the states of the Dirac field that are confined around the black hole by the mass parameter, namely its quasibound states. Specifically, in the same way as the momentum $\sqrt{\omega^{2}-\mu^{2}}$ determines whether the solutions propagate or decay in the asymptotic region, the quantity $\sqrt{\omega^{2}-\mu^{2}\Psi(r)}$ determines it at finite distances, up to the terms of order $1/r$ in Eqs.~\eqref{Rad1}-\eqref{RadMinus4}. Thereby, for frequencies smaller than the mass parameter, the Dirac field decays along the radial direction beyond the radius
\begin{equation}
    r_{\rm osc}=\frac{\mu^{2}}{\mu^{2}-\omega^{2}}\,r_{h}\,,\label{turningRadius}
\end{equation}
in accordance with Eqs.~\eqref{inf_solBound1}-\eqref{inf_solBound4} at large distances. In the oscillatory region, where the solutions~\eqref{inf_solBound1}-\eqref{inf_solBoundpm4} do not hold, the Dirac field is a superposition of waves travelling away from the black hole and of the waves reflected back towards it at the radius~\eqref{turningRadius}, which reach the event horizon as the ingoing modes~\eqref{NHsol_1}-\eqref{NHsolpm4}. Therefore, the ingoing modes at the event horizon are not only given by the transmitted part of incident waves with frequencies above the mass threshold, but also by the waves of the quasibound states with frequencies below it. Furthermore, the vanishing of the growing solutions removes the freedom that the incident amplitudes provide for frequencies larger than the mass parameter: the decaying solutions at spatial infinity, together with the ingoing modes at the event horizon, are selected by boundary conditions that can be satisfied simultaneously only for a discrete set of frequencies smaller than the mass parameter, namely the frequencies of the quasibound states, which are potentially shifted by the nonstationary axial mode of torsion. For these frequencies, the amplitudes $D_{1}(t)$, $D_{4}(t)$, $D^{(\pm)}_{1}(t)$ and $D^{(\pm)}_{4}(t)$ of the decaying solutions are likewise implicitly given through Eqs.~\eqref{Rad1}-\eqref{RadMinus4} in terms of the amplitudes $A_{2}$, $A_{3}$, $A^{(\pm)}_{2}$ and $A^{(\pm)}_{3}$ of the associated ingoing modes, which for simplicity in the notation are also denoted using the same letters as the amplitudes of the ingoing modes associated with the transmitted part of the incident waves. In this regard, in analogy with the scattered waves, for a quasibound state in the main multipole labelled by the angular eigenvalue $\lambda$ the amplitudes $D^{(\pm)}_{1}(t)$, $D^{(\pm)}_{4}(t)$, $A^{(\pm)}_{2}$ and $A^{(\pm)}_{3}$ correspond to the parts of the state that decay exponentially at spatial infinity and reach the event horizon in the neighbouring multipoles.

The determination of the frequencies of the quasibound states requires connecting the ingoing modes at the event horizon with the decaying solutions at spatial infinity through the oscillatory region, which shall be addressed in Sec.~\ref{sec:QB}.

\section{Energy extraction through scattered and confined Dirac fermions without wave amplification}\label{sec:currents}

\subsection{Net number current}

The radial component of the Dirac current $J^{\mu}=\bar{\psi}\gamma^{\mu}\psi$ can be expressed in the slow rotation approximation as
\begin{align}
    J^{r}(t,r,\vartheta)&=\frac{1}{2r^{2}}\bigl[\bigl(|R_{1}(t,r)|^{2}-|R_{3}(t,r)|^{2}\bigr)|S_{1}(\vartheta)|^{2}-\bigl(|R_{2}(t,r)|^{2}-|R_{4}(t,r)|^{2}\bigr)|S_{2}(\vartheta)|^{2}\nonumber\\
    &\quad+a\bigl(R_{1}(t,r)\bar{R}^{(+)}_{1}(t,r)-R_{3}(t,r)\bar{R}^{(+)}_{3}(t,r)\bigr)S_{1}(\vartheta)\bar{S}^{(+)}_{1}(\vartheta)\nonumber\\
    &\quad+a\bigl(\bar{R}_{1}(t,r)R^{(+)}_{1}(t,r)-\bar{R}_{3}(t,r)R^{(+)}_{3}(t,r)\bigr)\bar{S}_{1}(\vartheta)S^{(+)}_{1}(\vartheta)\nonumber\\
    &\quad+a\bigl(R_{1}(t,r)\bar{R}^{(-)}_{1}(t,r)-R_{3}(t,r)\bar{R}^{(-)}_{3}(t,r)\bigr)S_{1}(\vartheta)\bar{S}^{(-)}_{1}(\vartheta)\nonumber\\
    &\quad+a\bigl(\bar{R}_{1}(t,r)R^{(-)}_{1}(t,r)-\bar{R}_{3}(t,r)R^{(-)}_{3}(t,r)\bigr)\bar{S}_{1}(\vartheta)S^{(-)}_{1}(\vartheta)\nonumber\\
    &\quad-a\bigl(R_{2}(t,r)\bar{R}^{(+)}_{2}(t,r)-R_{4}(t,r)\bar{R}^{(+)}_{4}(t,r)\bigr)S_{2}(\vartheta)\bar{S}^{(+)}_{2}(\vartheta)\nonumber\\
    &\quad-a\bigl(\bar{R}_{2}(t,r)R^{(+)}_{2}(t,r)-\bar{R}_{4}(t,r)R^{(+)}_{4}(t,r)\bigr)\bar{S}_{2}(\vartheta)S^{(+)}_{2}(\vartheta)\nonumber\\
    &\quad-a\bigl(R_{2}(t,r)\bar{R}^{(-)}_{2}(t,r)-R_{4}(t,r)\bar{R}^{(-)}_{4}(t,r)\bigr)S_{2}(\vartheta)\bar{S}^{(-)}_{2}(\vartheta)\nonumber\\
    &\quad-a\bigl(\bar{R}_{2}(t,r)R^{(-)}_{2}(t,r)-\bar{R}_{4}(t,r)R^{(-)}_{4}(t,r)\bigr)\bar{S}_{2}(\vartheta)S^{(-)}_{2}(\vartheta)\bigr]\,,\label{radial_current}
\end{align}
in such a way that the terms proportional to $a$ do not contribute to the net number current through any sphere surrounding the black hole. Indeed, since at zeroth order in $a$ the functions $S^{(\pm)}_{1}(\vartheta)$ and $S^{(\pm)}_{2}(\vartheta)$ satisfy the same type of equations as Eqs.~\eqref{angular1MasslessSol}-\eqref{angular2MasslessSol}, but with the angular eigenvalue $\lambda\mp1$, such equations provide the identities
\begin{align}
    \bigl[S_{1}(\vartheta)\bar{S}^{(\pm)}_{2}(\vartheta)\sin\vartheta\bigr]'&=\bigl[\lambda S_{2}(\vartheta)\bar{S}^{(\pm)}_{2}(\vartheta)-\left(\lambda\mp1\right)S_{1}(\vartheta)\bar{S}^{(\pm)}_{1}(\vartheta)\bigr]\sin\vartheta\,,\\
    \bigl[S_{2}(\vartheta)\bar{S}^{(\pm)}_{1}(\vartheta)\sin\vartheta\bigr]'&=\bigl[\left(\lambda\mp1\right)S_{2}(\vartheta)\bar{S}^{(\pm)}_{2}(\vartheta)-\lambda S_{1}(\vartheta)\bar{S}^{(\pm)}_{1}(\vartheta)\bigr]\sin\vartheta\,,
\end{align}
whose integration over the interval $[0,\pi]$ of the polar angle, where the angular functions are regular, yields a homogeneous linear system for the two integrals with nonvanishing determinant $(\lambda\mp1)^{2}-\lambda^{2}$, which implies
\begin{equation}
    \int_{0}^{\pi}S_{1}(\vartheta)\bar{S}^{(\pm)}_{1}(\vartheta)\sin\vartheta\,d\vartheta=\int_{0}^{\pi}S_{2}(\vartheta)\bar{S}^{(\pm)}_{2}(\vartheta)\sin\vartheta\,d\vartheta=0\,.\label{orthogonality}
\end{equation}
Thus, for the ingoing modes~\eqref{NHsol_1}-\eqref{NHsolpm4}, whose functions $R_{1}(t,r^{*})$ and $R_{4}(t,r^{*})$ vanish at the event horizon, Expression~\eqref{radial_current} provides a strictly positive net number current flowing down the black hole:
\begin{equation}
    \frac{dN_{h}}{dt}=-\,r_{h}^{2}\int_{0}^{2\pi}\int_{0}^{\pi}J^{r}(t,r_{h},\vartheta)\sin\vartheta\,d\vartheta\,d\varphi=\frac{1}{4}\left(|A_{2}|^{2}+|A_{3}|^{2}\right),
\end{equation}
where the following normalisation condition has been used:
\begin{equation}
    \int_{0}^{\pi}|S_{1}(\vartheta)|^{2}\sin\vartheta\,d\vartheta=\int_{0}^{\pi}|S_{2}(\vartheta)|^{2}\sin\vartheta\,d\vartheta=\frac{1}{4\pi}\,.\label{norm_cond}
\end{equation}

As can be seen, this result does not depend on the mass parameter, since the mass terms are redshifted away at the event horizon. Furthermore, for frequencies above the mass threshold it is not actually restricted to the event horizon, but in virtue of the conservation law of the Dirac current in the presence of torsion
\begin{equation}
    \nabla_{\mu}J^{\mu}=0\,,\label{consDcurrent}
\end{equation}
the time-averaged net number current through any sphere surrounding the black hole takes the same value. Below this threshold, the quasibound states do not propagate to the asymptotic region, which means that the Dirac fermions absorbed through the event horizon are not supplied from that region and the fermion number between the sphere and the event horizon decreases at a rate given by the difference between both currents. Specifically, for the asymptotic solutions~\eqref{inf_solMassive1}-\eqref{inf_solMassive4} with frequencies larger than the mass parameter, the cross terms between the incident and reflected waves of each pair cancel out, and the net number current at spatial infinity reads:
\begin{align}
    \frac{dN_{\infty}}{dt}&=\frac{\sqrt{\omega^{2}-\mu^{2}}}{2\bigl(\omega+\sqrt{\omega^{2}-\mu^{2}}\bigr)}\biggl(\biggl|C_{2}\biggl(t+\frac{\omega r^{*}}{\sqrt{\omega^{2}-\mu^{2}}}\biggr)\biggr|^{2}+\biggl|C_{3}\biggl(t+\frac{\omega r^{*}}{\sqrt{\omega^{2}-\mu^{2}}}\biggr)\biggr|^{2}\nonumber\\
    &\quad-\biggl|D_{1}\biggl(t-\frac{\omega r^{*}}{\sqrt{\omega^{2}-\mu^{2}}}\biggr)\biggr|^{2}-\biggl|D_{4}\biggl(t-\frac{\omega r^{*}}{\sqrt{\omega^{2}-\mu^{2}}}\biggr)\biggr|^{2}\biggr),\label{Ninf}
\end{align}
whose time average coincides with the net number current at the event horizon
\begin{align}
    &\frac{\sqrt{\omega^{2}-\mu^{2}}}{2\bigl(\omega+\sqrt{\omega^{2}-\mu^{2}}\bigr)}\biggl(\biggl\langle\biggl|C_{2}\biggl(t+\frac{\omega r^{*}}{\sqrt{\omega^{2}-\mu^{2}}}\biggr)\biggr|^{2}+\biggl|C_{3}\biggl(t+\frac{\omega r^{*}}{\sqrt{\omega^{2}-\mu^{2}}}\biggr)\biggr|^{2}\biggr\rangle\nonumber\\
    &\quad-\biggl\langle\biggl|D_{1}\biggl(t-\frac{\omega r^{*}}{\sqrt{\omega^{2}-\mu^{2}}}\biggr)\biggr|^{2}+\biggl|D_{4}\biggl(t-\frac{\omega r^{*}}{\sqrt{\omega^{2}-\mu^{2}}}\biggr)\biggr|^{2}\biggr\rangle\biggr)=\frac{1}{4}\left(|A_{2}|^{2}+|A_{3}|^{2}\right).
\end{align}
On the other hand, for frequencies smaller than the mass parameter, the decaying solutions~\eqref{inf_solBound1}-\eqref{inf_solBoundpm4} give instead a vanishing net number current at spatial infinity
\begin{equation}
    \frac{dN_{\infty}}{dt}=0\,.\label{NinfBound}
\end{equation}
Accordingly, the fermion number $N(t)$ outside the event horizon evolves by virtue of the conservation law~\eqref{consDcurrent} as
\begin{equation}
    \frac{dN}{dt}=\frac{dN_{\infty}}{dt}-\frac{dN_{h}}{dt}=-\,\frac{1}{4}\left(|A_{2}|^{2}+|A_{3}|^{2}\right),\label{Ndecay}
\end{equation}
which takes strictly negative values. Hence, the confined states are progressively absorbed by the black hole without any supply from spatial infinity, representing quasibound states that decay with lifetimes given by
\begin{equation}
    \tau=-\,N(t)\left(\frac{dN}{dt}\right)^{-1}=\frac{4N(t)}{|A_{2}|^{2}+|A_{3}|^{2}}\,,\label{lifetime}
\end{equation}
where $A_{2}$ and $A_{3}$ are the amplitudes of the ingoing modes of each quasibound state with fermion number $N(t)$. Note that in the adiabatic approximation each quasibound state is described by the same solution, up to an overall factor, while it is absorbed. Consequently, its lifetime is not affected by the absorption and can only vary slowly with the nonstationary axial mode of torsion.

Thereby, as in the case of GR, there is neither amplification of the flux of the scattered fermions nor growth of the confined states, which agrees with the Pauli exclusion principle that limits the maximal occupation number of each mode.

\subsection{Energy current}

In order to compute the energy current of the Dirac field, we consider the gauge-invariant Noether current~\cite{Obukhov:2006ge,Toth:2016smd}:
\begin{equation}
 \mathcal{Z}^{\mu}_{\xi}
 =\frac{i}{2}\left(\bar\psi\gamma^{\mu}\mathcal K_{\xi}\psi
 -\mathcal K_{\xi}\bar\psi\,\gamma^{\mu}\psi\right)-\xi^{\mu} \mathcal{L}_{\psi}\,,
\end{equation}
where
\begin{align}
    \mathcal K_\xi\psi&=\xi^\mu\partial_\mu\psi+\frac{1}{8}\Theta_{\xi}^{ab}[\gamma_{a},\gamma_{b}]\psi\,, \quad \mathcal K_\xi\bar\psi=\xi^\mu\partial_\mu\bar\psi-\frac{1}{8}\Theta^{ab}_{\xi}\bar\psi[\gamma_{a},\gamma_{b}]\,,\\
    \Theta^{ab}_{\xi}&=\frac{1}{2}\left(e^{a\mu}\mathcal L_{\xi}e^{b}{}_{\mu}-e^{b\mu}\mathcal L_{\xi}e^{a}{}_{\mu}\right), \quad \mathcal{L}_{\psi}=\frac{i}{2}\Bigl(\bar{\psi}\gamma^{\mu}\nabla_{\mu}\psi-\nabla_{\mu}\bar{\psi}\gamma^{\mu}\psi-\frac{i}{4}\bar{\psi}\gamma^{5}\gamma^{\mu}S_{\mu}\psi\Bigr)-\mu\bar{\psi}\psi\,.
\end{align}
Specifically, in the Carter orthonormal frame we have
\begin{equation}
    \mathcal{L}_{\xi}e^{a}{}_{\mu}=0\,, \quad \Theta^{ab}_{\xi}=0\,,
\end{equation}
so that the Noether current associated with the time Killing vector takes the compact form
\begin{equation}
 \mathcal{Z}^{\mu}_{\partial_{t}}
 =\frac{i}{2}\left(\bar\psi\gamma^{\mu}\partial_{t}\psi
 -\partial_{t}\bar\psi\,\gamma^{\mu}\psi\right)-\delta^{\mu}{}_{t} \mathcal{L}_{\psi}\,.
\end{equation}

Thereby, the energy current of the Dirac field towards the black hole through a sphere of radius $r$ reads:
\begin{equation}
    \frac{dE}{dt}=-\,r^{2}\int_{0}^{2\pi}\int_{0}^{\pi}\mathcal{Z}^{r}_{\partial_{t}}(t,r,\vartheta)\sin\vartheta\,d\vartheta\, d\varphi\,,
\end{equation} 
where
\begin{align}
    \mathcal{Z}^{r}_{\partial_{t}}(t,r,\vartheta)=&\;\frac{1}{2r^{2}}\Bigl\{
\frac{i}{2}\left[\left(\bar{R}_{1}(t,r)\,\partial_{t}R_{1}(t,r)+R_{3}(t,r)\,\partial_{t}\bar{R}_{3}(t,r)-R_{1}(t,r)\,\partial_{t}\bar{R}_{1}(t,r)-\bar{R}_{3}(t,r)\,\partial_{t}R_{3}(t,r)\right)|S_{1}(\vartheta)|^2\right.\nonumber\\
&\left.\hspace{-0.06em}+\left(R_{2}(t,r)\,\partial_{t}\bar{R}_{2}(t,r)+\bar{R}_{4}(t,r)\,\partial_{t}R_{4}(t,r)-\bar{R}_{2}(t,r)\,\partial_{t}R_{2}(t,r)-R_{4}(t,r)\,\partial_{t}\bar{R}_{4}(t,r)\right)|S_{2}(\vartheta)|^2\right]\nonumber\\
&+\omega\left[\left(|R_{1}(t,r)|^2-|R_{3}(t,r)|^2\right)|S_{1}(\vartheta)|^2+\left(|R_{4}(t,r)|^2-|R_{2}(t,r)|^2\right)|S_{2}(\vartheta)|^2\right]+a\mathcal{X}(t,r,\vartheta)\Bigr\}\,,
\end{align}
with $\mathcal{X}(t,r,\vartheta)$ a cumbersome combination of the time-radial and angular functions that does not contribute to the energy current, since the orthogonality relations~\eqref{orthogonality} between the angular functions of the neighbouring multipoles with the same spin projection imply
\begin{equation}
    \int_{0}^{\pi}\mathcal{X}(t,r,\vartheta)\sin\vartheta\,d\vartheta=0\,.
\end{equation}

Taking into account the normalisation condition~\eqref{norm_cond}, the energy current of the ingoing modes~\eqref{NHsol_1}-\eqref{NHsolpm4} that reach the event horizon at a fixed advanced time $v=t+r^{*}$ takes then the following expression at leading order:
\begin{align}
\frac{dE_{h}}{dt}=&\;\lim_{r^{*}\to\,-\,\infty}\frac{1}{4}\Bigl\{
\frac{i}{2}\left(\bar{R}_{2}(t,r^{*})\,\partial_{t}R_{2}(t,r^{*})+\bar{R}_{3}(t,r^{*})\,\partial_{t}R_{3}(t,r^{*})-R_{2}(t,r^{*})\,\partial_{t}\bar{R}_{2}(t,r^{*})-R_{3}(t,r^{*})\,\partial_{t}\bar{R}_{3}(t,r^{*})\right)\nonumber\\
&+\omega\left(|R_{2}(t,r^{*})|^2+|R_{3}(t,r^{*})|^2\right)\Bigr\}\Big|_{t=v-r^{*}}\,.
\end{align}
Thus, the energy current at the event horizon takes the same form as in the massless case, since the mass of the Dirac fermion is redshifted away:
\begin{equation}
    \frac{dE_{h}}{dt}=\frac{1}{4}\left(|A_{2}|^{2}+|A_{3}|^{2}\right)\left(\omega-\frac{3a\gamma}{2mr_{h}}\int_{v}^{\infty}\partial_{s} f(s,r_{h})\,ds\right),\label{Ecurrent}
\end{equation}
with
\begin{equation}
    \gamma =\frac{|A_{3}|^{2}-|A_{2}|^{2}}{|A_{3}|^{2}+|A_{2}|^{2}}\,, \quad -\,1 \le \gamma \le 1\,.
\end{equation}
Hence, the energy current becomes negative for modes with frequencies in the range:
\begin{equation}
    \omega < \frac{3a\gamma}{2mr_{h}}\int_{v}^{\infty}\partial_{s} f(s,r_{h})\,ds\,,\label{rangeEext}
\end{equation}
indicating an outward flow of energy carried by the Dirac field at the event horizon. Since the ingoing modes with frequencies above the mass threshold are given by the transmitted part of incident waves, whereas those with frequencies below it are given by the waves of the quasibound states, this range splits into
\begin{equation}
    \mu < \omega < \frac{3a\gamma}{2mr_{h}}\int_{v}^{\infty}\partial_{s}f(s,r_{h})\,ds\,,\label{rangeEextScat}
\end{equation}
and
\begin{equation}
    \omega < \frac{3a\gamma}{2mr_{h}}\int_{v}^{\infty}\partial_{s}f(s,r_{h})\,ds\,, \quad \omega < \mu\,, \label{rangeEextBound}
\end{equation}
respectively for the energy extraction through scattered and confined fermions.

Likewise, considering the asymptotic solutions~\eqref{inf_solMassive1}-\eqref{inf_solMassive4} for frequencies larger than the mass parameter, the cross terms between the incident and reflected waves of each pair also cancel out, whereas the contributions of the time derivatives of the functions $\Omega^{(\pm)}_{\infty}(t,r^{*})$ and $\Theta^{(\pm)}_{\infty}(t,r^{*})$ vanish at spatial infinity and those of the time derivatives of the amplitudes are negligible under the approximation of slowly varying amplitudes, which overall reduces the form of the energy current in the asymptotic region as follows:
\begin{align}
    \frac{dE_{\infty}}{dt}&=\frac{\omega\sqrt{\omega^{2}-\mu^{2}}}{2\bigl(\omega+\sqrt{\omega^{2}-\mu^{2}}\bigr)}\biggl(\biggl|C_{2}\biggl(t+\frac{\omega r^{*}}{\sqrt{\omega^{2}-\mu^{2}}}\biggr)\biggr|^{2}+\biggl|C_{3}\biggl(t+\frac{\omega r^{*}}{\sqrt{\omega^{2}-\mu^{2}}}\biggr)\biggr|^{2}\nonumber\\
    &\quad-\biggl|D_{1}\biggl(t-\frac{\omega r^{*}}{\sqrt{\omega^{2}-\mu^{2}}}\biggr)\biggr|^{2}-\biggl|D_{4}\biggl(t-\frac{\omega r^{*}}{\sqrt{\omega^{2}-\mu^{2}}}\biggr)\biggr|^{2}\biggr)\,.\label{Einf}
\end{align}

In contrast with the Dirac current, the Noether current of the Dirac field associated with the time Killing vector is not conserved in the nonstationary case, but satisfies the balance equation
\begin{equation}
    \nabla_{\mu}\mathcal{Z}^{\mu}_{\partial_{t}}=-\,\frac{1}{8}\,\bar{\psi}\gamma^{5}\gamma^{\mu}\psi\,\partial_{t}S_{\mu}\,.\label{eqbalance}
\end{equation}
Thereby, the Dirac energy currents at the event horizon and at spatial infinity are not related by a strict conservation law, but differ by the rate of change of the energy of the Dirac field in the intermediate region and by the energy exchanged with the axial mode of torsion.

For frequencies smaller than the mass parameter, the decaying solutions~\eqref{inf_solBound1}-\eqref{inf_solBoundpm4} provide instead a vanishing energy current at spatial infinity:
\begin{equation}
    \frac{dE_{\infty}}{dt}=0\,.\label{EinfBound}
\end{equation}
Accordingly, the energy of the confined states is not supplied from the asymptotic region, but changes only through the energy exchanged with the nonstationary axial mode of torsion in the exterior region and through the energy current~\eqref{Ecurrent} at the event horizon, evaluated with the frequency and the amplitudes of each quasibound state, which shall be determined in Sec.~\ref{sec:QB}.

\section{Spectrum and lifetimes of the quasibound states}\label{sec:QB}

As previously mentioned, the frequencies of the quasibound states are selected by boundary conditions at the event horizon and at spatial infinity. In this section, we determine the spectrum and lifetimes of the quasibound states in the presence of the nonstationary axial mode of torsion under the hydrogen-like approximation $m\mu \ll 1$.

\subsection{Hydrogen-like spectrum}

First of all, we compute under the adiabatic approximation the frequencies of the quasibound states and their time-radial functions in the far region $r \gg r_{h}$ from Eqs.~\eqref{Rad1}-\eqref{RadMinus4}, where the powers of the metric function $\Psi(r)$ can be expanded at first order in $m/r$ as
\begin{equation}
    \Psi^{p}(r) \approx 1-\frac{2pm}{r}\,, \quad p \in \mathbb{R}\,.\label{farPsi}
\end{equation}
Since Eqs.~\eqref{Rad1}-\eqref{Rad4} do not involve the functions $R^{(\pm)}_{i}(t,r)$ of the neighbouring multipoles, we first solve them for the functions $R_{i}(t,r)$ and then obtain the functions $R^{(\pm)}_{i}(t,r)$ from Eqs.~\eqref{RadPlus1}-\eqref{RadMinus4}. In addition, since Eqs.~\eqref{Rad1}-\eqref{RadMinus4} and~\eqref{angular1MasslessSol}-\eqref{SminusExplicit2} are invariant under the change of sign of $\lambda$ together with that of the functions $R_{2}(t,r)$, $R_{4}(t,r)$, $S_{2}(\vartheta)$, $R^{(\pm)}_{2}(t,r)$, $R^{(\pm)}_{4}(t,r)$ and $S^{(\pm)}_{2}(\vartheta)$, up to the interchange of the two neighbouring multipoles, we consider positive values of $\lambda$ without any loss of generality.

Focusing then on Eqs.~\eqref{Rad1}-\eqref{Rad4}, the boundary conditions reducing the time-radial solutions in the near-horizon region to the ingoing modes~\eqref{NHsol_1}-\eqref{NHsol_4} lead to a constraint that the solutions must fulfil at large distances. Specifically, Eqs.~\eqref{Rad1}-\eqref{Rad4} involve
\begin{align}
    &r\sqrt{\Psi(r)}\,\partial_{r}\bigl(R_{1}(t,r)\bar{R}_{2}(t,r)+\bar{R}_{1}(t,r)R_{2}(t,r)+R_{4}(t,r)\bar{R}_{3}(t,r)+\bar{R}_{4}(t,r)R_{3}(t,r)\bigr)\nonumber\\
    &\quad=2\lambda\bigl(|R_{1}(t,r)|^{2}+|R_{2}(t,r)|^{2}+|R_{3}(t,r)|^{2}+|R_{4}(t,r)|^{2}\bigr)\nonumber\\
    &\quad-\frac{4ak\mu}{4\lambda^{2}-1}\bigl(R_{1}(t,r)\bar{R}_{4}(t,r)+\bar{R}_{1}(t,r)R_{4}(t,r)+R_{2}(t,r)\bar{R}_{3}(t,r)+\bar{R}_{2}(t,r)R_{3}(t,r)\bigr)\nonumber\\
    &\quad+\frac{i}{r\sqrt{\Psi(r)}}\Bigl[2\left(\omega r^{2}-ak\right)+\frac{3}{2}N_{1}\kappa_{\rm s}r-3af(t,r)\Bigr]\bigl(R_{1}(t,r)\bar{R}_{2}(t,r)-\bar{R}_{1}(t,r)R_{2}(t,r)\bigr)\nonumber\\
    &\quad+\frac{i}{r\sqrt{\Psi(r)}}\Bigl[2\left(\omega r^{2}-ak\right)-\frac{3}{2}N_{1}\kappa_{\rm s}r+3af(t,r)\Bigr]\bigl(R_{4}(t,r)\bar{R}_{3}(t,r)-\bar{R}_{4}(t,r)R_{3}(t,r)\bigr)\nonumber\\
    &\quad-\frac{r}{\sqrt{\Psi(r)}}\bigl(\bar{R}_{2}(t,r)\partial_{t}R_{1}(t,r)+R_{2}(t,r)\partial_{t}\bar{R}_{1}(t,r)-\bar{R}_{1}(t,r)\partial_{t}R_{2}(t,r)-R_{1}(t,r)\partial_{t}\bar{R}_{2}(t,r)\bigr)\nonumber\\
    &\quad-\frac{r}{\sqrt{\Psi(r)}}\bigl(\bar{R}_{3}(t,r)\partial_{t}R_{4}(t,r)+R_{3}(t,r)\partial_{t}\bar{R}_{4}(t,r)-\bar{R}_{4}(t,r)\partial_{t}R_{3}(t,r)-R_{4}(t,r)\partial_{t}\bar{R}_{3}(t,r)\bigr)\,,
\end{align}
whose radial derivative is bounded from below as
\begin{align}
    &r\sqrt{\Psi(r)}\,\partial_{r}\bigl(R_{1}(t,r)\bar{R}_{2}(t,r)+\bar{R}_{1}(t,r)R_{2}(t,r)+R_{4}(t,r)\bar{R}_{3}(t,r)+\bar{R}_{4}(t,r)R_{3}(t,r)\bigr)\nonumber\\
    &\quad\geq\biggl[2\lambda-\frac{4|ak|\mu}{|4\lambda^{2}-1|}-\frac{2|\omega r^{2}-ak|}{r\sqrt{\Psi(r)}}-\frac{3|N_{1}\kappa_{\rm s}|}{2\sqrt{\Psi(r)}}-\frac{3|af(t,r)|}{r\sqrt{\Psi(r)}}\biggr]\bigl(|R_{1}(t,r)|^{2}+|R_{2}(t,r)|^{2}+|R_{3}(t,r)|^{2}+|R_{4}(t,r)|^{2}\bigr)\nonumber\\
    &\quad-\frac{2r}{\sqrt{\Psi(r)}}\bigl(|R_{2}(t,r)||\partial_{t}R_{1}(t,r)|+|R_{1}(t,r)||\partial_{t}R_{2}(t,r)|+|R_{3}(t,r)||\partial_{t}R_{4}(t,r)|+|R_{4}(t,r)||\partial_{t}R_{3}(t,r)|\bigr)\,.
\end{align}
Thus, under the adiabatic approximation
\begin{equation}
    \left|\frac{\partial_{t}R_{i}(t,r)}{R_{i}(t,r)}\right| \ll \sqrt{\mu^2-\omega^2}\,,
\end{equation}
the previous expression implies
\begin{align}
    &\frac{r\sqrt{\Psi(r)}\,\partial_{r}\bigl(R_{1}(t,r)\bar{R}_{2}(t,r)+\bar{R}_{1}(t,r)R_{2}(t,r)+R_{4}(t,r)\bar{R}_{3}(t,r)+\bar{R}_{4}(t,r)R_{3}(t,r)\bigr)}{|R_{1}(t,r)|^{2}+|R_{2}(t,r)|^{2}+|R_{3}(t,r)|^{2}+|R_{4}(t,r)|^{2}}\nonumber\\
    &\quad\geq 2\lambda\biggl(1-\frac{2|ak|\mu}{\lambda|4\lambda^{2}-1|}-\frac{|\omega r^{2}-ak|}{\lambda r\sqrt{\Psi(r)}}-\frac{r\sqrt{\mu^2-\omega^2}}{\lambda\sqrt{\Psi(r)}}-\frac{3|N_{1}\kappa_{\rm s}|}{4\lambda\sqrt{\Psi(r)}}-\frac{3|af(t,r)|}{2\lambda r\sqrt{\Psi(r)}}\biggr)\,.\label{ineq1}
\end{align}
In particular, the positivity condition
\begin{equation}
    \partial_{r}\bigl(R_{1}(t,r)\bar{R}_{2}(t,r)+\bar{R}_{1}(t,r)R_{2}(t,r)+R_{4}(t,r)\bar{R}_{3}(t,r)+\bar{R}_{4}(t,r)R_{3}(t,r)\bigr) > 0\,,\label{gradineq}
\end{equation}
is satisfied between the distances
\begin{equation}
    r\approx r_{h}\biggl\{1+\frac{1}{\lambda^{2}}\biggl[\Bigl|\omega r_{h}-\frac{ak}{r_{h}}\Bigr|+r_{h}\sqrt{\mu^{2}-\omega^{2}}+\frac{3}{4}|N_{1}\kappa_{\rm s}|+\frac{3|af(t,r_{h})|}{2r_{h}}\biggr]^{2}\biggr\}\,,\label{dist1}
\end{equation}
and
\begin{equation}
    r \approx \frac{\lambda}{\omega+\sqrt{\mu^{2}-\omega^{2}}}\,,\label{dist2}
\end{equation}
provided that $3|N_{1}\kappa_{\rm s}/(4\lambda)| \ll 1$ and $3|af(t,r)|/(2\lambda r) \ll 1$. On the other hand, the solutions~\eqref{NHsol_1}-\eqref{NHsol_4} provide at leading order in the near-horizon region
\begin{align}
    &R_{1}(t,r)\bar{R}_{2}(t,r)+\bar{R}_{1}(t,r)R_{2}(t,r)+R_{4}(t,r)\bar{R}_{3}(t,r)+\bar{R}_{4}(t,r)R_{3}(t,r)\nonumber\\
    &\quad=4\lambda\sqrt{\Psi(r)}\bigl(|R_{2}(t,r)|^{2}+|R_{3}(t,r)|^{2}\bigr)-\frac{8ak\mu}{4\lambda^{2}-1}\sqrt{\Psi(r)}\bigl(R_{2}(t,r)\bar{R}_{3}(t,r)+\bar{R}_{2}(t,r)R_{3}(t,r)\bigr)\,,
\end{align}
which leads to
\begin{equation}
    \frac{R_{1}(t,r)\bar{R}_{2}(t,r)+\bar{R}_{1}(t,r)R_{2}(t,r)+R_{4}(t,r)\bar{R}_{3}(t,r)+\bar{R}_{4}(t,r)R_{3}(t,r)}{|R_{2}(t,r)|^{2}+|R_{3}(t,r)|^{2}} \geq 4\lambda\sqrt{\Psi(r)}\biggl(1-\frac{2|ak|\mu}{\lambda|4\lambda^{2}-1|}\biggr)\,.\label{ineq2}
\end{equation}
Therefore, the combination $R_{1}(t,r)\bar{R}_{2}(t,r)+\bar{R}_{1}(t,r)R_{2}(t,r)+R_{4}(t,r)\bar{R}_{3}(t,r)+\bar{R}_{4}(t,r)R_{3}(t,r)$ is positive at the radial distance~\eqref{dist1}, which lies in the near-horizon region, so that it remains positive up to the radial distance~\eqref{dist2}, in virtue of the condition~\eqref{gradineq}. 

Defining the combinations
\begin{align}
    P_{\pm}(t,r)&=R_{1}(t,r)+R_{3}(t,r)\pm\bigl(R_{2}(t,r)+R_{4}(t,r)\bigr)\,,\label{Pdef}\\
    Q_{\pm}(t,r)&=R_{1}(t,r)-R_{3}(t,r)\mp\bigl(R_{2}(t,r)-R_{4}(t,r)\bigr)\,,\label{Qdef}
\end{align}
Eqs.~\eqref{Rad1}-\eqref{Rad4} separate as
\begin{align}
    &\partial_{r}P_{+}(t,r)-\left(\lambda-\frac{2ak\mu}{4\lambda^{2}-1}\right)\frac{P_{+}(t,r)}{r\sqrt{\Psi(r)}}-i\left[\frac{1}{\Psi(r)}\left(\omega-\frac{ak}{r^{2}}\right)+\frac{\mu}{\sqrt{\Psi(r)}}\right]Q_{+}(t,r)+\frac{1}{\Psi(r)}\,\partial_{t}Q_{+}(t,r)\nonumber\\
    &\quad=\frac{i}{2\Psi(r)}\biggl(\frac{3N_{1}\kappa_{\rm s}}{2r}-\frac{3af(t,r)}{r^{2}}\biggr)\bigl(P_{-}(t,r)-Q_{-}(t,r)\bigr)\,,\label{PQ1}\\
    &\partial_{r}Q_{+}(t,r)+\left(\lambda-\frac{2ak\mu}{4\lambda^{2}-1}\right)\frac{Q_{+}(t,r)}{r\sqrt{\Psi(r)}}-i\left[\frac{1}{\Psi(r)}\left(\omega-\frac{ak}{r^{2}}\right)-\frac{\mu}{\sqrt{\Psi(r)}}\right]P_{+}(t,r)+\frac{1}{\Psi(r)}\,\partial_{t}P_{+}(t,r)\nonumber\\
    &\quad=-\,\frac{i}{2\Psi(r)}\biggl(\frac{3N_{1}\kappa_{\rm s}}{2r}-\frac{3af(t,r)}{r^{2}}\biggr)\bigl(P_{-}(t,r)-Q_{-}(t,r)\bigr)\,,\label{PQ2}\\
    &\partial_{r}P_{-}(t,r)+\left(\lambda+\frac{2ak\mu}{4\lambda^{2}-1}\right)\frac{P_{-}(t,r)}{r\sqrt{\Psi(r)}}-i\left[\frac{1}{\Psi(r)}\left(\omega-\frac{ak}{r^{2}}\right)+\frac{\mu}{\sqrt{\Psi(r)}}\right]Q_{-}(t,r)+\frac{1}{\Psi(r)}\,\partial_{t}Q_{-}(t,r)\nonumber\\
    &\quad=\frac{i}{2\Psi(r)}\biggl(\frac{3N_{1}\kappa_{\rm s}}{2r}-\frac{3af(t,r)}{r^{2}}\biggr)\bigl(P_{+}(t,r)-Q_{+}(t,r)\bigr)\,,\label{PQ3}\\
    &\partial_{r}Q_{-}(t,r)-\left(\lambda+\frac{2ak\mu}{4\lambda^{2}-1}\right)\frac{Q_{-}(t,r)}{r\sqrt{\Psi(r)}}-i\left[\frac{1}{\Psi(r)}\left(\omega-\frac{ak}{r^{2}}\right)-\frac{\mu}{\sqrt{\Psi(r)}}\right]P_{-}(t,r)+\frac{1}{\Psi(r)}\,\partial_{t}P_{-}(t,r)\nonumber\\
    &\quad=-\,\frac{i}{2\Psi(r)}\biggl(\frac{3N_{1}\kappa_{\rm s}}{2r}-\frac{3af(t,r)}{r^{2}}\biggr)\bigl(P_{+}(t,r)-Q_{+}(t,r)\bigr)\,,\label{PQ4}
\end{align}
which are only coupled with each other by the torsion contributions on their right-hand sides. Differentiating then Eqs.~\eqref{PQ1} and~\eqref{PQ3} with respect to the radial coordinate, as well as Eqs.~\eqref{PQ2} and~\eqref{PQ4} with respect to time, leads to the second-order equations
\begin{align}
    &\partial^{2}_{r}P_{+}(t,r)+\frac{1}{\Psi^{2}(r)}\left(\omega^2-\mu^2+\frac{2m\mu^{2}}{r}-\frac{2a\omega k}{r^2}\right)P_{+}(t,r)+\frac{2i}{\Psi^{2}(r)}\left(\omega-\frac{ak}{r^{2}}\right)\partial_{t}P_{+}(t,r)-\frac{1}{\Psi^{2}(r)}\partial^{2}_{t}P_{+}(t,r)\nonumber\\
    &-\left(\lambda-\frac{2ak\mu}{4\lambda^2-1}\right)\left[\left(\lambda-\frac{2ak\mu}{4\lambda^2-1}\right)\frac{1}{r^2\Psi(r)}-\frac{1}{r^2\sqrt{\Psi(r)}}-\frac{m}{r^3\Psi^{3/2}(r)}\right]P_{+}(t,r)\nonumber\\
    &+i\left[\frac{2m}{r^{2}\Psi^{2}(r)}\left(\omega-\frac{ak}{r^{2}}\right)+\frac{m\mu}{r^{2}\Psi^{3/2}(r)}-\frac{2ak}{r^{3}\Psi(r)}\right]Q_{+}(t,r)-\frac{2m}{r^{2}\Psi^{2}(r)}\partial_{t}Q_{+}(t,r)\nonumber\\
    &\quad=\frac{1}{2\Psi(r)}\left[\frac{1}{\Psi(r)}\left(\omega-\frac{ak}{r^{2}}\right)+\frac{\mu}{\sqrt{\Psi(r)}}\right]\left(\frac{3N_{1}\kappa_{\rm s}}{2r}-\frac{3af(t,r)}{r^{2}}\right)\bigl(P_{-}(t,r)-Q_{-}(t,r)\bigr)\nonumber\\
    &\quad+\frac{i}{2\Psi^{2}(r)}\left(\frac{3N_{1}\kappa_{\rm s}}{2r}-\frac{3af(t,r)}{r^{2}}\right)\partial_{t}\bigl(P_{-}(t,r)-Q_{-}(t,r)\bigr)-\frac{3ia\partial_{t}f(t,r)}{2r^{2}\Psi^{2}(r)}\bigl(P_{-}(t,r)-Q_{-}(t,r)\bigr)\nonumber\\
    &\quad+\frac{i}{2r\Psi^{3/2}(r)}\left(\lambda-\frac{2ak\mu}{4\lambda^{2}-1}\right)\left(\frac{3N_{1}\kappa_{\rm s}}{2r}-\frac{3af(t,r)}{r^{2}}\right)\bigl(P_{-}(t,r)-Q_{-}(t,r)\bigr)\nonumber\\
    &\quad+\frac{i}{2}\partial_{r}\left[\frac{1}{\Psi(r)}\left(\frac{3N_{1}\kappa_{\rm s}}{2r}-\frac{3af(t,r)}{r^{2}}\right)\bigl(P_{-}(t,r)-Q_{-}(t,r)\bigr)\right],\label{secondorder1}\\
    &\partial^{2}_{r}P_{-}(t,r)+\frac{1}{\Psi^{2}(r)}\left(\omega^2-\mu^2+\frac{2m\mu^{2}}{r}-\frac{2a\omega k}{r^2}\right)P_{-}(t,r)+\frac{2i}{\Psi^{2}(r)}\left(\omega-\frac{ak}{r^{2}}\right)\partial_{t}P_{-}(t,r)-\frac{1}{\Psi^{2}(r)}\partial^{2}_{t}P_{-}(t,r)\nonumber\\
    &-\left(\lambda+\frac{2ak\mu}{4\lambda^2-1}\right)\left[\left(\lambda+\frac{2ak\mu}{4\lambda^2-1}\right)\frac{1}{r^2\Psi(r)}+\frac{1}{r^2\sqrt{\Psi(r)}}+\frac{m}{r^3\Psi^{3/2}(r)}\right]P_{-}(t,r)\nonumber\\
    &+i\left[\frac{2m}{r^{2}\Psi^{2}(r)}\left(\omega-\frac{ak}{r^{2}}\right)+\frac{m\mu}{r^{2}\Psi^{3/2}(r)}-\frac{2ak}{r^{3}\Psi(r)}\right]Q_{-}(t,r)-\frac{2m}{r^{2}\Psi^{2}(r)}\partial_{t}Q_{-}(t,r)\nonumber\\
    &\quad=\frac{1}{2\Psi(r)}\left[\frac{1}{\Psi(r)}\left(\omega-\frac{ak}{r^{2}}\right)+\frac{\mu}{\sqrt{\Psi(r)}}\right]\left(\frac{3N_{1}\kappa_{\rm s}}{2r}-\frac{3af(t,r)}{r^{2}}\right)\bigl(P_{+}(t,r)-Q_{+}(t,r)\bigr)\nonumber\\
    &\quad+\frac{i}{2\Psi^{2}(r)}\left(\frac{3N_{1}\kappa_{\rm s}}{2r}-\frac{3af(t,r)}{r^{2}}\right)\partial_{t}\bigl(P_{+}(t,r)-Q_{+}(t,r)\bigr)-\frac{3ia\partial_{t}f(t,r)}{2r^{2}\Psi^{2}(r)}\bigl(P_{+}(t,r)-Q_{+}(t,r)\bigr)\nonumber\\
    &\quad-\frac{i}{2r\Psi^{3/2}(r)}\left(\lambda+\frac{2ak\mu}{4\lambda^{2}-1}\right)\left(\frac{3N_{1}\kappa_{\rm s}}{2r}-\frac{3af(t,r)}{r^{2}}\right)\bigl(P_{+}(t,r)-Q_{+}(t,r)\bigr)\nonumber\\
    &\quad+\frac{i}{2}\partial_{r}\left[\frac{1}{\Psi(r)}\left(\frac{3N_{1}\kappa_{\rm s}}{2r}-\frac{3af(t,r)}{r^{2}}\right)\bigl(P_{+}(t,r)-Q_{+}(t,r)\bigr)\right],\label{secondorder2}
\end{align}
which are reduced in the far region to\footnote{Note that in the far region the terms of order $m/r$ have been neglected, except in the combination $\omega^2-\mu^2\Psi(r)$, which vanishes at the radius~\eqref{turningRadius}, so that the associated term cannot be neglected with respect to the difference $\omega^2-\mu^2$ as this radius is approached.}:
\begin{align}
    &\partial^{2}_{r}P_{+}(t,r)+\left[\omega^2-\mu^2+\frac{2m\mu^{2}}{r}-\frac{2a\omega k}{r^2}-\frac{1}{r^2}\left(\lambda-\frac{2ak\mu}{4\lambda^2-1}\right)\left(\lambda-1-\frac{2ak\mu}{4\lambda^2-1}\right)\right]P_{+}(t,r)\nonumber\\
    &+2i\left(\omega-\frac{ak}{r^{2}}\right)\partial_{t}P_{+}(t,r)-\partial^{2}_{t}P_{+}(t,r)-\frac{2iak}{r^{3}}Q_{+}(t,r)\nonumber\\
    &\quad=\frac{1}{2}\left(\frac{3N_{1}\kappa_{\rm s}}{2r}-\frac{3af(t,r)}{r^{2}}\right)\left[\left(\omega+\mu-\frac{ak}{r^{2}}\right)\bigl(P_{-}(t,r)-Q_{-}(t,r)\bigr)+i\partial_{t}\bigl(P_{-}(t,r)-Q_{-}(t,r)\bigr)\right]\nonumber\\
    &\quad-\frac{3ia\partial_{t}f(t,r)}{2r^{2}}\bigl(P_{-}(t,r)-Q_{-}(t,r)\bigr)+\frac{i}{2}\partial_{r}\left[\left(\frac{3N_{1}\kappa_{\rm s}}{2r}-\frac{3af(t,r)}{r^{2}}\right)\bigl(P_{-}(t,r)-Q_{-}(t,r)\bigr)\right]\nonumber\\
    &\quad+\frac{i}{2r}\left(\lambda-\frac{2ak\mu}{4\lambda^{2}-1}\right)\left(\frac{3N_{1}\kappa_{\rm s}}{2r}-\frac{3af(t,r)}{r^{2}}\right)\bigl(P_{-}(t,r)-Q_{-}(t,r)\bigr)\,,\label{reducedsecondorder1}\\
    &\partial^{2}_{r}P_{-}(t,r)+\left[\omega^2-\mu^2+\frac{2m\mu^{2}}{r}-\frac{2a\omega k}{r^2}-\frac{1}{r^2}\left(\lambda+\frac{2ak\mu}{4\lambda^2-1}\right)\left(\lambda+1+\frac{2ak\mu}{4\lambda^2-1}\right)\right]P_{-}(t,r)\nonumber\\
    &+2i\left(\omega-\frac{ak}{r^{2}}\right)\partial_{t}P_{-}(t,r)-\partial^{2}_{t}P_{-}(t,r)-\frac{2iak}{r^{3}}Q_{-}(t,r)\nonumber\\
    &\quad=\frac{1}{2}\left(\frac{3N_{1}\kappa_{\rm s}}{2r}-\frac{3af(t,r)}{r^{2}}\right)\left[\left(\omega+\mu-\frac{ak}{r^{2}}\right)\bigl(P_{+}(t,r)-Q_{+}(t,r)\bigr)+i\partial_{t}\bigl(P_{+}(t,r)-Q_{+}(t,r)\bigr)\right]\nonumber\\
    &\quad-\frac{3ia\partial_{t}f(t,r)}{2r^{2}}\bigl(P_{+}(t,r)-Q_{+}(t,r)\bigr)+\frac{i}{2}\partial_{r}\left[\left(\frac{3N_{1}\kappa_{\rm s}}{2r}-\frac{3af(t,r)}{r^{2}}\right)\bigl(P_{+}(t,r)-Q_{+}(t,r)\bigr)\right]\nonumber\\
    &\quad-\frac{i}{2r}\left(\lambda+\frac{2ak\mu}{4\lambda^{2}-1}\right)\left(\frac{3N_{1}\kappa_{\rm s}}{2r}-\frac{3af(t,r)}{r^{2}}\right)\bigl(P_{+}(t,r)-Q_{+}(t,r)\bigr)\,.\label{reducedsecondorder2}
\end{align}
Expanding the positive angular eigenvalue in Taylor series with respect to the Kerr angular momentum~\cite{Dolan:2009kj}:
\begin{equation}
    \lambda=\left(j+\frac{1}{2}\right)\left(1-\frac{a\omega k}{j\left(j+1\right)}\right), \quad j=|k|,|k|+1,|k|+2,\dots\,, \quad k= \pm\,\frac{1}{2},\pm\,\frac{3}{2},\dots\,,\label{angeigenexp}
\end{equation}
Eqs.~\eqref{reducedsecondorder1}-\eqref{reducedsecondorder2} take at first order in the Kerr angular momentum the form
\begin{align}
    &\partial^{2}_{r}P_{+}(t,r)+\left[\omega^2-\mu^2+\frac{2m\mu^{2}}{r}-\frac{1}{r^2}\left(j-\frac{1}{2}\right)\left(j+\frac{1}{2}\right)\right]P_{+}(t,r)\nonumber\\
    &\quad=\frac{a(\omega-\mu)k}{(j+1)r^{2}}P_{+}(t,r)-2i\left(\omega-\frac{ak}{r^{2}}\right)\partial_{t}P_{+}(t,r)+\partial^{2}_{t}P_{+}(t,r)+\frac{2iak}{r^{3}}Q_{+}(t,r)\nonumber\\
    &\quad+\frac{1}{2}\left(\frac{3N_{1}\kappa_{\rm s}}{2r}-\frac{3af(t,r)}{r^{2}}\right)\Bigl[\left(\omega+\mu\right)\bigl(P_{-}(t,r)-Q_{-}(t,r)\bigr)+i\partial_{t}\bigl(P_{-}(t,r)-Q_{-}(t,r)\bigr)\Bigr]\nonumber\\
    &\quad-\frac{3ia\partial_{t}f(t,r)}{2r^{2}}\bigl(P_{-}(t,r)-Q_{-}(t,r)\bigr)+\frac{i}{2}\partial_{r}\left[\left(\frac{3N_{1}\kappa_{\rm s}}{2r}-\frac{3af(t,r)}{r^{2}}\right)\bigl(P_{-}(t,r)-Q_{-}(t,r)\bigr)\right]\nonumber\\
    &\quad+\frac{i}{2r}\left(j+\frac{1}{2}\right)\left(\frac{3N_{1}\kappa_{\rm s}}{2r}-\frac{3af(t,r)}{r^{2}}\right)\bigl(P_{-}(t,r)-Q_{-}(t,r)\bigr)\nonumber\\
    &\quad-\frac{3N_{1}\kappa_{\rm s}ak}{4r^{3}}\bigl(P_{-}(t,r)-Q_{-}(t,r)\bigr)-\frac{3iN_{1}\kappa_{\rm s}ak\bigl((2j+1)\omega+\mu\bigr)}{8j(j+1)r^{2}}\bigl(P_{-}(t,r)-Q_{-}(t,r)\bigr)\,,\label{finaleq1}\\
    &\partial^{2}_{r}P_{-}(t,r)+\left[\omega^2-\mu^2+\frac{2m\mu^{2}}{r}-\frac{1}{r^2}\left(j+\frac{1}{2}\right)\left(j+\frac{3}{2}\right)\right]P_{-}(t,r)\nonumber\\
    &\quad=-\,\frac{a(\omega-\mu)k}{jr^{2}}P_{-}(t,r)-2i\left(\omega-\frac{ak}{r^{2}}\right)\partial_{t}P_{-}(t,r)+\partial^{2}_{t}P_{-}(t,r)+\frac{2iak}{r^{3}}Q_{-}(t,r)\nonumber\\
    &\quad+\frac{1}{2}\left(\frac{3N_{1}\kappa_{\rm s}}{2r}-\frac{3af(t,r)}{r^{2}}\right)\Bigl[\left(\omega+\mu\right)\bigl(P_{+}(t,r)-Q_{+}(t,r)\bigr)+i\partial_{t}\bigl(P_{+}(t,r)-Q_{+}(t,r)\bigr)\Bigr]\nonumber\\
    &\quad-\frac{3ia\partial_{t}f(t,r)}{2r^{2}}\bigl(P_{+}(t,r)-Q_{+}(t,r)\bigr)+\frac{i}{2}\partial_{r}\left[\left(\frac{3N_{1}\kappa_{\rm s}}{2r}-\frac{3af(t,r)}{r^{2}}\right)\bigl(P_{+}(t,r)-Q_{+}(t,r)\bigr)\right]\nonumber\\
    &\quad-\frac{i}{2r}\left(j+\frac{1}{2}\right)\left(\frac{3N_{1}\kappa_{\rm s}}{2r}-\frac{3af(t,r)}{r^{2}}\right)\bigl(P_{+}(t,r)-Q_{+}(t,r)\bigr)\nonumber\\
    &\quad-\frac{3N_{1}\kappa_{\rm s}ak}{4r^{3}}\bigl(P_{+}(t,r)-Q_{+}(t,r)\bigr)+\frac{3iN_{1}\kappa_{\rm s}ak\bigl((2j+1)\omega-\mu\bigr)}{8j(j+1)r^{2}}\bigl(P_{+}(t,r)-Q_{+}(t,r)\bigr)\,.\label{finaleq2}
\end{align}

In the simplest case with vanishing Kerr angular momentum, spin charge and spin-orbit interaction, Eqs.~\eqref{finaleq1}-\eqref{finaleq2} correspond to the radial equations of the states of a hydrogen-like system with orbital angular momenta $j-\frac{1}{2}$ and $j+\frac{1}{2}$, respectively expressed in terms of the functions $P_{+}(r)$ and $P_{-}(r)$. The solutions of these equations for frequencies smaller than the mass of the Dirac fermion are given by the Whittaker functions~\cite{NIST,Chen:2025enc}:
\begin{align}
    P_{+}(r)&=E_{1}M_{m\mu^{2}\big/\sqrt{\mu^{2}-\omega^{2}},\,j}\bigl(2r\sqrt{\mu^{2}-\omega^{2}}\bigr)+E_{2}W_{m\mu^{2}\big/\sqrt{\mu^{2}-\omega^{2}},\,j}\bigl(2r\sqrt{\mu^{2}-\omega^{2}}\bigr)\,,\label{solPplus}\\
    P_{-}(r)&=E_{3}M_{m\mu^{2}\big/\sqrt{\mu^{2}-\omega^{2}},\,j+1}\bigl(2r\sqrt{\mu^{2}-\omega^{2}}\bigr)+E_{4}W_{m\mu^{2}\big/\sqrt{\mu^{2}-\omega^{2}},\,j+1}\bigl(2r\sqrt{\mu^{2}-\omega^{2}}\bigr)\,,\label{solPminus}
\end{align}
where
\begin{align}
    M_{m\mu^{2}\big/\sqrt{\mu^{2}-\omega^{2}},\,j}\bigl(2r\sqrt{\mu^{2}-\omega^{2}}\bigr)&=\bigl(2r\sqrt{\mu^{2}-\omega^{2}}\bigr)^{j+\frac{1}{2}}e^{-\,r\sqrt{\mu^{2}-\omega^{2}}}\sum_{q=0}^{\infty}w^{+}_{q}r^{q}\,,\label{WhittakerM1}\\
    M_{m\mu^{2}\big/\sqrt{\mu^{2}-\omega^{2}},\,j+1}\bigl(2r\sqrt{\mu^{2}-\omega^{2}}\bigr)&=\bigl(2r\sqrt{\mu^{2}-\omega^{2}}\bigr)^{j+\frac{3}{2}}e^{-\,r\sqrt{\mu^{2}-\omega^{2}}}\sum_{q=0}^{\infty}w^{-}_{q}r^{q}\,,\label{WhittakerM2}\\
    W_{m\mu^{2}\big/\sqrt{\mu^{2}-\omega^{2}},\,j}\bigl(2r\sqrt{\mu^{2}-\omega^{2}}\bigr)&=\bigl(2r\sqrt{\mu^{2}-\omega^{2}}\bigr)^{j+\frac{1}{2}}e^{-\,r\sqrt{\mu^{2}-\omega^{2}}}\Biggl\{\frac{\sum_{q=0}^{\infty}w^{+}_{q}\bigl[\ln\bigl(2r\sqrt{\mu^{2}-\omega^{2}}\bigr)+u^{+}_{q}\bigr]r^{q}}{\left(2j\right)!\,\Gamma\bigl(\frac{1}{2}-j-\frac{m\mu^{2}}{\sqrt{\mu^{2}-\omega^{2}}}\bigr)}\nonumber\\
    &+\frac{\Gamma\bigl(\frac{m\mu^{2}}{\sqrt{\mu^{2}-\omega^{2}}}+j+\frac{1}{2}\bigr)}{\Gamma\bigl(j+\frac{1}{2}-\frac{m\mu^{2}}{\sqrt{\mu^{2}-\omega^{2}}}\bigr)}\sum_{q=1}^{2j}\frac{\left(q-1\right)!}{\left(2j-q\right)!\,\Gamma\bigl(\frac{m\mu^{2}}{\sqrt{\mu^{2}-\omega^{2}}}-j+\frac{1}{2}+q\bigr)}\frac{1}{\bigl(2r\sqrt{\mu^{2}-\omega^{2}}\bigr)^{q}}\Biggr\}\,,\label{WhittakerW1}\\
    W_{m\mu^{2}\big/\sqrt{\mu^{2}-\omega^{2}},\,j+1}\bigl(2r\sqrt{\mu^{2}-\omega^{2}}\bigr)&=\bigl(2r\sqrt{\mu^{2}-\omega^{2}}\bigr)^{j+\frac{3}{2}}e^{-\,r\sqrt{\mu^{2}-\omega^{2}}}\Biggl\{\frac{\sum_{q=0}^{\infty}w^{-}_{q}\bigl[\ln\bigl(2r\sqrt{\mu^{2}-\omega^{2}}\bigr)+u^{-}_{q}\bigr]r^{q}}{\left(2j+2\right)!\,\Gamma\bigl(-\,\frac{1}{2}-j-\frac{m\mu^{2}}{\sqrt{\mu^{2}-\omega^{2}}}\bigr)}\nonumber\\
    &+\frac{\Gamma\bigl(\frac{m\mu^{2}}{\sqrt{\mu^{2}-\omega^{2}}}+j+\frac{3}{2}\bigr)}{\Gamma\bigl(j+\frac{3}{2}-\frac{m\mu^{2}}{\sqrt{\mu^{2}-\omega^{2}}}\bigr)}\sum_{q=1}^{2j+2}\frac{\left(q-1\right)!}{\left(2j+2-q\right)!\,\Gamma\bigl(\frac{m\mu^{2}}{\sqrt{\mu^{2}-\omega^{2}}}-j-\frac{1}{2}+q\bigr)}\frac{1}{\bigl(2r\sqrt{\mu^{2}-\omega^{2}}\bigr)^{q}}\Biggr\}\,,\label{WhittakerW2}
\end{align}
and
\begin{align}
    w^{\pm}_{0}&=1\,, \quad w^{+}_{q+1}=\frac{2\bigl[\bigl(q+j+\frac{1}{2}\bigr)\sqrt{\mu^{2}-\omega^{2}}-m\mu^{2}\bigr]}{(q+1)(q+2j+1)}\,w^{+}_{q}\,, \quad w^{-}_{q+1}=\frac{2\bigl[\bigl(q+j+\frac{3}{2}\bigr)\sqrt{\mu^{2}-\omega^{2}}-m\mu^{2}\bigr]}{(q+1)(q+2j+3)}\,w^{-}_{q}\,,\label{recurrence1}\\
    u^{+}_{0}&=\frac{\Gamma'\bigl(j+\frac{1}{2}-\frac{m\mu^{2}}{\sqrt{\mu^{2}-\omega^{2}}}\bigr)}{\Gamma\bigl(j+\frac{1}{2}-\frac{m\mu^{2}}{\sqrt{\mu^{2}-\omega^{2}}}\bigr)}-\frac{\Gamma'(1)}{\Gamma(1)}-\frac{\Gamma'(2j+1)}{\Gamma(2j+1)}\,, \quad u^{-}_{0}=\frac{\Gamma'\bigl(j+\frac{3}{2}-\frac{m\mu^{2}}{\sqrt{\mu^{2}-\omega^{2}}}\bigr)}{\Gamma\bigl(j+\frac{3}{2}-\frac{m\mu^{2}}{\sqrt{\mu^{2}-\omega^{2}}}\bigr)}-\frac{\Gamma'(1)}{\Gamma(1)}-\frac{\Gamma'(2j+3)}{\Gamma(2j+3)}\,,\\
    u^{+}_{q+1}&=u^{+}_{q}+\frac{1}{q+j+\frac{1}{2}-\frac{m\mu^{2}}{\sqrt{\mu^{2}-\omega^{2}}}}-\frac{1}{q+1}-\frac{1}{q+2j+1}\,, \quad u^{-}_{q+1}=u^{-}_{q}+\frac{1}{q+j+\frac{3}{2}-\frac{m\mu^{2}}{\sqrt{\mu^{2}-\omega^{2}}}}-\frac{1}{q+1}-\frac{1}{q+2j+3}\,,
\end{align}
$E_1$, $E_2$, $E_3$ and $E_4$ being four constant parameters. The quasibound states in this case are then determined by the functions $P_{+}(r)$ and $P_{-}(r)$ that fulfil the boundary conditions selecting the ingoing modes~\eqref{NHsol_1}-\eqref{NHsol_4} at the event horizon and the decaying solutions~\eqref{inf_solBound1}-\eqref{inf_solBound4} at spatial infinity. In turn, in the present case the functions $Q_{+}(r)$ and $Q_{-}(r)$ follow straightforwardly from them through Eqs.~\eqref{PQ1} and~\eqref{PQ3} evaluated in the far region:
\begin{align}
    &Q_{+}(r)=-\,\frac{i}{\left(\omega+\mu\right)}\left[\partial_{r}P_{+}(r)-\left(j+\frac{1}{2}\right)\frac{P_{+}(r)}{r}\right],\\
    &Q_{-}(r)=-\,\frac{i}{\left(\omega+\mu\right)}\left[\partial_{r}P_{-}(r)+\left(j+\frac{1}{2}\right)\frac{P_{-}(r)}{r}\right].
\end{align}
Then, the boundary condition at the event horizon is first imposed at the distances of the far region that are much smaller than the inverse of the mass of the Dirac fermion
\begin{equation}
    r_{h} \ll r \ll \frac{1}{\mu}\,,\label{dist3}
\end{equation}
which lie between the distances~\eqref{dist1} and~\eqref{dist2}, while the boundary condition in the asymptotic region is imposed in the limit of spatial infinity. For the former, taking into account that Eqs.~\eqref{PQ1}-\eqref{PQ4} do not couple the functions $P_{+}(r)$ and $Q_{+}(r)$ with the functions $P_{-}(r)$ and $Q_{-}(r)$, the solutions describing the ingoing modes alone at the event horizon include those in which one of the two pairs vanishes, for which the positivity of the combination $R_{1}(t,r)\bar{R}_{2}(t,r)+\bar{R}_{1}(t,r)R_{2}(t,r)+R_{4}(t,r)\bar{R}_{3}(t,r)+\bar{R}_{4}(t,r)R_{3}(t,r)$ between the distances~\eqref{dist1} and~\eqref{dist2} gives rise to two separate inequalities
\begin{align}
    |P_{+}(r)|^{2}-|Q_{+}(r)|^{2} &> 0\,,\label{ineq3}\\
    |Q_{-}(r)|^{2}-|P_{-}(r)|^{2} &> 0\,.\label{ineq4}
\end{align}
Furthermore, the Whittaker functions reduce at the distances~\eqref{dist3} to their lowest powers, yielding
\begin{align}
    P_{+}(r)&=E_{1}\bigl(2r\sqrt{\mu^{2}-\omega^{2}}\bigr)^{j+\frac{1}{2}}\left[1-\frac{2m\mu^{2}r}{2j+1}+\frac{\left(\mu^{2}-\omega^{2}\right)r^{2}}{4\left(j+1\right)}\right]+\frac{\left(2j-1\right)!\,E_{2}\bigl(2r\sqrt{\mu^{2}-\omega^{2}}\bigr)^{-j+\frac{1}{2}}}{\Gamma\bigl(j+\frac{1}{2}-\frac{m\mu^{2}}{\sqrt{\mu^{2}-\omega^{2}}}\bigr)}\,,\\
    P_{-}(r)&=E_{3}\bigl(2r\sqrt{\mu^{2}-\omega^{2}}\bigr)^{j+\frac{3}{2}}+\frac{\left(2j+1\right)!\,E_{4}\bigl(2r\sqrt{\mu^{2}-\omega^{2}}\bigr)^{-j-\frac{1}{2}}}{\Gamma\bigl(j+\frac{3}{2}-\frac{m\mu^{2}}{\sqrt{\mu^{2}-\omega^{2}}}\bigr)}\left[1+\frac{2m\mu^{2}r}{2j+1}-\frac{\left(\mu^{2}-\omega^{2}\right)r^{2}}{4j}\right],\\
    Q_{+}(r)&=\frac{iE_{1}\bigl(2r\sqrt{\mu^{2}-\omega^{2}}\bigr)^{j+\frac{1}{2}}}{\left(\omega+\mu\right)}\left[\frac{2m\mu^{2}}{2j+1}-\frac{\left(\mu^{2}-\omega^{2}\right)r}{2\left(j+1\right)}\right]+\frac{2ij\left(2j-1\right)!\,E_{2}\bigl(2r\sqrt{\mu^{2}-\omega^{2}}\bigr)^{-j+\frac{1}{2}}}{\left(\omega+\mu\right)\Gamma\bigl(j+\frac{1}{2}-\frac{m\mu^{2}}{\sqrt{\mu^{2}-\omega^{2}}}\bigr)r}\,,\\
    Q_{-}(r)&=-\,\frac{2i\left(j+1\right)E_{3}\bigl(2r\sqrt{\mu^{2}-\omega^{2}}\bigr)^{j+\frac{3}{2}}}{\left(\omega+\mu\right)r}-\frac{i\left(2j+1\right)!\,E_{4}\bigl(2r\sqrt{\mu^{2}-\omega^{2}}\bigr)^{-j-\frac{1}{2}}}{\left(\omega+\mu\right)\Gamma\bigl(j+\frac{3}{2}-\frac{m\mu^{2}}{\sqrt{\mu^{2}-\omega^{2}}}\bigr)}\left[\frac{2m\mu^{2}}{2j+1}-\frac{\left(\mu^{2}-\omega^{2}\right)r}{2j}\right],
\end{align}
which means that at leading order in $\mu r$ the inequalities~\eqref{ineq3} and~\eqref{ineq4} are expressed as
\begin{align}
    \frac{\left(2j-1\right)!\,|E_{2}|}{\bigl|\Gamma\bigl(j+\frac{1}{2}-\frac{m\mu^{2}}{\sqrt{\mu^{2}-\omega^{2}}}\bigr)\bigr|} &< \frac{|E_{1}|\left(\omega+\mu\right)r\bigl(2r\sqrt{\mu^{2}-\omega^{2}}\bigr)^{2j}}{2j}\,,\\
    \frac{\left(2j+1\right)!\,|E_{4}|}{\bigl|\Gamma\bigl(j+\frac{3}{2}-\frac{m\mu^{2}}{\sqrt{\mu^{2}-\omega^{2}}}\bigr)\bigr|} &< \frac{2\left(j+1\right)|E_{3}|\bigl(2r\sqrt{\mu^{2}-\omega^{2}}\bigr)^{2j+2}}{\left(\omega+\mu\right)r}\,.
\end{align}
On the other hand, considering the limiting forms of the Whittaker functions at spatial infinity~\cite{NIST}, the solutions~\eqref{solPplus}-\eqref{solPminus} in the asymptotic region read 
\begin{align}
    P_{+}(r)&=\frac{\left(2j\right)!\,E_{1}e^{r\sqrt{\mu^{2}-\omega^{2}}}\bigl(2r\sqrt{\mu^{2}-\omega^{2}}\bigr)^{-\,m\mu^{2}\big/\sqrt{\mu^{2}-\omega^{2}}}}{\Gamma\bigl(j+\frac{1}{2}-\frac{m\mu^{2}}{\sqrt{\mu^{2}-\omega^{2}}}\bigr)}+E_{2}e^{-\,r\sqrt{\mu^{2}-\omega^{2}}}\bigl(2r\sqrt{\mu^{2}-\omega^{2}}\bigr)^{m\mu^{2}\big/\sqrt{\mu^{2}-\omega^{2}}}\,,\\
    P_{-}(r)&=\frac{\left(2j+2\right)!\,E_{3}e^{r\sqrt{\mu^{2}-\omega^{2}}}\bigl(2r\sqrt{\mu^{2}-\omega^{2}}\bigr)^{-\,m\mu^{2}\big/\sqrt{\mu^{2}-\omega^{2}}}}{\Gamma\bigl(j+\frac{3}{2}-\frac{m\mu^{2}}{\sqrt{\mu^{2}-\omega^{2}}}\bigr)}+E_{4}e^{-\,r\sqrt{\mu^{2}-\omega^{2}}}\bigl(2r\sqrt{\mu^{2}-\omega^{2}}\bigr)^{m\mu^{2}\big/\sqrt{\mu^{2}-\omega^{2}}}\,.
\end{align}
Thereby, the boundary condition at spatial infinity demands
\begin{equation}
    \frac{E_{1}}{\Gamma\bigl(j+\frac{1}{2}-\frac{m\mu^{2}}{\sqrt{\mu^{2}-\omega^{2}}}\bigr)}=\frac{E_{3}}{\Gamma\bigl(j+\frac{3}{2}-\frac{m\mu^{2}}{\sqrt{\mu^{2}-\omega^{2}}}\bigr)}=0\,.\label{equality}
\end{equation}
Accordingly, taking into account that the inequalities~\eqref{ineq3} and~\eqref{ineq4} hold separately, the former inequality and Eq.~\eqref{equality} are satisfied if
\begin{equation}
    \frac{1}{\Gamma\bigl(j+\frac{1}{2}-\frac{m\mu^{2}}{\sqrt{\mu^{2}-\omega^{2}}}\bigr)}=0\,,
\end{equation}
whereas the latter and Eq.~\eqref{equality} are fulfilled if
\begin{equation}
    \frac{1}{\Gamma\bigl(j+\frac{3}{2}-\frac{m\mu^{2}}{\sqrt{\mu^{2}-\omega^{2}}}\bigr)}=0\,.
\end{equation}
Each condition is thus satisfied if the corresponding argument of the $\Gamma$ function is zero or a negative integer. Therefore, nonvanishing functions $P_{+}(r)$ satisfying the two boundary conditions only exist for the frequencies:
\begin{equation}
    \omega_{n} = \mu\,\sqrt{1-\frac{m^2\mu^2}{n^2}}\,, \quad n = j+\frac{1}{2},\,j+\frac{3}{2},\, \dots\,,\label{QBSchfreq1}
\end{equation}
whereas nonvanishing functions $P_{-}(r)$ fulfilling them only exist for the frequencies:
\begin{equation}
    \omega_{n} = \mu\,\sqrt{1-\frac{m^2\mu^2}{n^2}}\,, \quad n = j+\frac{3}{2},\,j+\frac{5}{2},\, \dots\,.\label{QBSchfreq2}
\end{equation}
At second order in $m\mu$, these frequencies read
\begin{equation}
    \omega_{n}=\mu\left(1-\frac{m^2\mu^2}{2n^2}\right)\,,
\end{equation}
in agreement with the hydrogen-like spectrum of the massive Dirac field in the Schwarzschild black hole of GR~\cite{Dolan:2015eua}. For the discrete frequencies allowed in each case, the recurrences of the coefficients $w^{+}_{q}$ and $w^{-}_{q}$ shown in Expression~\eqref{recurrence1} become
\begin{equation}
    w^{+}_{q+1}=\frac{2m\mu^{2}\bigl(q+j+\frac{1}{2}-n\bigr)}{n\left(q+1\right)\left(q+2j+1\right)}\,w^{+}_{q}\,, \quad w^{-}_{q+1}=\frac{2m\mu^{2}\bigl(q+j+\frac{3}{2}-n\bigr)}{n\left(q+1\right)\left(q+2j+3\right)}\,w^{-}_{q}\,,
\end{equation}
so that all coefficients beyond a finite value of the index $q$ vanish:
\begin{equation}
    w^{\pm}_{q}=0\,, \quad q \geq n-j \pm \frac{1}{2}\,.
\end{equation}
Hence, for these discrete frequencies the Whittaker functions~\eqref{WhittakerM1}-\eqref{WhittakerW2} take the form~\cite{NIST}:
\begin{align}
    M_{n,\,j}\biggl(\frac{2m\mu^{2}r}{n}\biggr)&=\biggl(\frac{2m\mu^{2}r}{n}\biggr)^{j+\frac{1}{2}}e^{-\,m\mu^{2}r/n}\sum_{q=0}^{n-j-\frac{1}{2}}w^{+}_{q}r^{q}\,,\\
    M_{n,\,j+1}\biggl(\frac{2m\mu^{2}r}{n}\biggr)&=\biggl(\frac{2m\mu^{2}r}{n}\biggr)^{j+\frac{3}{2}}e^{-\,m\mu^{2}r/n}\sum_{q=0}^{n-j-\frac{3}{2}}w^{-}_{q}r^{q}\,,\\
    W_{n,\,j}\biggl(\frac{2m\mu^{2}r}{n}\biggr)&=\frac{(-1)^{n-j-\frac{1}{2}}\left(n+j-\frac{1}{2}\right)!}{\left(2j\right)!}\,M_{n,\,j}\biggl(\frac{2m\mu^{2}r}{n}\biggr)\,,\\
    W_{n,\,j+1}\biggl(\frac{2m\mu^{2}r}{n}\biggr)&=\frac{(-1)^{n-j-\frac{3}{2}}\left(n+j+\frac{1}{2}\right)!}{\left(2j+2\right)!}\,M_{n,\,j+1}\biggl(\frac{2m\mu^{2}r}{n}\biggr)\,,
\end{align}
in such a way that the constants $E_2$ and $E_4$ in the solutions~\eqref{solPplus}-\eqref{solPminus} can be set to zero without any loss of generality, which determines the functions describing the quasibound states with frequencies~\eqref{QBSchfreq1} as
\begin{align}
    P_{+}(r)&=E_{1}M_{n,\,j}\biggl(\frac{2m\mu^{2}r}{n}\biggr)\,,\label{simplestsol1}\\
    Q_{+}(r)&=-\,\frac{iE_{1}}{\left(\omega_{n}+\mu\right)}\left[\partial_{r}M_{n,\,j}\biggl(\frac{2m\mu^{2}r}{n}\biggr)-\frac{\left(j+\frac{1}{2}\right)M_{n,\,j}\left(\frac{2m\mu^{2}r}{n}\right)}{r}\right],\label{simplestsol2}
\end{align}
and those with frequencies~\eqref{QBSchfreq2} as
\begin{align}
    P_{-}(r)&=E_{3}M_{n,\,j+1}\biggl(\frac{2m\mu^{2}r}{n}\biggr)\,,\\
    Q_{-}(r)&=-\,\frac{iE_{3}}{\left(\omega_{n}+\mu\right)}\left[\partial_{r}M_{n,\,j+1}\biggl(\frac{2m\mu^{2}r}{n}\biggr)+\frac{\left(j+\frac{1}{2}\right)M_{n,\,j+1}\left(\frac{2m\mu^{2}r}{n}\right)}{r}\right].
\end{align}
According to the radial equations~\eqref{finaleq1}-\eqref{finaleq2} satisfied by the functions $P_{+}(r)$ and $P_{-}(r)$ in the absence of Kerr angular momentum and torsion, these two types of quasibound states differ in the orbital angular momentum, which under the hydrogen-like approximation takes the values $j-\frac{1}{2}$ and $j+\frac{1}{2}$, respectively.

The extension to the present slowly rotating Kerr black hole with torsion can be addressed from Eqs.~\eqref{PQ1}-\eqref{PQ4} evaluated in the far region, where the terms of order $m/r$ are neglected except in the combination $\omega^{2}-\mu^{2}\Psi(r)$:
\begin{align}
    &\partial_{r}P_{+}(t,r)-\biggl(j+\frac{1}{2}\biggr)\frac{P_{+}(t,r)}{r}-i\left(\omega+\mu\right)Q_{+}(t,r)=-\,\frac{ak\bigl[\left(2j+1\right)\omega+\mu\bigr]P_{+}(t,r)}{2j\left(j+1\right)r}-\frac{iakQ_{+}(t,r)}{r^{2}}\nonumber\\
    &-\partial_{t}Q_{+}(t,r)+\frac{i}{2}\biggl(\frac{3N_{1}\kappa_{\rm s}}{2r}-\frac{3af(t,r)}{r^{2}}\biggr)\bigl(P_{-}(t,r)-Q_{-}(t,r)\bigr)\,,\label{farPQ1}\\
    &\partial_{r}Q_{+}(t,r)+\biggl(j+\frac{1}{2}\biggr)\frac{Q_{+}(t,r)}{r}-i\biggl(\omega-\mu+\frac{2m\mu^{2}}{\left(\omega+\mu\right)r}\biggr)P_{+}(t,r)=\frac{ak\bigl[\left(2j+1\right)\omega+\mu\bigr]Q_{+}(t,r)}{2j\left(j+1\right)r}\nonumber\\
    &-\frac{iakP_{+}(t,r)}{r^{2}}-\partial_{t}P_{+}(t,r)-\frac{i}{2}\biggl(\frac{3N_{1}\kappa_{\rm s}}{2r}-\frac{3af(t,r)}{r^{2}}\biggr)\bigl(P_{-}(t,r)-Q_{-}(t,r)\bigr)\,,\label{farPQ2}\\
    &\partial_{r}P_{-}(t,r)+\biggl(j+\frac{1}{2}\biggr)\frac{P_{-}(t,r)}{r}-i\left(\omega+\mu\right)Q_{-}(t,r)=\frac{ak\bigl[\left(2j+1\right)\omega-\mu\bigr]P_{-}(t,r)}{2j\left(j+1\right)r}-\frac{iakQ_{-}(t,r)}{r^{2}}\nonumber\\
    &-\partial_{t}Q_{-}(t,r)+\frac{i}{2}\biggl(\frac{3N_{1}\kappa_{\rm s}}{2r}-\frac{3af(t,r)}{r^{2}}\biggr)\bigl(P_{+}(t,r)-Q_{+}(t,r)\bigr)\,,\label{farPQ3}\\
    &\partial_{r}Q_{-}(t,r)-\biggl(j+\frac{1}{2}\biggr)\frac{Q_{-}(t,r)}{r}-i\biggl(\omega-\mu+\frac{2m\mu^{2}}{\left(\omega+\mu\right)r}\biggr)P_{-}(t,r)=-\,\frac{ak\bigl[\left(2j+1\right)\omega-\mu\bigr]Q_{-}(t,r)}{2j\left(j+1\right)r}\nonumber\\
    &-\frac{iakP_{-}(t,r)}{r^{2}}-\partial_{t}P_{-}(t,r)-\frac{i}{2}\biggl(\frac{3N_{1}\kappa_{\rm s}}{2r}-\frac{3af(t,r)}{r^{2}}\biggr)\bigl(P_{+}(t,r)-Q_{+}(t,r)\bigr)\,,\label{farPQ4}
\end{align}
with the time-radial functions $P_{\pm}(t,r)$ and $Q_{\pm}(t,r)$ expressed as the solutions of the simplest case with nonstationary amplitudes and first-order perturbations
\begin{align}
    P_{+}(t,r)&=E_{1}(t)M_{n,\,j}\biggl(\frac{2m\mu^{2}r}{n}\biggr)+\delta P_{+}(t,r)\,,\label{extAns1}\\
    Q_{+}(t,r)&=-\,\frac{iE_{1}(t)}{\left(\omega_{n}+\mu\right)}\left[\partial_{r}M_{n,\,j}\biggl(\frac{2m\mu^{2}r}{n}\biggr)-\frac{\left(j+\frac{1}{2}\right)M_{n,\,j}\left(\frac{2m\mu^{2}r}{n}\right)}{r}\right]+\delta Q_{+}(t,r)\,,\label{extAns2}\\
    P_{-}(t,r)&=E_{3}(t)M_{n,\,j+1}\biggl(\frac{2m\mu^{2}r}{n}\biggr)+\delta P_{-}(t,r)\,,\label{extAns3}\\
    Q_{-}(t,r)&=-\,\frac{iE_{3}(t)}{\left(\omega_{n}+\mu\right)}\left[\partial_{r}M_{n,\,j+1}\biggl(\frac{2m\mu^{2}r}{n}\biggr)+\frac{\left(j+\frac{1}{2}\right)M_{n,\,j+1}\left(\frac{2m\mu^{2}r}{n}\right)}{r}\right]+\delta Q_{-}(t,r)\,.\label{extAns4}
\end{align}
Thus, substituting Expressions~\eqref{extAns1}-\eqref{extAns4} into Eqs.~\eqref{farPQ1}-\eqref{farPQ4} for the frequency $\omega_{n}$, with any difference between the frequency of the mode and the latter carried by the time dependence of $P_{\pm}(t,r)$ and $Q_{\pm}(t,r)$, we obtain the first-order differential equations
\begin{align}
    &\partial_{r}\delta P_{+}(t,r)-\left(j+\frac{1}{2}\right)\frac{\delta P_{+}(t,r)}{r}-i\left(\omega_{n}+\mu\right)\delta Q_{+}(t,r)=-\,\frac{ak\bigl[\left(2j+1\right)\omega_{n}+\mu\bigr]P_{+}(t,r)}{2j\left(j+1\right)r}\nonumber\\
    &-\frac{iak}{r^{2}}Q_{+}(t,r)-\partial_{t}Q_{+}(t,r)+\frac{i}{2}\biggl(\frac{3N_{1}\kappa_{\rm s}}{2r}-\frac{3af(t,r)}{r^{2}}\biggr)\bigl(P_{-}(t,r)-Q_{-}(t,r)\bigr)\,,\label{extEq1}\\
    &\partial_{r}\delta Q_{+}(t,r)+\left(j+\frac{1}{2}\right)\frac{\delta Q_{+}(t,r)}{r}-i\left(\omega_{n}-\mu+\frac{2m\mu^{2}}{\left(\omega_{n}+\mu\right)r}\right)\delta P_{+}(t,r)=\frac{ak\bigl[\left(2j+1\right)\omega_{n}+\mu\bigr]Q_{+}(t,r)}{2j\left(j+1\right)r}\nonumber\\
    &-\frac{iak}{r^{2}}P_{+}(t,r)-\partial_{t}P_{+}(t,r)-\frac{i}{2}\biggl(\frac{3N_{1}\kappa_{\rm s}}{2r}-\frac{3af(t,r)}{r^{2}}\biggr)\bigl(P_{-}(t,r)-Q_{-}(t,r)\bigr)\,,\label{extEq2}\\
    &\partial_{r}\delta P_{-}(t,r)+\left(j+\frac{1}{2}\right)\frac{\delta P_{-}(t,r)}{r}-i\left(\omega_{n}+\mu\right)\delta Q_{-}(t,r)=\frac{ak\bigl[\left(2j+1\right)\omega_{n}-\mu\bigr]P_{-}(t,r)}{2j\left(j+1\right)r}\nonumber\\
    &-\frac{iak}{r^{2}}Q_{-}(t,r)-\partial_{t}Q_{-}(t,r)+\frac{i}{2}\biggl(\frac{3N_{1}\kappa_{\rm s}}{2r}-\frac{3af(t,r)}{r^{2}}\biggr)\bigl(P_{+}(t,r)-Q_{+}(t,r)\bigr)\,,\label{extEq3}\\
    &\partial_{r}\delta Q_{-}(t,r)-\left(j+\frac{1}{2}\right)\frac{\delta Q_{-}(t,r)}{r}-i\left(\omega_{n}-\mu+\frac{2m\mu^{2}}{\left(\omega_{n}+\mu\right)r}\right)\delta P_{-}(t,r)=-\,\frac{ak\bigl[\left(2j+1\right)\omega_{n}-\mu\bigr]Q_{-}(t,r)}{2j\left(j+1\right)r}\nonumber\\
    &-\frac{iak}{r^{2}}P_{-}(t,r)-\partial_{t}P_{-}(t,r)-\frac{i}{2}\biggl(\frac{3N_{1}\kappa_{\rm s}}{2r}-\frac{3af(t,r)}{r^{2}}\biggr)\bigl(P_{+}(t,r)-Q_{+}(t,r)\bigr)\,,\label{extEq4}
\end{align}
which can be conveniently rewritten through the combinations
\begin{align}
    &M_{n,\,j}\biggl(\frac{2m\mu^{2}r}{n}\biggr)\eqref{extEq2}+\frac{i}{\left(\omega_{n}+\mu\right)}\left[\partial_{r}M_{n,\,j}\biggl(\frac{2m\mu^{2}r}{n}\biggr)-\frac{\left(j+\frac{1}{2}\right)M_{n,\,j}\left(\frac{2m\mu^{2}r}{n}\right)}{r}\right]\eqref{extEq1}\,,\\
    &M_{n,\,j+1}\biggl(\frac{2m\mu^{2}r}{n}\biggr)\eqref{extEq4}+\frac{i}{\left(\omega_{n}+\mu\right)}\left[\partial_{r}M_{n,\,j+1}\biggl(\frac{2m\mu^{2}r}{n}\biggr)+\frac{\left(j+\frac{1}{2}\right)M_{n,\,j+1}\left(\frac{2m\mu^{2}r}{n}\right)}{r}\right]\eqref{extEq3}\,,
\end{align}
yielding
\begin{align}
    &\partial_{r}\left\{M_{n,\,j}\biggl(\frac{2m\mu^{2}r}{n}\biggr)\delta Q_{+}(t,r)+\frac{i}{\left(\omega_{n}+\mu\right)}\left[\partial_{r}M_{n,\,j}\biggl(\frac{2m\mu^{2}r}{n}\biggr)-\frac{\left(j+\frac{1}{2}\right)M_{n,\,j}\left(\frac{2m\mu^{2}r}{n}\right)}{r}\right]\delta P_{+}(t,r)\right\}\nonumber\\
    &=M_{n,\,j}\biggl(\frac{2m\mu^{2}r}{n}\biggr)\biggl\{\frac{ak\bigl[\left(2j+1\right)\omega_{n}+\mu\bigr]Q_{+}(t,r)}{2j\left(j+1\right)r}-\frac{iak P_{+}(t,r)}{r^{2}}-\partial_{t}P_{+}(t,r)\nonumber\\
    &\;\;\;\;-\frac{i}{2}\biggl(\frac{3N_{1}\kappa_{\rm s}}{2r}-\frac{3af(t,r)}{r^{2}}\biggr)\bigl(P_{-}(t,r)-Q_{-}(t,r)\bigr)\biggr\}+\frac{i}{\left(\omega_{n}+\mu\right)}\left[\partial_{r}M_{n,\,j}\biggl(\frac{2m\mu^{2}r}{n}\biggr)-\frac{\left(j+\frac{1}{2}\right)M_{n,\,j}\left(\frac{2m\mu^{2}r}{n}\right)}{r}\right]\nonumber\\
    &\;\;\;\;\biggl\{\frac{i}{2}\biggl(\frac{3N_{1}\kappa_{\rm s}}{2r}-\frac{3af(t,r)}{r^{2}}\biggr)\bigl(P_{-}(t,r)-Q_{-}(t,r)\bigr)-\frac{ak\bigl[\left(2j+1\right)\omega_{n}+\mu\bigr]P_{+}(t,r)}{2j\left(j+1\right)r}-\frac{iak Q_{+}(t,r)}{r^{2}}-\partial_{t}Q_{+}(t,r)\biggr\}\,,\\
    &\partial_{r}\left\{M_{n,\,j+1}\biggl(\frac{2m\mu^{2}r}{n}\biggr)\delta Q_{-}(t,r)+\frac{i}{\left(\omega_{n}+\mu\right)}\left[\partial_{r}M_{n,\,j+1}\biggl(\frac{2m\mu^{2}r}{n}\biggr)+\frac{\left(j+\frac{1}{2}\right)M_{n,\,j+1}\left(\frac{2m\mu^{2}r}{n}\right)}{r}\right]\delta P_{-}(t,r)\right\}\nonumber\\
    &=M_{n,\,j+1}\biggl(\frac{2m\mu^{2}r}{n}\biggr)\biggl\{-\,\frac{ak\bigl[\left(2j+1\right)\omega_{n}-\mu\bigr]Q_{-}(t,r)}{2j\left(j+1\right)r}-\frac{iak P_{-}(t,r)}{r^{2}}-\partial_{t}P_{-}(t,r)\nonumber\\
    &\;\;\;\;-\frac{i}{2}\biggl(\frac{3N_{1}\kappa_{\rm s}}{2r}-\frac{3af(t,r)}{r^{2}}\biggr)\bigl(P_{+}(t,r)-Q_{+}(t,r)\bigr)\biggr\}+\frac{i}{\left(\omega_{n}+\mu\right)}\left[\partial_{r}M_{n,\,j+1}\biggl(\frac{2m\mu^{2}r}{n}\biggr)+\frac{\left(j+\frac{1}{2}\right)M_{n,\,j+1}\left(\frac{2m\mu^{2}r}{n}\right)}{r}\right]\nonumber\\
    &\;\;\;\;\biggl\{\frac{ak\bigl[\left(2j+1\right)\omega_{n}-\mu\bigr]P_{-}(t,r)}{2j\left(j+1\right)r}-\frac{iak Q_{-}(t,r)}{r^{2}}-\partial_{t}Q_{-}(t,r)+\frac{i}{2}\biggl(\frac{3N_{1}\kappa_{\rm s}}{2r}-\frac{3af(t,r)}{r^{2}}\biggr)\bigl(P_{+}(t,r)-Q_{+}(t,r)\bigr)\biggr\}\,.
\end{align}
In the present form, the equations can be directly integrated over the radial coordinate to provide two relations for the functions $E_{1}(t)$ and $E_{3}(t)$, since the functions $\delta P_{\pm}(t,r)$ and $\delta Q_{\pm}(t,r)$ are evaluated at the two limits of integration, where they are restricted by the boundary conditions. Specifically, integrating from a radius $r_{0}$ at the distances~\eqref{dist3} to spatial infinity, the boundary condition in the asymptotic region involves the decay of $\delta P_{\pm}(t,r)$ and $\delta Q_{\pm}(t,r)$ at spatial infinity, which reduces the equations to
\begin{align}
    &-M_{n,\,j}\biggl(\frac{2m\mu^{2}r_{0}}{n}\biggr)\delta Q_{+}(t,r_{0})-\frac{i}{\left(\omega_{n}+\mu\right)}\left[\partial_{r}M_{n,\,j}\biggl(\frac{2m\mu^{2}r}{n}\biggr)-\frac{\left(j+\frac{1}{2}\right)M_{n,\,j}\left(\frac{2m\mu^{2}r}{n}\right)}{r}\right]_{r=r_{0}}\delta P_{+}(t,r_{0})\nonumber\\
    &=\int_{r_{0}}^{\infty}M_{n,\,j}\biggl(\frac{2m\mu^{2}r}{n}\biggr)\biggl\{\frac{ak\bigl[\left(2j+1\right)\omega_{n}+\mu\bigr]Q_{+}(t,r)}{2j\left(j+1\right)r}-\frac{iak P_{+}(t,r)}{r^{2}}-\partial_{t}P_{+}(t,r)\nonumber\\
    &\;\;\;\;-\frac{i}{2}\biggl(\frac{3N_{1}\kappa_{\rm s}}{2r}-\frac{3af(t,r)}{r^{2}}\biggr)\bigl(P_{-}(t,r)-Q_{-}(t,r)\bigr)\biggr\}dr+\frac{i}{\left(\omega_{n}+\mu\right)}\int_{r_{0}}^{\infty}\left[\partial_{r}M_{n,\,j}\biggl(\frac{2m\mu^{2}r}{n}\biggr)-\frac{\left(j+\frac{1}{2}\right)M_{n,\,j}\left(\frac{2m\mu^{2}r}{n}\right)}{r}\right]\nonumber\\
    &\;\;\;\;\biggl\{\frac{i}{2}\biggl(\frac{3N_{1}\kappa_{\rm s}}{2r}-\frac{3af(t,r)}{r^{2}}\biggr)\bigl(P_{-}(t,r)-Q_{-}(t,r)\bigr)-\frac{ak\bigl[\left(2j+1\right)\omega_{n}+\mu\bigr]P_{+}(t,r)}{2j\left(j+1\right)r}-\frac{iak Q_{+}(t,r)}{r^{2}}-\partial_{t}Q_{+}(t,r)\biggr\}dr\,,\\
    &-M_{n,\,j+1}\biggl(\frac{2m\mu^{2}r_{0}}{n}\biggr)\delta Q_{-}(t,r_{0})-\frac{i}{\left(\omega_{n}+\mu\right)}\left[\partial_{r}M_{n,\,j+1}\biggl(\frac{2m\mu^{2}r}{n}\biggr)+\frac{\left(j+\frac{1}{2}\right)M_{n,\,j+1}\left(\frac{2m\mu^{2}r}{n}\right)}{r}\right]_{r=r_{0}}\delta P_{-}(t,r_{0})\nonumber\\
    &=\int_{r_{0}}^{\infty}M_{n,\,j+1}\biggl(\frac{2m\mu^{2}r}{n}\biggr)\biggl\{-\,\frac{ak\bigl[\left(2j+1\right)\omega_{n}-\mu\bigr]Q_{-}(t,r)}{2j\left(j+1\right)r}-\frac{iak P_{-}(t,r)}{r^{2}}-\partial_{t}P_{-}(t,r)\nonumber\\
    &\;\;\;\;-\frac{i}{2}\biggl(\frac{3N_{1}\kappa_{\rm s}}{2r}-\frac{3af(t,r)}{r^{2}}\biggr)\bigl(P_{+}(t,r)-Q_{+}(t,r)\bigr)\biggr\}dr+\frac{i}{\left(\omega_{n}+\mu\right)}\int_{r_{0}}^{\infty}\left[\partial_{r}M_{n,\,j+1}\biggl(\frac{2m\mu^{2}r}{n}\biggr)+\frac{\left(j+\frac{1}{2}\right)M_{n,\,j+1}\left(\frac{2m\mu^{2}r}{n}\right)}{r}\right]\nonumber\\
    &\;\;\;\;\biggl\{\frac{ak\bigl[\left(2j+1\right)\omega_{n}-\mu\bigr]P_{-}(t,r)}{2j\left(j+1\right)r}-\frac{iak Q_{-}(t,r)}{r^{2}}-\partial_{t}Q_{-}(t,r)+\frac{i}{2}\biggl(\frac{3N_{1}\kappa_{\rm s}}{2r}-\frac{3af(t,r)}{r^{2}}\biggr)\bigl(P_{+}(t,r)-Q_{+}(t,r)\bigr)\biggr\}dr\,.
\end{align}
Then, substituting Expressions~\eqref{extAns1}-\eqref{extAns4} into these equations, we keep at leading order in $m\mu$ the term with the time derivative of the function $E_{1}(t)$ and the term with the function $E_{3}(t)$ in the first equation, as well as the term with the time derivative of the function $E_{3}(t)$ and the term with the function $E_{1}(t)$ in the second one. Against each contribution, we neglect the following types of terms from the equations: (i) the terms that contain the functions $\delta P_{\pm}(t,r_0)$ and $\delta Q_{\pm}(t,r_0)$; (ii) the terms of second order, in which the functions $\delta P_{\pm}(t,r)$ and $\delta Q_{\pm}(t,r)$ are differentiated with respect to time or multiplied by $ak$, $\kappa_{\rm s}$ or $af(t,r)$; (iii) the terms proportional to $akE_{1}(t)$ and $akE_{3}(t)$, which reduce at leading order in $m\mu$ to values at the radius $r_{0}$; (iv) the remaining terms that contain the square brackets of Expressions~\eqref{extAns2} and~\eqref{extAns4}, each of these square brackets providing an additional factor $m\mu/n$ at leading order in $m\mu$. These approximations constitute conditions on the solutions and thereby on the spin charge $\kappa_{\rm s}$, the spin-orbit interaction $f(t,r)$ and the radius $r_{0}$, under which the equations reduce to
\begin{align}
    i\partial_{t}E_{1}(t)&=\zeta_{n,\,j}\mathcal{V}_{n,\,j}(t)E_{3}(t)\,,\label{finaleq1tors}\\
    i\partial_{t}E_{3}(t)&=\frac{\mathcal{V}_{n,\,j}(t)E_{1}(t)}{\zeta_{n,\,j}}\,,\label{finaleq2tors}
\end{align}
where
\begin{equation}
    \mathcal{V}_{n,\,j}(t)=\frac{\int_{r_{0}}^{\infty}\left(\frac{3N_{1}\kappa_{\rm s}}{2r}-\frac{3af(t,r)}{r^{2}}\right)M_{n,\,j}\left(\frac{2m\mu^{2}r}{n}\right)M_{n,\,j+1}\left(\frac{2m\mu^{2}r}{n}\right)dr}{2\sqrt{\int_{r_{0}}^{\infty}M^{2}_{n,\,j}\left(\frac{2m\mu^{2}r}{n}\right)dr\int_{r_{0}}^{\infty}M^{2}_{n,\,j+1}\left(\frac{2m\mu^{2}r}{n}\right)dr}}\,,\quad \zeta_{n,\,j}=\sqrt{\frac{\int_{r_{0}}^{\infty}M^{2}_{n,\,j+1}\left(\frac{2m\mu^{2}r}{n}\right)dr}{\int_{r_{0}}^{\infty}M^{2}_{n,\,j}\left(\frac{2m\mu^{2}r}{n}\right)dr}}\,.
\end{equation}
Thereby, Eqs.~\eqref{finaleq1tors}-\eqref{finaleq2tors} constitute a linear system of two first-order differential equations for the functions $E_{1}(t)$ and $E_{3}(t)$, which admits the two independent solutions
\begin{equation}
    E_{1}(t)=E_{1}(0)e^{\mp\, i\int_{0}^{t}\mathcal{V}_{n,\,j}(s)\,ds}\,, \quad E_{3}(t)=\pm\,\frac{E_{1}(t)}{\zeta_{n,\,j}}\,.
\end{equation}
By construction, the validity of these solutions relies on the neglect of the terms of the types (i)-(iv) and of the terms of order $m/r$ in the evaluation of Eqs.~\eqref{PQ1}-\eqref{PQ4} in the far region, which holds if the spin charge $\kappa_{\rm s}$, the spin-orbit interaction $f(t,r)$ and the radius $r_0$ fulfil the conditions
\begin{align}
    &r_{h} \ll r_{0} \leq \frac{1}{2}\sqrt{\frac{m}{\mu}}\,, \quad \frac{3m^{4}\mu^{5}}{4n^{3}j\left(j+1\right)} \ll |\mathcal{V}_{n,\,j}(t)| \ll \frac{3m^{2}\mu^{3}}{4n^{3}}\sqrt{\frac{2n-2j-1}{2n+2j+1}}\,,\label{cond1}\\
    &|af(t,r)| \ll \frac{\left(2j+1\right)m}{6n}\sqrt{\frac{2n-2j-1}{2n+2j+1}}\,, \quad |\partial_{t}f(t,r)| \ll \frac{m^{2}\mu^{3}}{n^{3}}\,|f(t,r)|\,.\label{cond2}
\end{align}
Under these conditions, the functions $\delta P_{\pm}(t,r)$ and $\delta Q_{\pm}(t,r)$, which Eqs.~\eqref{extEq1}-\eqref{extEq4} determine for these two solutions, are of first order in the quantities $n^{3}\mathcal{V}_{n,\,j}(t)/(m^{2}\mu^{3})$, $3\mu af(t,r)/(2j+1)$ and $ak\mu/j$, which are negligible within the slow rotation and hydrogen-like approximations. Accordingly, the main multipoles of the quasibound states are described at leading order by the functions
\begin{align}
    P_{+}(t,r)&=E_{1}(0)e^{\mp\, i\int_{0}^{t}\mathcal{V}_{n,\,j}(s)\,ds}M_{n,\,j}\biggl(\frac{2m\mu^{2}r}{n}\biggr)\,,\label{QBfinalsol1}\\
    Q_{+}(t,r)&=-\,\frac{iE_{1}(0)}{\left(\omega_{n}+\mu\right)}\,e^{\mp\, i\int_{0}^{t}\mathcal{V}_{n,\,j}(s)\,ds}\left[\partial_{r}M_{n,\,j}\biggl(\frac{2m\mu^{2}r}{n}\biggr)-\frac{\left(j+\frac{1}{2}\right)M_{n,\,j}\left(\frac{2m\mu^{2}r}{n}\right)}{r}\right],\\
    P_{-}(t,r)&=\pm\,\frac{E_{1}(0)}{\zeta_{n,\,j}}\,e^{\mp\, i\int_{0}^{t}\mathcal{V}_{n,\,j}(s)\,ds}M_{n,\,j+1}\biggl(\frac{2m\mu^{2}r}{n}\biggr)\,,\\
    Q_{-}(t,r)&=\mp\,\frac{iE_{1}(0)}{\zeta_{n,\,j}\left(\omega_{n}+\mu\right)}\,e^{\mp\,i\int_{0}^{t}\mathcal{V}_{n,\,j}(s)\,ds}\left[\partial_{r}M_{n,\,j+1}\biggl(\frac{2m\mu^{2}r}{n}\biggr)+\frac{\left(j+\frac{1}{2}\right)M_{n,\,j+1}\left(\frac{2m\mu^{2}r}{n}\right)}{r}\right].\label{QBfinalsol4}
\end{align}
It is important to note that these solutions hold for each frequency in Expression~\eqref{QBSchfreq2}, namely for the excited quasibound states, in which the Whittaker functions $M_{n,\,j}(2m\mu^{2}r/n)$ and $M_{n,\,j+1}(2m\mu^{2}r/n)$ decay at spatial infinity. For the lowest frequency given by Expression~\eqref{QBSchfreq1}, the function $M_{n,\,j+1}(2m\mu^{2}r/n)$ grows at spatial infinity and the boundary condition in the asymptotic region requires a vanishing function $E_{3}(t)$. In this case, the spin charge and the spin-orbit interaction contribute at second order, which provides a constant function $E_{1}(t)$, in such a way that the associated fundamental quasibound state is described at leading order by the functions~\eqref{simplestsol1} and~\eqref{simplestsol2}.

As for the neighbouring multipoles, the combinations of the functions $R^{(\pm)}_{i}(t,r)$ analogous to Expressions~\eqref{Pdef}-\eqref{Qdef}
\begin{align}
    P^{(\pm)}_{+}(t,r)&=R^{(\pm)}_{1}(t,r)+R^{(\pm)}_{3}(t,r)+R^{(\pm)}_{2}(t,r)+R^{(\pm)}_{4}(t,r)\,,\\
    P^{(\pm)}_{-}(t,r)&=R^{(\pm)}_{1}(t,r)+R^{(\pm)}_{3}(t,r)-R^{(\pm)}_{2}(t,r)-R^{(\pm)}_{4}(t,r)\,,\\
    Q^{(\pm)}_{+}(t,r)&=R^{(\pm)}_{1}(t,r)-R^{(\pm)}_{3}(t,r)-R^{(\pm)}_{2}(t,r)+R^{(\pm)}_{4}(t,r)\,,\\
    Q^{(\pm)}_{-}(t,r)&=R^{(\pm)}_{1}(t,r)-R^{(\pm)}_{3}(t,r)+R^{(\pm)}_{2}(t,r)-R^{(\pm)}_{4}(t,r)\,,
\end{align}
turn Eqs.~\eqref{RadPlus1}-\eqref{RadMinus4} in the far region, for the frequency $\omega_{n}$ and with the terms of order $m/r$ treated as in Eqs.~\eqref{farPQ1}-\eqref{farPQ4}, into
\begin{align}
    &\partial_{r}P^{(\pm)}_{+}(t,r)-\frac{1}{2}\left(2j+1\mp2\right)\frac{P^{(\pm)}_{+}(t,r)}{r}-i\left(\omega_{n}+\mu\right)Q^{(\pm)}_{+}(t,r)\nonumber\\
    &+\partial_{t}Q^{(\pm)}_{+}(t,r)-\frac{3iN_{1}\kappa_{\rm s}}{4r}\bigl(P^{(\pm)}_{-}(t,r)-Q^{(\pm)}_{-}(t,r)\bigr)+\frac{\mu}{2r}P_{-}(t,r)=0\,,\label{extneigh1}\\
    &\partial_{r}Q^{(\pm)}_{+}(t,r)+\frac{1}{2}\left(2j+1\mp2\right)\frac{Q^{(\pm)}_{+}(t,r)}{r}-i\left(\omega_{n}-\mu+\frac{2m\mu^{2}}{\left(\omega_{n}+\mu\right)r}\right)P^{(\pm)}_{+}(t,r)\nonumber\\
    &+\partial_{t}P^{(\pm)}_{+}(t,r)+\frac{3iN_{1}\kappa_{\rm s}}{4r}\bigl(P^{(\pm)}_{-}(t,r)-Q^{(\pm)}_{-}(t,r)\bigr)-\frac{\mu}{2r}Q_{-}(t,r)=0\,,\label{extneigh2}\\
    &\partial_{r}P^{(\pm)}_{-}(t,r)+\frac{1}{2}\left(2j+1\mp2\right)\frac{P^{(\pm)}_{-}(t,r)}{r}-i\left(\omega_{n}+\mu\right)Q^{(\pm)}_{-}(t,r)\nonumber\\
    &+\partial_{t}Q^{(\pm)}_{-}(t,r)-\frac{3iN_{1}\kappa_{\rm s}}{4r}\bigl(P^{(\pm)}_{+}(t,r)-Q^{(\pm)}_{+}(t,r)\bigr)+\frac{\mu}{2r}P_{+}(t,r)=0\,,\label{extneigh3}\\
    &\partial_{r}Q^{(\pm)}_{-}(t,r)-\frac{1}{2}\left(2j+1\mp2\right)\frac{Q^{(\pm)}_{-}(t,r)}{r}-i\left(\omega_{n}-\mu+\frac{2m\mu^{2}}{\left(\omega_{n}+\mu\right)r}\right)P^{(\pm)}_{-}(t,r)\nonumber\\
    &+\partial_{t}P^{(\pm)}_{-}(t,r)+\frac{3iN_{1}\kappa_{\rm s}}{4r}\bigl(P^{(\pm)}_{+}(t,r)-Q^{(\pm)}_{+}(t,r)\bigr)-\frac{\mu}{2r}Q_{+}(t,r)=0\,,\label{extneigh4}
\end{align}
where the upper and lower signs correspond to the neighbouring multipoles of angular eigenvalues $\lambda-1$ and $\lambda+1$, respectively. By virtue of Eqs.~\eqref{farPQ1}-\eqref{farPQ4} with vanishing Kerr angular momentum, Eqs.~\eqref{extneigh1}-\eqref{extneigh4} are fulfilled at leading order by the following functions in terms of those of the main multipoles:
\begin{align}
    P^{(+)}_{+}(t,r)&=\frac{\mu}{4j}P_{-}(t,r)\,, \quad Q^{(+)}_{+}(t,r)=\frac{\mu}{4j}Q_{-}(t,r)\,,\label{QBfinalsol5}\\
    P^{(+)}_{-}(t,r)&=\frac{\mu}{4j}P_{+}(t,r)\,, \quad Q^{(+)}_{-}(t,r)=\frac{\mu}{4j}Q_{+}(t,r)-\frac{i\mu P_{+}(t,r)}{\left(\omega_{n}+\mu\right)r}\,,\\
    P^{(-)}_{-}(t,r)&=-\,\frac{\mu}{4\left(j+1\right)}P_{+}(t,r)\,, \quad Q^{(-)}_{-}(t,r)=-\,\frac{\mu}{4\left(j+1\right)}Q_{+}(t,r)\,,\\
    P^{(-)}_{+}(t,r)&=-\,\frac{\mu}{4\left(j+1\right)}P_{-}(t,r)\,, \quad Q^{(-)}_{+}(t,r)=-\,\frac{\mu}{4\left(j+1\right)}Q_{-}(t,r)-\frac{i\mu P_{-}(t,r)}{\left(\omega_{n}+\mu\right)r}\,.\label{QBfinalsol8}
\end{align}

Therefore, at leading order, Expressions~\eqref{QBfinalsol1}-\eqref{QBfinalsol4} and~\eqref{QBfinalsol5}-\eqref{QBfinalsol8} describe the excited quasibound states for the complete multipolar expansion of the Dirac field in the present slowly rotating Kerr black hole with torsion, which are characterised by the frequencies
\begin{equation}
    \omega=\mu\,\sqrt{1-\frac{m^{2}\mu^{2}}{n^{2}}}\pm\mathcal{V}_{n,\,j}(t)\,, \quad n=j+\frac{3}{2},\,j+\frac{5}{2},\,\dots\,,
\end{equation}
whereas the fundamental quasibound states are given by Expressions~\eqref{simplestsol1}-\eqref{simplestsol2} and~\eqref{QBfinalsol5}-\eqref{QBfinalsol8} with vanishing functions $P_{-}(t,r)$ and $Q_{-}(t,r)$, thus with the same frequencies as in the simplest case with vanishing Kerr angular momentum, spin charge and spin-orbit interaction
\begin{equation}
    \omega=\mu\,\sqrt{1-\frac{m^{2}\mu^{2}}{n^{2}}}\,, \quad n=j+\frac{1}{2}\,.
\end{equation}
As for the energy exchanged with the nonstationary axial mode of torsion, the balance equation~\eqref{eqbalance} does not depend on the mass of the Dirac fermion. Thus, the energy transferred until the time $t$ from this mode to the Dirac field beyond the radius $r_{0}$ reads~\cite{Bahamonde:2026vqm}:
\begin{equation}
    W_{D}(t)=\frac{3a}{4}\int_{0}^{t}ds\int_{r_{0}}^{\infty}dr\,\frac{\partial_{s}f(s,r)}{r^{2}\Psi(r)}\left(|R_{2}(s,r)|^{2}-|R_{3}(s,r)|^{2}\right),
\end{equation}
which for the excited quasibound states is reduced at leading order to
\begin{equation}
    W_{D}(t)=\pm\, N(t)\bigl(\mathcal{V}_{n,\,j}(t)-\mathcal{V}_{n,\,j}(0)\bigr)\,, \quad N(t)=\frac{1}{8}\,|E_{1}(0)|^{2}\int_{r_{0}}^{\infty}M^{2}_{n,\,j}\biggl(\frac{2m\mu^{2}r}{n}\biggr)dr\,,
\end{equation}
whereas it vanishes for the fundamental quasibound states. Thereby, the frequencies of the excited quasibound states shift over time in proportion to the energy exchanged with the nonstationary axial mode of torsion, in contrast to the quasibound states of GR, whose frequencies are constant.

\subsection{Absorption through the event horizon and lifetimes}

The amplitudes $A_{2}$ and $A_{3}$ of the ingoing modes associated with the main multipoles of the quasibound states determine their absorption rates by the black hole through Eq.~\eqref{Ndecay}, their lifetimes~\eqref{lifetime} and their energy currents~\eqref{Ecurrent}, since the amplitudes $A^{(\pm)}_{2}$ and $A^{(\pm)}_{3}$ of the neighbouring multipoles do not contribute to these quantities. In order to obtain them, we consider the sum of Eqs.~\eqref{Rad1} and~\eqref{Rad2}, as well as the sum of Eqs.~\eqref{Rad3} and~\eqref{Rad4}, namely
\begin{align}
    &r\sqrt{\Psi(r)}\,\partial_{r}\bigl(R_{1}(t,r)+R_{2}(t,r)\bigr)-\lambda\bigl(R_{1}(t,r)+R_{2}(t,r)\bigr)=-\,\frac{r}{\sqrt{\Psi(r)}}\,\partial_{t}\bigl(R_{1}(t,r)-R_{2}(t,r)\bigr)\nonumber\\
    &+\frac{i\left(\omega r^{2}-ak\right)}{r\sqrt{\Psi(r)}}\bigl(R_{1}(t,r)-R_{2}(t,r)\bigr)-\frac{3i\bigl(N_{1}\kappa_{\rm s}r-2af(t,r)\bigr)}{2r\sqrt{\Psi(r)}}R_{2}(t,r)-i\mu r\bigl(R_{3}(t,r)-R_{4}(t,r)\bigr)\nonumber\\
    &-\frac{2ak\mu}{4\lambda^{2}-1}\bigl(R_{3}(t,r)+R_{4}(t,r)\bigr)\,,\label{extsum1}\\
    &r\sqrt{\Psi(r)}\,\partial_{r}\bigl(R_{3}(t,r)+R_{4}(t,r)\bigr)-\lambda\bigl(R_{3}(t,r)+R_{4}(t,r)\bigr)=\frac{r}{\sqrt{\Psi(r)}}\,\partial_{t}\bigl(R_{3}(t,r)-R_{4}(t,r)\bigr)\nonumber\\
    &-\frac{i\left(\omega r^{2}-ak\right)}{r\sqrt{\Psi(r)}}\bigl(R_{3}(t,r)-R_{4}(t,r)\bigr)+\frac{3i\bigl(N_{1}\kappa_{\rm s}r-2af(t,r)\bigr)}{2r\sqrt{\Psi(r)}}R_{3}(t,r)+i\mu r\bigl(R_{1}(t,r)-R_{2}(t,r)\bigr)\nonumber\\
    &-\frac{2ak\mu}{4\lambda^{2}-1}\bigl(R_{1}(t,r)+R_{2}(t,r)\bigr)\,.\label{extsum2}
\end{align}
In particular, for the time-radial solutions of Eqs.~\eqref{Rad1}-\eqref{Rad4} that reduce to the ingoing modes~\eqref{NHsol_1}-\eqref{NHsol_4} in the near-horizon region with amplitudes $A_{2}$ and $A_{3}$ of the same order of magnitude, each term of the left-hand sides of Eqs.~\eqref{extsum1}-\eqref{extsum2} dominates over the right-hand sides between the near-horizon region and the distances~\eqref{dist3}. Specifically, under the adiabatic approximation the right-hand sides are negligible against the terms $\lambda\bigl(R_{1}(t,r)+R_{2}(t,r)\bigr)$ and $\lambda\bigl(R_{3}(t,r)+R_{4}(t,r)\bigr)$ at the distances that fulfil
\begin{equation}
    \frac{r\sqrt{\mu^{2}-\omega^{2}}}{\lambda\sqrt{\Psi(r)}}+\frac{|\omega r^{2}-ak|}{\lambda r\sqrt{\Psi(r)}}+\frac{3|N_{1}\kappa_{\rm s}|}{2\lambda\sqrt{\Psi(r)}}+\frac{3|af(t,r)|}{\lambda r\sqrt{\Psi(r)}}+\frac{\mu r}{\lambda}+\frac{2|ak|\mu}{\lambda|4\lambda^{2}-1|} \ll 1\,,\label{distconstraint}
\end{equation}
which, for a spin charge and a spin-orbit interaction satisfying the constraints $3|N_{1}\kappa_{\rm s}/(4\lambda)| \ll 1$ and $3|af(t,r)|/(2\lambda r) \ll 1$ required by the positivity condition~\eqref{gradineq}, extend from the near-horizon region to the distances~\eqref{dist3}. Thereby, Eqs.~\eqref{extsum1}-\eqref{extsum2} reduce at leading order in the mentioned range of distances~\eqref{distconstraint} to
\begin{align}
    \partial_{r}\bigl(R_{1}(t,r)+R_{2}(t,r)\bigr)&=\biggl(j+\frac{1}{2}\biggr)\frac{R_{1}(t,r)+R_{2}(t,r)}{r\sqrt{\Psi(r)}}\,,\label{eq1lastsec}\\
    \partial_{r}\bigl(R_{3}(t,r)+R_{4}(t,r)\bigr)&=\biggl(j+\frac{1}{2}\biggr)\frac{R_{3}(t,r)+R_{4}(t,r)}{r\sqrt{\Psi(r)}}\,,\label{eq2lastsec}
\end{align}
whose solutions read
\begin{align}
    R_{1}(t,r)+R_{2}(t,r)&=h_{1}(t)\biggl(\frac{r}{r_{h}}\biggr)^{j+\frac{1}{2}}\Bigl(1+\sqrt{\Psi(r)}\,\Bigr)^{2j+1}\,,\label{sollastsec1}\\
    R_{3}(t,r)+R_{4}(t,r)&=h_{2}(t)\biggl(\frac{r}{r_{h}}\biggr)^{j+\frac{1}{2}}\Bigl(1+\sqrt{\Psi(r)}\,\Bigr)^{2j+1}\,,\label{sollastsec2}
\end{align}
where $h_{1}(t)$ and $h_{2}(t)$ are two functions of the time coordinate that are not determined by Eqs.~\eqref{eq1lastsec}-\eqref{eq2lastsec}. At the distances~\eqref{dist3}, where the radial factor of the solutions~\eqref{sollastsec1}-\eqref{sollastsec2} reduces to $(4r/r_{h})^{\,j+\frac{1}{2}}$, the time-radial functions obtained in the far region hold as well. Specifically, for the excited quasibound states, Expressions~\eqref{Pdef}-\eqref{Qdef} and the lowest powers of the Whittaker functions in Expressions~\eqref{QBfinalsol1} and~\eqref{QBfinalsol4} provide at these distances and at leading order
\begin{align}
    R_{1}(t,r)+R_{2}(t,r)&=\frac{1}{2}\biggl(\frac{2m\mu^{2}r}{n}\biggr)^{j+\frac{1}{2}}E_{1}(0)e^{\mp\, i\int_{0}^{t}\mathcal{V}_{n,\,j}(s)\,ds}\biggl[1\mp\frac{4i\left(j+1\right)m\mu^{2}}{n\,\zeta_{n,\,j}\left(\omega_{n}+\mu\right)}\biggr]\,,\\
    R_{3}(t,r)+R_{4}(t,r)&=\frac{1}{2}\biggl(\frac{2m\mu^{2}r}{n}\biggr)^{j+\frac{1}{2}}E_{1}(0)e^{\mp\, i\int_{0}^{t}\mathcal{V}_{n,\,j}(s)\,ds}\biggl[1\pm\frac{4i\left(j+1\right)m\mu^{2}}{n\,\zeta_{n,\,j}\left(\omega_{n}+\mu\right)}\biggr]\,,
\end{align}
which determine the functions $h_{1}(t)$ and $h_{2}(t)$ as
\begin{align}
    h_{1}(t)&=\frac{1}{2}\biggl(\frac{m^{2}\mu^{2}}{n}\biggr)^{j+\frac{1}{2}}E_{1}(0)e^{\mp\, i\int_{0}^{t}\mathcal{V}_{n,\,j}(s)\,ds}\biggl[1\mp\frac{4i\left(j+1\right)m\mu^{2}}{n\,\zeta_{n,\,j}\left(\omega_{n}+\mu\right)}\biggr]\,,\\
    h_{2}(t)&=\frac{1}{2}\biggl(\frac{m^{2}\mu^{2}}{n}\biggr)^{j+\frac{1}{2}}E_{1}(0)e^{\mp\, i\int_{0}^{t}\mathcal{V}_{n,\,j}(s)\,ds}\biggl[1\pm\frac{4i\left(j+1\right)m\mu^{2}}{n\,\zeta_{n,\,j}\left(\omega_{n}+\mu\right)}\biggr]\,.
\end{align}

Taking into account that the moduli of the time-radial functions describing the near-horizon solutions~\eqref{NHsol_2} and~\eqref{NHsol_3} are those of the amplitudes $A_{2}$ and $A_{3}$, it is straightforward to note that the time-radial functions~\eqref{NHsol_1} and~\eqref{NHsol_4} fulfil
\begin{align}
    |R_{1}(t,r)|&\leq 2\sqrt{\Psi(r)}\,\biggl[\lambda|A_{2}|+\mu\biggl(r_{h}+\frac{2|ak|}{|4\lambda^{2}-1|}\biggr)|A_{3}|\biggr]\,,\\
    |R_{4}(t,r)|&\leq 2\sqrt{\Psi(r)}\,\biggl[\lambda|A_{3}|+\mu\biggl(r_{h}+\frac{2|ak|}{|4\lambda^{2}-1|}\biggr)|A_{2}|\biggr]\,.
\end{align}
Hence, at the distances~\eqref{distconstraint} of the near-horizon region where $\lambda\sqrt{\Psi(r)} \ll 1$, the functions $R_{1}(t,r)$ and $R_{4}(t,r)$ are negligible with respect to the functions $R_{2}(t,r)$ and $R_{3}(t,r)$ for amplitudes of the same order of magnitude, which means
\begin{equation}
    |A_{2}|=|h_{1}(t)|\,, \quad |A_{3}|=|h_{2}(t)|\,,\label{eqamp}
\end{equation}
where
\begin{align}
    |h_{1}(t)|&=\frac{1}{2}\biggl(\frac{m^{2}\mu^{2}}{n}\biggr)^{j+\frac{1}{2}}|E_{1}(0)|\sqrt{1+\frac{16\left(j+1\right)^{2}m^{2}\mu^{4}}{n^{2}\zeta^{2}_{n,\,j}\left(\omega_{n}+\mu\right)^{2}}}\,,\\
    |h_{2}(t)|&=\frac{1}{2}\biggl(\frac{m^{2}\mu^{2}}{n}\biggr)^{j+\frac{1}{2}}|E_{1}(0)|\sqrt{1+\frac{16\left(j+1\right)^{2}m^{2}\mu^{4}}{n^{2}\zeta^{2}_{n,\,j}\left(\omega_{n}+\mu\right)^{2}}}\,.
\end{align}
Thereby, at leading order in $m\mu$ we obtain
\begin{equation}
    |A_{2}|^{2}=|A_{3}|^{2}=\frac{1}{4}\biggl(\frac{m^{2}\mu^{2}}{n}\biggr)^{2j+1}|E_{1}(0)|^{2}\,,\label{QBamplitudmods}
\end{equation}
which also holds for the fundamental quasibound states, where the function $E_{1}(t)$ is constant.

In addition to the amplitudes $A_{2}$ and $A_{3}$, the lifetimes given by Expression~\eqref{lifetime} depend on the fermion number of the quasibound states, which at leading order lies beyond the radius $r_{0}$. Taking into account the normalisation condition~\eqref{norm_cond}, the time component of the Dirac current provides this number at leading order in $m\mu$ as
\begin{align}
    N(t)=\frac{1}{16}\int_{r_{0}}^{\infty}\bigl(|P_{+}(t,r)|^{2}+|P_{-}(t,r)|^{2}\bigr)dr\,,
\end{align}
which, together with Expression~\eqref{QBamplitudmods}, yields the lifetimes
\begin{align}
    \tau&=\frac{1}{2}\biggl(\frac{n}{m^{2}\mu^{2}}\biggr)^{2j+1}\int_{r_{0}}^{\infty}M^{2}_{n,\,j}\biggl(\frac{2m\mu^{2}r}{n}\biggr)dr\,, \quad n=j+\frac{1}{2}\,,\label{fundamentallifetime}\\
    \tau&=\biggl(\frac{n}{m^{2}\mu^{2}}\biggr)^{2j+1}\int_{r_{0}}^{\infty}M^{2}_{n,\,j}\biggl(\frac{2m\mu^{2}r}{n}\biggr)dr\,, \quad n=j+\frac{3}{2},\,j+\frac{5}{2},\,\dots\,.\label{excitedlifetime}
\end{align}

As can be seen, the lifetimes of the excited quasibound states do not depend on the spin charge and the spin-orbit interaction, since these quantities only correct the phases in the solutions~\eqref{QBfinalsol1}-\eqref{QBfinalsol4}. Nevertheless, the axial mode of torsion affects these lifetimes, since Eqs.~\eqref{finaleq1tors}-\eqref{finaleq2tors} couple the functions $E_{1}(t)$ and $E_{3}(t)$ through the frequency shifts $\mathcal{V}_{n,\,j}(t)$ with ratios $\pm\,\zeta_{n,\,j}$ that are independent of any spin charge and spin-orbit interaction fulfilling the conditions~\eqref{cond1}-\eqref{cond2}. Thereby, for the excited quasibound states the functions $P_{+}(t,r)$ and $P_{-}(t,r)$ contribute equally to the fermion number, while at leading order only the function $P_{+}(t,r)$ is involved in the moduli~\eqref{QBamplitudmods} of their amplitudes. By contrast, the function $P_{-}(t,r)$ vanishes for the fundamental quasibound states, but the moduli of their amplitudes are also given by Expression~\eqref{QBamplitudmods}, which provides the factor one half in the associated lifetimes.

As for the deviations with respect to the standard case of GR, the lifetimes of the fundamental quasibound states remain unaffected. By contrast, the lifetimes of the excited quasibound states, which in GR differ for the orbital angular momenta $j-\frac{1}{2}$ and $j+\frac{1}{2}$~\cite{Ternov:1980st}, are shifted in the presence of torsion to the common value~\eqref{excitedlifetime}, lying between them.

On the other hand, Expression~\eqref{QBamplitudmods} implies at leading order a vanishing value of the parameter $\gamma$, indicating the absence of energy extraction through single quasibound states. However, a superposition of two excited quasibound states given by
\begin{align}
    P_{+}(t,r)&=\Bigl(E^{(1)}_{1}(0)e^{-\,i\int_{0}^{t}\mathcal{V}_{n,\,j}(s)\,ds}+E^{(2)}_{1}(0)e^{i\int_{0}^{t}\mathcal{V}_{n,\,j}(s)\,ds}\Bigr)M_{n,\,j}\biggl(\frac{2m\mu^{2}r}{n}\biggr)\,,\\
    Q_{+}(t,r)&=-\,\frac{i\Bigl(E^{(1)}_{1}(0)e^{-\,i\int_{0}^{t}\mathcal{V}_{n,\,j}(s)\,ds}+E^{(2)}_{1}(0)e^{i\int_{0}^{t}\mathcal{V}_{n,\,j}(s)\,ds}\Bigr)\left[\partial_{r}M_{n,\,j}\biggl(\frac{2m\mu^{2}r}{n}\biggr)-\frac{\left(j+\frac{1}{2}\right)M_{n,\,j}\left(\frac{2m\mu^{2}r}{n}\right)}{r}\right]}{\left(\omega_{n}+\mu\right)}\,,\\
    P_{-}(t,r)&=\frac{1}{\zeta_{n,\,j}}\Bigl(E^{(1)}_{1}(0)e^{-\,i\int_{0}^{t}\mathcal{V}_{n,\,j}(s)\,ds}-E^{(2)}_{1}(0)e^{i\int_{0}^{t}\mathcal{V}_{n,\,j}(s)\,ds}\Bigr)M_{n,\,j+1}\biggl(\frac{2m\mu^{2}r}{n}\biggr)\,,\\
    Q_{-}(t,r)&=-\,\frac{i\Bigl(E^{(1)}_{1}(0)e^{-\,i\int_{0}^{t}\mathcal{V}_{n,\,j}(s)\,ds}-E^{(2)}_{1}(0)e^{i\int_{0}^{t}\mathcal{V}_{n,\,j}(s)\,ds}\Bigr)\left[\partial_{r}M_{n,\,j+1}\biggl(\frac{2m\mu^{2}r}{n}\biggr)+\frac{\left(j+\frac{1}{2}\right)M_{n,\,j+1}\left(\frac{2m\mu^{2}r}{n}\right)}{r}\right]}{\zeta_{n,\,j}\left(\omega_{n}+\mu\right)}\,,
\end{align}
where the constants $E^{(1)}_{1}(0)$ and $E^{(2)}_{1}(0)$ respectively correspond to the frequencies $\omega_{n}+\mathcal{V}_{n,\,j}(t)$ and $\omega_{n}-\mathcal{V}_{n,\,j}(t)$, involves the interference between the associated ingoing modes, resulting in modulated waves with amplitudes that satisfy
\begin{equation}
    |A_{3}(t+r^{*})|^{2}-|A_{2}(t+r^{*})|^{2}=i\alpha_{n,\,j}\Bigl(E^{(1)}_{1}(0)\bar{E}^{(2)}_{1}(0)e^{-\,2i\int_{0}^{t+r^{*}}\mathcal{V}_{n,\,j}(s)\,ds}-\bar{E}^{(1)}_{1}(0)E^{(2)}_{1}(0)e^{2i\int_{0}^{t+r^{*}}\mathcal{V}_{n,\,j}(s)\,ds}\Bigr)\,,
\end{equation}
with
\begin{equation}
    \alpha_{n,\,j}=\frac{4\left(j+1\right)m\mu^{2}}{n\,\zeta_{n,\,j}\left(\omega_{n}+\mu\right)}\biggl(\frac{m^{2}\mu^{2}}{n}\biggr)^{2j+1}\,,
\end{equation}
which allows the energy extraction within the range~\eqref{rangeEextBound}. Therefore, our analysis shows that the quasibound states cannot separately extract energy from the black hole, but the process is only possible through their superposition.

\section{Conclusions}\label{sec:conclusions}

In this work, we have analysed the black hole energy extraction process mediated by torsion through massive fermions in the framework of Poincaré gauge theory. For this task, we have studied the Dirac equation for massive fermions in a slowly rotating Kerr black hole, which includes a spin charge as a source of torsion and displays a spin-orbit interaction in the gravitational action~\cite{Bahamonde:2025fei}. In this setting, the mass parameter couples the two chiral components of the Dirac field, on which the axial mode of torsion acts in opposite ways; an interplay that breaks the separability of the Dirac equation exhibited in the massless case~\cite{Bahamonde:2026vqm}. Thereby, we use a multipolar expansion to turn the equation into angular and coupled time-radial sectors, which allows us to analytically derive the corresponding near-horizon and asymptotic solutions. In this case, the solutions are classified into two different classes depending on their frequency domains, both reaching the event horizon as ingoing modes. Specifically, the first class corresponds to solutions with frequencies larger than the mass of the fermion, which describe incident and reflected waves in the asymptotic region, whereas the second class corresponds to solutions with frequencies smaller than the mass of the fermion, representing quasibound states that decay exponentially at spatial infinity.

As in the massless case, the nonstationary axial mode of torsion extracts energy from the black hole through the scattered massive fermions within the range of frequencies~\eqref{rangeEextScat}, despite the absence of wave amplification. For frequencies smaller than the mass of the Dirac field, the fermions remain confined around the black hole as quasibound states, which are gradually absorbed through the event horizon without any growth, as in the standard case of GR. In fact, under the hydrogen-like approximation, the fundamental quasibound states preserve the frequencies and lifetimes of GR. By contrast, for any spin charge and spin-orbit interaction satisfying the conditions~\eqref{cond1}-\eqref{cond2}, the axial mode of torsion couples the two types of excited quasibound states that GR distinguishes by their orbital angular momentum, with equal contributions to the fermion number. Thus, the excited quasibound states experience opposite frequency shifts as a result of their interaction with torsion and acquire the same lifetimes, which lie between the two values of GR.

Furthermore, for each quasibound state the amplitudes of the ingoing modes of the two chiral components of the Dirac field have the same modulus, in such a way that the associated energy current remains positive at the event horizon. However, we find that the interference between the ingoing modes of a superposition of excited quasibound states breaks this equality and allows the energy extraction within the frequency range~\eqref{rangeEextBound}.

Therefore, our analysis shows that the mechanism of energy extraction mediated by the nonstationary axial mode of torsion persists for scattered massive fermions, whereas their confined counterparts require the superposition of quasibound states. In this regard, it is worthwhile to stress that although the confined fermions are eventually absorbed by the black hole, unlike the superradiant clouds of bosonic fields in GR~\cite{Hod:2012px,Hod:2013zza,East:2013mfa,Herdeiro:2014goa,Benone:2014ssa,Herdeiro:2015gia,Herdeiro:2015waa,Delgado:2016jxq,Herdeiro:2016tmi,East:2017ovw,Santos:2020pmh}, their backreaction effects on the space-time geometry with torsion deserve further investigation.

\noindent
\section*{Acknowledgements}

The work of S.B. is supported by the Institute for Basic Science (IBS-R018-D3). The work of J.G.V. is supported by the Institute for Basic Science (IBS-R003-D1).

\newpage

\bibliographystyle{utphys}
\bibliography{references}

\end{document}